\documentclass[a4paper,12pt,leqno]{article}
\usepackage[font=palatino,osf=false,math=fancy,bib=alphabetic]{coco-style}
\usepackage[textwidth=140mm,textheight=227mm,top=23mm]{geometry}
\graphicspath{{./assets/}}

\newcommand*{\UFR}{\mathrm{UFR}}
\newcommand*{\LLFR}{\mathrm{LLFR}}

\newcommand*{\thetitle}{Interest-rate sensitivities of extrapolated discount curves}

\author{Damir Filipovic\thanks{EPFL, 1015 Lausanne, Switzerland.
    Email: \href{mailto:damir.filipovic@epfl.ch}{damir.filipovic@epfl.ch}}%
  \and Joshua Hayes\thanks{EPFL, 1015 Lausanne, Switzerland.
    Email: \href{mailto:joshua.hayes@epfl.ch}{joshua.hayes@epfl.ch}}%
  \and Tsunehiro Tsujimoto\thanks{Swiss Re, London, United Kingdom.
    Email: \href{mailto:tsunehiro_tsujimoto@swissre.com}{tsunehiro\_tsujimoto@swissre.com}\\\\
    \noindent\emph{Disclamer}: The third author has contributed to this work in a personal capacity.
    The views and opinions expressed are solely those of the author and do not necessarily reflect the views or positions of Swiss Re.}
}

\date{December 2026}

\title{\thetitle}

\AtBeginDocument{\hypersetup{pdftitle={\thetitle}, pdfauthor={Damir Filipovic, Joshua Hayes, Tsunehiro Tsujimoto}}}

\begin{document}
\maketitle
\begin{abstract}
\noindent%
Insurers and pension funds face future cash flows arising far beyond the maturities at which fixed-income instruments are liquidly traded.
To value these cash flows, the discount curve must be extrapolated.
We characterise an extrapolation method as a rule that maps the market curve to its continuation for arbitrarily long maturities.
For any such method, we derive closed-form first- and second-order sensitivities of extrapolated discount factors to market-curve shocks.
The first-order sensitivity of a long-dated cash flow grows linearly with maturity when shocks affect the long rate, but is bounded for methods that converge to an ultimate forward rate.
We describe flat-rate methods which freeze a forward, swap, or spot rate, respectively, and study methods prescribing convergence to a fixed rate, including Smith--Wilson and the new EIOPA LLFR method.
On euro swap data, the present value of a cash flow due in 60~years varies by up to 15~per~cent across methods and prescribing convergence roughly halves the parallel duration.
The amount of 20-year bonds needed to hedge sensitivity to forwards just below the extrapolation point varies fivefold.
\end{abstract}

\begin{quotation}
\end{quotation}

\clearpage%
\section{Introduction}%
\label{sec:intro}

Fixed-income instruments trade in deep, liquid, and transparent markets only up to a finite maturity, which falls well short of the horizons at which expected cash flows of life insurers and pension funds arise.
Regulation nevertheless demands market-consistent valuation of these liabilities.
The discount curve can be reliably inferred from market data only up to a finite maturity \(x_E\), which we call the \emph{extrapolation point}.\footnote{The extrapolation point is called the \emph{last liquid point} under Solvency~II, and the \emph{first smoothing point} in the new method of the European Insurance and Occupational Pensions Authority (EIOPA), which is effective as of 30~January~2027 \autocite{EIOPA2026}, which sets \(x_E\) by currency: \(30\)~years for GBP, \(20\)~years for EUR, USD and JPY, \(10\)~years for CHF, CZK, HUF, NOK, PLN, RON, SEK, AUD and CAD, \(9\)~years for ISK, and \(5\)~years for CNY.}
Beyond \(x_E\), limited market data are available to constrain the discount curve, so it must be \emph{extrapolated}.

The method of extrapolation is typically a matter of convention as it is prescribed by regulation, but convention entails material consequences.
Choosing a method pins down the present values of long-dated liabilities, but it also dictates the sensitivities to movements in the market curve on which hedging and solvency capital are based.
This paper focuses on the latter through the lens of static hedging analysis at a fixed valuation date.

An extrapolation method is a rule that maps the current market curve to a discount curve that is valid for all maturities.
Sensitivities are the response of this curve to a specified market-curve shock.
We show how differences between extrapolation methods drive differing first- and second-order sensitivities of long-dated cash flows; namely, parallel and key-rate durations and convexities.
This point of view is close to practice, where liability portfolio sensitivities must be regularly computed for hedging, and captures regulatory environments under which a particular method is prescribed.

\paragraph*{Contributions.}
Our first contribution is a framework that captures methods used in practice.
Formally, an extrapolation method is a map \(e\) that assigns to the market curve \(f\), which is a forward curve, the forward curve \(e[f]\) beyond \(x_E\).
This map need not be linear nor be defined for all curves, and it may or may not make use of market data beyond \(x_E\).
For any such method, \zcref{prop:extra-discount-sens} gives the first and second variation of the extrapolated discount factors as closed-form expressions based on the chosen market-curve shocks.
The first variation is the sum of a term that is common to all methods, because every extrapolated discount factor is anchored at the discount factor at maturity \(x_E\), and the particular response of the extrapolated curve, which varies by method.
The second variation is the product of two first-variation terms plus an additional \emph{excess convexity} term, which vanishes for methods that are affine in the market curve.

Our second contribution identifies what distinguishes extrapolation methods in how they transmit market-curve shocks to long maturities.
A method has a \emph{long rate} if its extrapolated spot curve converges.
\zcref{cor:long-maturity} shows that the duration of a cash flow at a distant maturity \(x\) grows linearly in \(x\) if the long rate responds to the shock, and that it is bounded if the response of the extrapolated forward rates is integrable.
The flat-forward, flat-swap and flat-spot methods fall into the first class.
Moreover, we observe that these form one family of flat-rate methods, as each rule computes the extrapolated forward rate from the market curve on a compact interval that ends at \(x_E\).
Where they differ is in the length of this interval and in the relative weighting assigned to forward rates.
The Smith--Wilson method and the new method of EIOPA (which we call the EIOPA LLFR method) belong to the second class since each sets the long rate to a prescribed ultimate forward rate (\(\UFR\)).
Our framework also separates methods by two further properties: whether the method only uses market data up to \(x_E\) and methods under which the extrapolated curve is not defined for all market curves.\footnote{Indeed, the EIOPA LLFR method (\zcref{sec:eiopa-alt-meth}) uses data beyond \(x_E\), while the Smith--Wilson method (\zcref{sec:smith-wilson}) is not defined for all market curves.}

Our third contribution is a numerical comparison of the five methods using a cross section of euro swap quotes provided by EIOPA.
We derive and compute key-rate shocks of the forward curve and of the spot curve.
While all five methods are fit to the same cross section, the present value of a unit cash flow due in \(60\)~years ranges from \(0.1311\) to \(0.1503\).
Sensitivities vary much more.
Prescribing convergence to a \(\UFR\) roughly halves the parallel duration of the same cash flow and, depending on the method, hedging its sensitivity to movements in forward rates between \(15\) and \(20\)~years with a \(20\)-year zero-coupon bond requires between \(0.44\) and \(2.26\) bonds per unit cash flow.

Here, we do not claim a new theory.
The mathematical tools are elementary, and the idea of treating extrapolated curves as functionals of the market curve and of differentiating them in the sense of Gateaux is due to \textcite{Lageraas2014}.
What we do add in our formulation is enough generality to subsume the regulatory methods, including the EIOPA LLFR method, make precise statements of its assumptions and domains, explain the key role of the long rate in \zcref{cor:long-maturity}, and provide a systematic comparison of the resulting sensitivities.

\paragraph*{Implications.}
The results below highlight trade-offs which bear on the choice between extrapolation methods.
The \(\UFR\) is not directly observed in any market yet prescribing convergence to a fixed \(\UFR\) makes the values of distant cash flows less sensitive to the market, bounding the parallel duration by construction.
For instance, under the new EIOPA LLFR method for the euro swap data, parallel duration sits at around \(29.1\)~years and parallel convexity is about \(29.1^2 \approx 850\).
On the other hand, a market-based method, in which the extrapolated curve depends on observed rates near \(x_E\), assigns to a distant cash flow a parallel duration equal or close to that of its own maturity.
By construction, the long rate moves with the market curve.
Therefore it can fall, which the long rate of an arbitrage-free model of the term structure cannot do \autocite{DybvigIngersollRoss1996}.
Dynamic consistency, in the sense that the extrapolated curves on successive valuation dates arise as forward curves of an arbitrage-free model, is not guaranteed by any of the methods considered below, regardless of whether or not there is a prescribed \(\UFR\) (\zcref{rem:static-view}).
We study methods as valuation rules without taking a view on ranking or recommending a particular method over others.

\paragraph*{Literature.}
Extrapolation under Solvency~II has followed the method of \textcite{SmithWilson2000} but as of 30~January~2027, a new methodology for extrapolation has been formulated by \textcite{EIOPA2020, EIOPA2026} (\zcref{sec:eiopa-alt-meth}).
While both methods prescribe convergence to an ultimate forward rate, extrapolation based on Smith--Wilson curves has faced significant criticism \autocite{Joergensen2018}.
\textcite{LageraasLindholm2016} show that Smith--Wilson discount factors may become negative and that implied hedge positions for long-dated cash flows have alternating signs.
Further practitioner perspectives on extrapolation are also well documented \autocite{AkinyemiKerbeshianLeiserMatson2019, BierbaumBartelDennstedtDillmannEngelEtAl2014}.

Our work builds on \textcite{Lageraas2014}, who studies hedging and extrapolated curves that are functionals of market rates.
Sensitivity analysis for market shocks that are localised at key maturities, also known as \emph{key-rate duration}, goes back to \textcite{Ho1992}.
\textcite{HaganWest2006, HaganWest2008} formulate locality as a criterion for curve construction: a small change in an input should correspond to a local effect on the curve, moreover, hedges should be local, meaning a cash flow ought to be hedged primarily by instruments of similar maturity.
See also \textcite{Manistre2009, Hagan2015}.
We develop these perspectives, compare sensitivities that different extrapolation methods assign to long-dated cash flows, and show to what extent the aforementioned criteria can be met.

The asymptotic behaviour of long rates in arbitrage-free models is well understood.
\textcite{DybvigIngersollRoss1996} show that long forward and zero-coupon rates can never fall, which was proved in general by \textcite{KardarasPlaten2012}.
Curve families that remain consistent with an arbitrage-free model over time are characterised by \textcite{BjoerkChristensen1999} and \textcite{Filipovic2001}.
However, these results concern dynamic models and do not necessarily determine an extrapolation rule (see \zcref{rem:static-view}).
An alternative to the rules studied here is to extrapolate using an estimated arbitrage-free dynamic model, as suggested by \textcite{ChristensenLopezMussche2022} who build on the arbitrage-free Nelson--Siegel model of \textcite{ChristensenDieboldRudebusch2011}.

The speed at which an extrapolated curve converges to its long-run level cannot be inferred from market prices since convergence takes place far beyond the extrapolation point.
Empirically, low mean reversion of interest rates is a robust finding, which indicates that convergence to a long-run rate must be slow \autocite{BalterPelsserSchotman2021, DaiSingleton2000, JoslinPriebschSingleton2014}, whereas the volatility of interest rates tends to decrease at longer maturities \autocite{DieboldLi2006, Piazzesi2010}.
Thus, for regulatory methods, the speed of convergence parameter value is taken as given.

%

\section{Framework}%
\label{sec:func-extra}

The valuation date is fixed throughout this paper and all curves are functions of time to maturity \(x \ge 0\).
We write \(\R_+ = [0,\infty)\).

\subsection{Curves and extrapolation methods}%
\label{sec:curves}

Let \(\Hcal\) denote the real vector space of càdlàg functions \(h \colon \R_+ \to \R\), that is, functions that are right continuous and have left limits \(h(x-)\) at every \(x > 0\).
Every \(h \in \Hcal\) is Borel measurable, bounded on compact sets, and has a well defined value at every point \(x\in \R_+\).
The space \(\Hcal\) contains continuous functions as well as right-continuous step functions, hence contains all the curves and shocks occurring in this paper.
An element \(f \in \Hcal\) represents an instantaneous \emph{forward curve}.
The \emph{discount curve} \(g[f]\) and \emph{spot curve} \(y[f]\) are defined by
\begin{align}
  \label{eq:def-g-exp-func-f}
  g[f](x) &\defeq \exp\left( -\int_0^x f(s) \,ds \right), \quad x \ge 0,\\
  \label{eq:def-y-int-f}
  y[f](x) &\defeq \frac{1}{x} \int_0^x f(s)\,ds, \quad x > 0, \qquad y[f](0) \defeq f(0).
\end{align}
Square brackets indicate dependence on a curve.
Both \(g[f]\) and \(y[f]\) are continuous, hence again elements of \(\Hcal\), and the discount curve is strictly positive.
The map \(f \mapsto y[f]\) is linear but \(f \mapsto g[f]\) is not.
For \(0 \le a < b\), write
\begin{equation}\label{eq:def-fwd-rate}
f_{a,b} \defeq \frac{1}{b-a} \int_a^b f(s)\,ds
\end{equation}
for the \emph{forward rate} for the period \([a,b]\), whence \(y[f](x) = f_{0,x}\) for \(x > 0\).

Suppose that the forward curve \(f\) is inferred from market prices but it can only be considered reliable for maturities below a fixed \emph{extrapolation point} \(x_E > 0\).
In this case we call \(f\) the \emph{market curve}.
Beyond \(x_E\), the market curve is replaced by a function that is computed from \(f\) according to some fixed rule.

\begin{definition}[Extrapolation method]\label{def:func-extra}
A set \(\Dcal \subseteq \Hcal\) is \emph{finitely open} if, for every \(f \in \Dcal\) and every finite family \(\phi_1, \dots, \phi_n \in \Hcal\), there exists a neighbourhood \(U\) of the origin in \(\R^n\) such that \(f + \sum_{i=1}^n \epsilon_i \phi_i \in \Dcal\) for all \(\epsilon \in U\).
An \emph{extrapolation method} is a map \(e \colon \Dcal \to \Hcal\) on a non-empty finitely open domain \(\Dcal \subseteq \Hcal\).
For \(f \in \Dcal\), the \emph{extrapolated forward curve} is
\begin{equation}\label{eq:extra-fwd-bar}
\bar{f}[f](x) \defeq
\begin{cases}
  f(x), & x < x_E,\\
  e[f](x-x_E), & x\ge x_E,
\end{cases}
\end{equation}
where \(\bar{g}[f] \defeq g\bigl[\bar{f}[f]\bigr]\) and \(\bar{y}[f] \defeq y\bigl[\bar{f}[f]\bigr]\) are the \emph{extrapolated discount curve} and \emph{extrapolated spot curve}, respectively.
Moreover, the method is said
\begin{enumerate}[(i)]
\item to be \emph{\(x_E\)-local} if \(e[f] = e[\tilde{f}]\) for all \(f, \tilde{f} \in \Dcal\) that coincide on \([0,x_E)\),
\item to be \emph{affine} if \(e[(1-t) f + t \tilde{f}] = (1-t)\, e[f] + t\, e[\tilde{f}]\) for all \(f, \tilde{f} \in \Dcal\) and \(t \in \R\) such that \((1-t) f + t \tilde{f} \in \Dcal\),
\item to have the \emph{long rate} \(\ell[f]\) at \(f \in \Dcal\) if the following limit exists in \(\R\):
\begin{equation}\label{eq:def-long-rate}
\ell[f] \defeq \lim_{S \to \infty} \frac{1}{S} \int_0^{S} e[f](s)\,ds
\end{equation}
In this case, we define \(\kappa[f] \defeq e[f] - \ell[f]\), so that \(e[f] = \ell[f] + \kappa[f]\).
\end{enumerate}
\end{definition}

An extrapolated forward curve \(\bar{f}[f]\) is once again an element of \(\Hcal\).
It need not be continuous at \(x_E\) as it may jump from \(f(x_E-)\) to \(e[f](0)\).
Nevertheless, extrapolated discount and spot curves are continuous.
For \(x \ge x_E\), the extrapolated discount factor factorises as
\begin{equation}\label{eq:extra-discount-factored}
\bar{g}[f](x) = g[f](x_E) \, \exp \left( - \int_0^{x-x_E} e[f](s) \,ds \right),
\end{equation}
and consequently, for \(x > x_E\),
\begin{equation}\label{eq:extra-yield}
\bar{y}[f](x) = \frac{x_E}{x}\, y[f](x_E) + \frac{x - x_E}{x} \cdot \frac{1}{x-x_E} \int_0^{x-x_E} e[f](s)\,ds.
\end{equation}
Letting \(x \to \infty\) in~\eqref{eq:extra-yield} shows that a method has the long rate \(\ell[f]\) at \(f\) if and only if the extrapolated spot curve converges, in which case,
\begin{equation}\label{eq:long-rate-spot}
\lim_{x \to \infty} \bar{y}[f](x) = \ell[f].
\end{equation}

\begin{remark}[Domain, locality, and long rate]\label{rem:domain}
The domain \(\Dcal\) consists of all market curves for which the method produces a forward curve.
For most methods below, we find \(\Dcal = \Hcal\).
One exception is the Smith--Wilson method (\zcref{sec:smith-wilson}).
Another is the flat-swap method, however this domain restriction turns out to be immaterial (\zcref{rem:swaps-domain-restrict}).
That \(\Dcal\) is finitely open ensures that the method remains well defined if the market curve is perturbed by finitely many shocks of small magnitude, as is required for sensitivities.
An \(x_E\)-local method only uses the market curve up to \(x_E\).
We do not impose \(x_E\)-locality as a strict requirement, because it is not fulfilled by the EIOPA LLFR method (\zcref{sec:eiopa-alt-meth}).
By~\eqref{eq:long-rate-spot}, the long rate is the limit of the extrapolated \emph{spot} curve, not the limit of the extrapolated forward curve which need not converge.
Neither \zcref{def:func-extra} nor its sensitivities in \zcref{prop:extra-discount-sens} depend on the long rate, yet its significance lies in how sensitivities behave at long maturities (\zcref{cor:long-maturity}).
\end{remark}

\begin{remark}[A static view]\label{rem:static-view}
An extrapolation method is a rule that is applied to the market curve as of a fixed valuation date.
We make no assumption about how that market curve might evolve, and we do not claim that extrapolated curves on subsequent dates are the forward curves of an arbitrage-free model.
In general they are not.
First, in an arbitrage-free model, the long forward and zero-coupon rates can never fall \autocite{DybvigIngersollRoss1996, KardarasPlaten2012}.
If a method has a long rate \(\ell[f]\) that responds to the market curve, such as the flat-rate methods of \zcref{sec:func-FRX}, then \(\ell[f]\) can fall.
Second, prescribing a long rate does not mean the method is consistent with a dynamic model: forward curves of an arbitrage-free model remain within a given parametric family only under restrictive conditions on the family and on the volatility \autocite{BjoerkChristensen1999, Filipovic2001}.
The same holds true for curve families that are calibrated to market quotes below \(x_E\).
However, these two regions differ in one respect: Below \(x_E\), instruments trade at market quotes and we can estimate a market curve for these data.
Beyond \(x_E\), no further market prices can be deemed reliable and extrapolated discount factors are values that are assigned by the chosen rule (\zcref{def:func-extra}).
Therefore, we regard \(\ell[f]\) as a property of the chosen valuation rule, not as the long rate of an arbitrage-free model.
Similarly, the sensitivities below are sensitivities with respect to the chosen method, which describe how the reported value of a liability responds if the market curve is shocked and the rule is applied anew.
\end{remark}

\subsection{Sensitivities}%
\label{sec:Gateaux}

A \emph{shock} is a function \(\phi \in \Hcal\), and the shocked market curve is \(f + \epsilon \phi\) for a small \(\epsilon \in \R\).
Write
\begin{equation}\label{eq:def-Phi}
\Phi(x) \defeq \int_0^x \phi(s)\,ds , \qquad x \ge 0,
\end{equation}
for the integral of a shock \(\phi\), so that \(\Phi(x) = x\, y[\phi](x)\).
Similarly, \(\Phi_1, \Phi_2\) are the integrals of shocks \(\phi_1, \phi_2\).

Let \(q\) be a map that assigns to every \(f\) in a finitely open set \(\Dcal \subseteq \Hcal\) a function \(q[f] \colon \R_+ \to \R\).
The \emph{first variation} of \(q\) at \(f \in \Dcal\) in the direction \(\phi \in \Hcal\) is defined pointwise, for \(x \ge 0\), by
\begin{equation}\label{eq:def-Gateaux}
\delta q[f \mid \phi](x)
\defeq \lim_{\epsilon \to 0} \frac{q[f + \epsilon\phi](x) - q[f](x)}{\epsilon},
\end{equation}
and the \emph{second variation} in the directions \(\phi_1, \phi_2 \in \Hcal\) by
\begin{equation}\label{eq:def-Gateaux-2}
\delta^2 q[f \mid \phi_1, \phi_2](x)
\defeq \lim_{\epsilon \to 0} \frac{\delta q[f + \epsilon\phi_2 \mid \phi_1](x) - \delta q[f \mid \phi_1](x)}{\epsilon},
\end{equation}
whenever these limits exist.
For example, we have \(\delta y[f \mid \phi] = y[\phi]\) and \(\delta g[f \mid \phi](x) = -\Phi(x)\, g[f](x)\).

The sensitivities of an extrapolated curve exist if the method is differentiable along finite-dimensional perturbations of the market curve, in the following sense.

\begin{assumption}[Regularity]\label{ass:regularity}
For every \(f \in \Dcal\), finite family \(\phi_1, \dots, \phi_n \in \Hcal\), and \(S > 0\), there exists an open neighbourhood \(U\) of the origin in \(\R^n\) such that \(f + \sum_{i=1}^n \epsilon_i \phi_i \in \Dcal\) for all \(\epsilon \in U\) and, for every \(s \in [0,S]\), the function
\begin{equation}\label{eq:def-section}
\epsilon \mapsto e\Bigl[ f + \sum_{i=1}^n \epsilon_i \phi_i \Bigr](s)
\end{equation}
is twice continuously differentiable on \(U\), with partial derivatives of first and second order that are bounded on \(U \times [0,S]\).
\end{assumption}

\zcref{ass:regularity} is satisfied by all of the methods in \zcref{sec:func-extra-examples}.
It excludes rules with kinks, such as a floor on extrapolated rates, for which the variation exists only as a one-sided limit and is not linear in the shock \autocite[Example~3]{Lageraas2014}.

Under \zcref{ass:regularity}, \(\delta e[f \mid \phi_1](s)\) and \(\delta^2 e[f \mid \phi_1, \phi_2](s)\) exist for all shocks and every \(s \ge 0\).
The first variation is linear in \(\phi_1\), the second variation is bilinear and symmetric in \((\phi_1, \phi_2)\), vanishing if the method is affine.
Variation may be interchanged with the integration over \(s\) (see \zcref{lem:extra-Gat-barf-f} in \zcref{sec:proofs}).

For \(f \in \Dcal\), shocks \(\phi, \phi_1, \phi_2 \in \Hcal\), and maturity \(x \ge 0\), we define the \emph{duration} with respect to \(\phi\) and the \emph{convexity} with respect to \(\phi_1\) and \(\phi_2\) by
\begin{equation}\label{eq:def-D-C}
D_\phi(x) \defeq -\frac{\delta \bar{g}[f\mid\phi](x)}{\bar{g}[f](x)},
\qquad
C_{\phi_1\phi_2}(x) \defeq \frac{\delta^2 \bar{g}[f\mid\phi_1,\phi_2](x)}{\bar{g}[f](x)}
\end{equation}
respectively, where \(\bar{g}[f](x)\) is the extrapolated discount factor.
For a parallel shift \(\phi \equiv 1\), we speak of the \emph{parallel duration} \(D_1\) and \emph{parallel convexity} \(C_{11}\).
In the absence of extrapolation, these are simply the duration \(x\) and convexity \(x^2\) of a zero-coupon bond.

\begin{proposition}[Sensitivities of extrapolated discount factors]\label{prop:extra-discount-sens}
Let \(e\) be an extrapolation method that satisfies \zcref{ass:regularity}.
Let \(f \in \Dcal\) and \(\phi, \phi_1, \phi_2 \in \Hcal\).
Then the duration and convexity~\eqref{eq:def-D-C} exist for every \(x \ge 0\).
The duration is
\begin{equation}\label{eq:extra-duration}
D_\phi(x) =
\begin{dcases}
  \Phi(x), & x < x_E,\\
  \Phi(x_E) + \int_0^{x-x_E} \delta e[f\mid\phi](s) \,ds, & x \ge x_E,
\end{dcases}
\end{equation}
and the convexity is
\begin{equation}\label{eq:conv-decomp}
C_{\phi_1\phi_2}(x) = D_{\phi_1}(x)\, D_{\phi_2}(x) + E_{\phi_1\phi_2}(x),
\end{equation}
where the \emph{excess convexity}, \(E_{\phi_1\phi_2}(x) \defeq \delta^2 (\log \bar{g})[f\mid\phi_1,\phi_2](x)\), is
\begin{equation}\label{eq:log-discount-Gat-f}
E_{\phi_1\phi_2}(x) =
\begin{dcases}
  0, & x < x_E,\\
  -\int_0^{x-x_E} \delta^2 e[f\mid\phi_1,\phi_2](s) \,ds, & x \ge x_E.
\end{dcases}
\end{equation}
In particular, \(E_{\phi_1\phi_2} = 0\) if the method is affine.
\end{proposition}

The duration~\eqref{eq:extra-duration} of a cash flow beyond \(x_E\) has two parts.
The first part, \(\Phi(x_E)\), is the duration of the discount factor at \(x_E\).
This term is common to all extrapolation methods and appears for every maturity \(x \ge x_E\), because every extrapolated discount factor is anchored at \(g[f](x_E)\) by~\eqref{eq:extra-discount-factored}.
Thus, shocking the market curve below \(x_E\) affects all extrapolated discount factors, regardless of the method.
The second part is the response of the extrapolated curve to the shock, accumulated up to \(x\ge x_E\), and depends directly on the method.
Excess convexity is the second-order counterpart that captures non-linearity in the extrapolation method.

\begin{remark}[Exogenous methods]\label{rem:exogenous-methods}
Perhaps the simplest example, an \emph{exogenous} extrapolation method ignores the market curve: \(e[f] \defeq e_0\) for a fixed \(e_0 \in \Hcal\) and all \(f \in \Hcal\).
Such a method is \(x_E\)-local and affine, hence its excess convexity vanishes and, for all \(x \ge 0\),
\begin{equation}\label{eq:exogenous-sens}
D_\phi(x) = \Phi(x \wedge x_E),
\qquad
C_{\phi_1\phi_2}(x) = \Phi_1(x \wedge x_E)\, \Phi_2(x \wedge x_E).
\end{equation}
A cash flow arising beyond \(x_E\) only responds to shocks through the anchor \(g[f](x_E)\), hence the parallel duration is always \(x_E\).
\end{remark}

Since \(\bar{y}[f](x) = -\log \bar{g}[f](x)/x\), sensitivities for the extrapolated spot curve follow at once.
For every \(x > 0\),
\begin{equation}\label{eq:extra-spot-sens}
\delta \bar{y}[f \mid \phi](x) = \frac{D_\phi(x)}{x},
\qquad
\delta^2 \bar{y}[f \mid \phi_1, \phi_2](x) = -\frac{E_{\phi_1\phi_2}(x)}{x} .
\end{equation}

The next result explains the role of the long rate, describing the duration of a cash flow at a distant maturity.

\begin{corollary}[Long maturities]\label{cor:long-maturity}
Let \(e\) be an extrapolation method that satisfies \zcref{ass:regularity}.
Let \(f \in \Dcal\) and \(\phi \in \Hcal\).
\begin{enumerate}[(i)]
\item If the limit
\begin{equation}\label{eq:def-lambda}
\lambda_\phi \defeq \lim_{S\to\infty} \frac{1}{S} \int_0^S \delta e[f \mid \phi](s)\,ds
\end{equation}
exists in \(\R\), then \(D_\phi(x)/x \to \lambda_\phi\) as \(x \to \infty\).
\item If \(\delta e[f \mid \phi]\) is integrable on \(\R_+\), then \(\lambda_\phi = 0\), the duration \(D_\phi\) is bounded, and
\begin{equation}\label{eq:D-limit}
\lim_{x\to\infty} D_\phi(x) = \Phi(x_E) + \int_0^\infty \delta e[f \mid \phi](s)\,ds .
\end{equation}
\end{enumerate}
\end{corollary}

Both statements in \zcref{cor:long-maturity} are immediate from~\eqref{eq:extra-duration}.
By~\eqref{eq:extra-spot-sens}, the value \(\lambda_\phi\) is the response of the long end of the extrapolated spot curve to the shock \(\phi\).
For all methods in this paper, \(\lambda_\phi = \delta \ell[f \mid \phi]\), the response of the long rate.
Consequently, \zcref{cor:long-maturity} separates two regimes.
If the long rate responds to the shock, \(\lambda_\phi \neq 0\), then the duration of a distant cash flow is asymptotically proportional to its maturity, \(D_\phi(x) \sim \lambda_\phi\, x\).
If the long rate is prescribed and the response of the extrapolated forward rates to the shock is transient, then the duration is eventually bounded in maturity: beyond some long maturity, cash flows have essentially the same duration no matter how distant they might be.
Both regimes are illustrated in \zcref{sec:num-dv01} (see \zcref{tab:num-parallel-dur}).

\section{Extrapolation methods}%
\label{sec:func-extra-examples}

In this section, we describe several extrapolation methods in the sense of \zcref{def:func-extra}.
For each method, we determine its domain \(\Dcal\), whether it is \(x_E\)-local and affine, derive its long rate and convergence, and provide the first and second variations, from which the desired sensitivities follow (\zcref{prop:extra-discount-sens}).
These findings are summarised in \zcref{tab:methods} and we compare the methods numerically in \zcref{sec:numerics}.

\subsection{Flat-rate extrapolation}%
\label{sec:func-FRX}

A \emph{flat-rate} method extrapolates by a constant forward rate: \(e[f](s) \defeq \ell[f]\) for all \(s \ge 0\), where \(\ell \colon \Dcal \to \R\) is a functional of the market curve.
Clearly, the long rate is \(\ell[f]\), hence \(\kappa[f] = 0\).
By~\eqref{eq:extra-discount-factored}, \(\bar{g}[f](x) = g[f](x_E) \exp \left( -\ell[f]\,(x - x_E) \right)\) for \(x \ge x_E\).
\zcref{ass:regularity} holds if \(\epsilon \mapsto \ell[f + \sum_i \epsilon_i\phi_i]\) is twice continuously differentiable near the origin.
In this case, we have
\begin{equation}\label{eq:FRX-sens}
\begin{split}
  D_\phi(x) &= \Phi(x_E) + (x - x_E)\, \delta\ell[f \mid \phi],\\
  E_{\phi_1\phi_2}(x) &= -(x - x_E)\, \delta^2\ell[f \mid \phi_1,\phi_2],
\end{split}
\end{equation}
for every \(x \ge x_E\) by \zcref{prop:extra-discount-sens}.
The duration is affine in the maturity, with slope \(\lambda_\phi = \delta\ell[f \mid \phi]\) according with \zcref{cor:long-maturity}.

\paragraph*{Flat-forward extrapolation.}
The \emph{flat-forward} method freezes the forward rate for a period of length \(w \in (0, x_E]\) ending at \(x_E\):
\begin{equation}\label{eq:FRX-flat-fwd}
\ell[f] \defeq f_{x_E - w,\, x_E},
\qquad
\delta \ell[f\mid\phi] = \phi_{x_E - w,\, x_E} = \frac{\Phi(x_E) - \Phi(x_E - w)}{w} .
\end{equation}
The method is \(x_E\)-local and linear in \(f\) with \(\Dcal = \Hcal\).
Consequently, the second variation vanishes: \(\delta^2\ell \equiv 0\).

\paragraph*{Flat-swap extrapolation.}
Consider a swap that starts at time \(T_0\) and pays at times \(T_1, \dots, T_m\), where \(0 \le T_0 < T_1 < \cdots < T_m \le x_E\) are measured in years on the same axis as \(x\).
Let \(\tau_k > 0\) be the accrual fraction of the \(k\)-th period under the day-count convention in which the swap rate is quoted; meaning that \(\tau_k\) may differ slightly from \(T_k - T_{k-1}\).
In a single-curve setting, the par swap rate is
\begin{equation}\label{eq:def-par-swap-rate}
R[f] \defeq \frac{F[f]}{L[f]},
\quad
F[f] \defeq g[f](T_0) - g[f](T_m),
\quad
L[f] \defeq \sum_{k=1}^m \tau_k \, g[f](T_k).
\end{equation}
The \emph{flat-swap} method freezes the equivalent continuously compounded rate,
\begin{equation}\label{eq:FRX-flat-swap}
\ell[f] \defeq \log \left( 1 + R[f] \right),
\end{equation}
on the domain \(\Dcal\) of the curves \(f \in \Hcal\) such that
\begin{equation}\label{eq:flat-swap-domain}
(1 - \tau_m)\, g[f](T_m) < g[f](T_0) + \sum_{k=1}^{m-1} \tau_k\, g[f](T_k) .
\end{equation}
Condition~\eqref{eq:flat-swap-domain} is equivalent to \(1 + R[f] > 0\) because \(L[f] > 0\).
This method is \(x_E\)-local but not affine.

\begin{lemma}\label{lem:flat-swap-domain}
The domain \(\Dcal\) of the flat-swap method is finitely open, and the method satisfies \zcref{ass:regularity}.
Moreover, \(\Dcal = \Hcal\) if and only if \(\tau_m \ge 1\).
\end{lemma}

\begin{remark}\label{rem:swaps-domain-restrict}
In practice, swaps have accrual periods of one year or less, so condition~\eqref{eq:flat-swap-domain} is then violated only by curves with forward rates that are negative beyond any level of practical relevance.
Hence the restriction on \(\Dcal\) is immaterial in reality.
\end{remark}

The variations of \(\ell\) follow from the chain rule.
Writing \(g_k = g[f](T_k)\), \(R = R[f]\) and so on, we have
\begin{align}
  \delta\ell[f\mid\phi]
  &= \frac{\delta R[f\mid\phi]}{1 + R}, \notag\\
  \delta^2 \ell[f\mid\phi_1,\phi_2]
  &= \frac{\delta^2 R[f\mid\phi_1,\phi_2]}{1 + R} - \frac{\delta R[f\mid\phi_1] \, \delta R[f\mid\phi_2]}{{(1 + R)}^2},
\end{align}
where
\begin{align}
  \delta R[f\mid\phi]
  &= \frac{F_{\phi} - R \, L_{\phi}}{L},\\
  \delta^2 R[f\mid\phi_1,\phi_2]
  &= \frac{F_{\phi_1\phi_2}}{L} - \frac{ F_{\phi_1}\,L_{\phi_2} + F_{\phi_2}\,L_{\phi_1} + F\,L_{\phi_1\phi_2} }{L^2} + \frac{2\,F\,L_{\phi_1}\,L_{\phi_2}}{L^3},
\end{align}
and variations of \(F\) and \(L\) are given by
\begin{align}
  F_{\phi} &= g_m\, \Phi(T_m) - g_0\, \Phi(T_0),
  & F_{\phi_1\phi_2} &= g_0\, \Phi_1(T_0) \, \Phi_2(T_0) - g_m\, \Phi_1(T_m) \, \Phi_2(T_m),\\
  L_{\phi} &= -\sum_{k=1}^m \tau_k g_k \, \Phi(T_k),
  & L_{\phi_1\phi_2} &= \sum_{k=1}^m \tau_k g_k \, \Phi_1(T_k) \, \Phi_2(T_k).
\end{align}

\paragraph*{Flat-spot extrapolation.}
The \emph{flat-spot} method freezes the spot rate for \(x_E\), which corresponds to a flat-forward method with \(w = x_E\):
\begin{equation}\label{eq:FRX-flat-spot}
\ell[f] \defeq y[f](x_E) = f_{0,\, x_E},
\qquad
\delta\ell[f\mid \phi] = \frac{\Phi(x_E)}{x_E},
\end{equation}
so that \(D_\phi(x) = (x/x_E)\, \Phi(x_E)\) for \(x \ge x_E\).
Under the flat-forward and flat-spot methods, the parallel duration is \(D_1(x) = x\) for all \(x \ge 0\): the parallel duration of a cash flow coincides with its maturity, as is the case for a zero-coupon bond.

\begin{remark}[The family of flat-rate methods]\label{rem:flat-family}
Dividing the numerator and the denominator of~\eqref{eq:def-par-swap-rate} by \(g[f](T_0)\) gives
\begin{equation}\label{eq:swap-rate-window}
R[f] = \frac{1 - G_m}{\sum_{k=1}^m \tau_k\, G_k},
\qquad
G_k \defeq \frac{g[f](T_k)}{g[f](T_0)} = \exp\left( -\int_{T_0}^{T_k} f(s)\,ds \right),
\end{equation}
hence the par swap rate only depends on the market curve on \([T_0, T_m]\).
With \(T_m = x_E\), each of the three methods in \zcref{sec:func-FRX} computes the long rate from the market curve on some window \([x_E - w, x_E]\).\footnote{In \zcref{sec:numerics}, we choose one month for flat-forward, ten years for flat-swap, and twenty years for flat-spot.}
A shock affecting the forward curve outside this window does not move the long rate, so by~\eqref{eq:FRX-sens}, all cash flows beyond \(x_E\) have the same duration \(\Phi(x_E)\).
A shock inside the window does move the long rate, in which case duration grows proportional to \(x - x_E\).
\end{remark}

\subsection{Methods that are affine in discount factors}%
\label{sec:smith-wilson}

Some methods extrapolate the discount curve directly, as an affine function of market discount factors.
Let \(0 < u_1 < \cdots < u_N = x_E\) be maturities, let \(c_0, c_1, \dots, c_N\) be continuously differentiable functions on \([x_E, \infty)\), and suppose that
\begin{equation}\label{eq:affine-df}
\bar{g}[f](x) = c_0(x) + \sum_{i=1}^N c_i(x)\, g[f](u_i), \qquad x \ge x_E,
\end{equation}
for all \(f\) in a finitely open domain \(\Dcal \subseteq \Hcal\) on which the right-hand side of~\eqref{eq:affine-df} is strictly positive and equals \(g[f](x_E)\) at \(x = x_E\).
This is the extrapolated discount curve of the \(x_E\)-local method \(e[f](s) \defeq -\partial_x \log \bar{g}[f](x_E + s)\).
Since \(\delta g[f \mid \phi](u_i) = -g[f](u_i)\, \Phi(u_i)\), differentiating~\eqref{eq:affine-df} gives,
\begin{equation}\label{eq:sw-sens}
D_\phi(x) = \sum_{i=1}^N \pi_i(x)\, \Phi(u_i),
\qquad
C_{\phi_1\phi_2}(x) = \sum_{i=1}^N \pi_i(x)\, \Phi_1(u_i)\, \Phi_2(u_i),
\end{equation}
for all \(x \ge x_E\), with weights \(\pi_i(x) \defeq c_i(x)\, g[f](u_i) / \bar{g}[f](x)\).
These weights are holdings, as fractions of the present value, of a portfolio of zero-coupon bonds that replicates the extrapolated discount factor.
The duration of a cash flow at \(x\) is the corresponding weighted sum of the durations \(\Phi(u_i)\) of said bonds.
A method of this kind is affine in the discount factors but not in the forward curve, thus the excess convexity \(E_{\phi_1\phi_2} = C_{\phi_1\phi_2} - D_{\phi_1} D_{\phi_2}\) does not vanish in general.
If these weights were non-negative and summed to one, then \(E_{\phi_1\phi_2}\) would be a covariance and \(E_{\phi_1\phi_1}\) would be non-negative.
In general they can have either sign.

\paragraph*{Smith--Wilson.}
The method of \textcite{SmithWilson2000}, fitted to the market discount factors for the maturities \(u_1, \dots, u_N\), is of the form~\eqref{eq:affine-df}.
It has two exogenous parameters, a speed of convergence \(\alpha > 0\) and an ultimate forward rate \(\UFR\), quoted with annual compounding.
Following the notation of \textcite{EIOPA2026}), we write \(\UFR^c \defeq \log(1 + \UFR)\) for the equivalent continuously compounded rate and, for \(x \ge x_E\), the discount curve is
\begin{equation}\label{eq:sw-tail}
\bar{g}[f](x) = \exp\left( -\UFR^c\, x \right) \, \left( A[f] - B[f] \, \exp(-\alpha x) \right),
\end{equation}
where \(A[f]\) and \(B[f]\) are affine functions of the market discount factors, given in \zcref{sec:sw-appendix}.
\zcref{prop:sw-domain} shows~\eqref{eq:sw-tail} is strictly positive if and only if \(A[f] \ge 0\), and that the method is well defined and satisfies \zcref{ass:regularity} on the domain \(\Dcal = \{ f \in \Hcal \mid A[f] > 0 \}\).
The domain is a strict subset of \(\Hcal\), in general, because Smith--Wilson discount factors can be negative \autocite{LageraasLindholm2016}.
On \(\Dcal\), this method has the long rate \(\UFR^c\), and the durations \(D_\phi\) are bounded in the maturity.
The corresponding weights \(\pi_i(x)\) alternate in sign, as shown by \textcite{LageraasLindholm2016}, and our numerical analysis in \zcref{sec:numerics} shows the parallel excess convexity is negative.
The affine form~\eqref{eq:affine-df} is lost if the method is fit to par swap rates, whose cash flows change with the market, or if \(\alpha\) is calibrated to the market curve, as in regulatory practice.
We fit to discount factors and \(\alpha\) remains fixed, as in \zcref{sec:numerics}.

\subsection{The EIOPA LLFR method}%
\label{sec:eiopa-alt-meth}

\textcite{EIOPA2026, EIOPA2020} introduce a new extrapolation method, effective 30~January~2027, which we call the \emph{EIOPA LLFR method}.
In the terminology of EIOPA, the extrapolation point \(x_E\) is the \emph{first smoothing point}.
For \(x > x_E\), the method prescribes the average of the extrapolated forward curve over the period \([x_E, x]\) as follows:
\begin{equation}\label{eq:def-eiopa-fwd-term}
\frac{1}{x - x_E} \int_{x_E}^x \bar{f}[f](s)\,ds
= \UFR^c + (\LLFR[f] - \UFR^c)\, \frac{1 - \e^{-\alpha (x-x_E)}}{\alpha (x-x_E)},
\end{equation}
where \(\UFR^c \defeq \log(1 + \UFR)\) is the continuously compounded \emph{ultimate forward rate}, \(\alpha > 0\) is the speed of convergence, and \(\LLFR\) denotes the \emph{last liquid forward rate} \autocite[Section~8]{EIOPA2026}.
The latter is a weighted average of forward rates~\eqref{eq:def-fwd-rate} computed from the market curve for periods \([a_k, b_k]\), where \(k = 1, \dots, M\), and using prescribed weights \(w_k \ge 0\) that sum to one:
\begin{equation}\label{eq:llfr-avg}
\LLFR[f] \defeq \sum_{k=1}^M w_k\, f_{a_k,b_k} .
\end{equation}
Differentiating~\eqref{eq:def-eiopa-fwd-term} in \(x\) shows that the extrapolation method is
\begin{equation}\label{eq:def-eiopa-fwd-inst}
e[f](s) \defeq \UFR^c + (\LLFR[f] - \UFR^c)\, \exp(-\alpha s),
\qquad s \ge 0,
\end{equation}
where \(f \in \Dcal \defeq \Hcal\).
This method is affine, since \(\LLFR\) is linear, and satisfies \zcref{ass:regularity}.
The long rate is \(\ell[f] = \UFR^c\), and \(\kappa[f](s) = (\LLFR[f] - \UFR^c)\, \exp(-\alpha s)\).
The variations are
\begin{equation}\label{eq:Gat-eiopa-kappa}
\delta e[f\mid \phi](s) = \LLFR[\phi]\,\exp(-\alpha s),
\qquad
\delta^2 e[f\mid \phi_1,\phi_2] = 0.
\end{equation}
By \zcref{prop:extra-discount-sens, cor:long-maturity}, \(E_{\phi_1\phi_2} = 0\) and, for \(x \ge x_E\),
\begin{equation}\label{eq:eiopa-duration}
\begin{split}
  D_\phi(x) &= \Phi(x_E) + \LLFR[\phi]\, \frac{1 - \exp\left( -\alpha (x - x_E), \right)}{\alpha}\\
  \lim_{x\to\infty} D_{\phi}(x) &= \Phi(x_E) + \frac{\LLFR[\phi]}{\alpha}.
\end{split}
\end{equation}
Consequently, the parallel duration of a distant cash flow is capped at \(x_E + 1/\alpha\), which is \(29.1\)~years for \(x_E = 20\) and \(\alpha = 0.11\).

The method is \(x_E\)-local if and only if every period \([a_k,b_k]\) with \(w_k > 0\) is contained in \([0,x_E]\).
This is not the case in the calibration of \textcite{EIOPA2026}: for the euro, with \(x_E = 20\), the \(\LLFR\) places a weight of \(0.29\) on the forward rate \(f_{15,20}\) and a total weight of \(0.71\) on the forward rates \(f_{20,25}\), \(f_{20,30}\), \(f_{20,40}\) and \(f_{20,50}\) \autocite[Table~2 and paragraph~8.5.6]{EIOPA2026}.
The extrapolated curve beyond \(20\)~years therefore depends mainly on market rates at maturities beyond \(20\)~years, hence it responds to shocks of these rates.

\begin{table}[htbp]
\centering%
\footnotesize%
\caption{Extrapolation methods and their properties.
  The final column shows the asymptotic slope of the duration in maturity (\zcref{cor:long-maturity}).
  For an exogenous method (\zcref{rem:exogenous-methods}), the long rate exists if the average of \(e_0\) converges.
  For the EIOPA LLFR method, the entry in the third column refers to the calibration of \textcite{EIOPA2026} for the euro.
}%
\label{tab:methods}
\begin{tabular}{lccccc}
  \toprule
  Method & Domain \(\Dcal\) & \(x_E\)-local & Affine & Long rate \(\ell[f]\) & \(\lambda_\phi\)\\
  \midrule
  Exogenous & \(\Hcal\) & \checkmark & \checkmark & given by \(e_0\) & \(0\)\\
  Flat-forward & \(\Hcal\) & \checkmark & \checkmark & \(f_{x_E - w,\, x_E}\) & \(\ell[\phi]\)\\
  Flat-swap & \(\{1 + R[f] > 0\}\) & \checkmark & \texttimes & \(\log(1 + R[f])\) & \(\delta\ell[f \mid \phi]\)\\
  Flat-spot & \(\Hcal\) & \checkmark & \checkmark & \(y[f](x_E)\) & \(\ell[\phi]\)\\
  Smith--Wilson & \(\{A[f] > 0\}\) & \checkmark & \texttimes & \(\UFR^c\) & \(0\)\\
  EIOPA LLFR & \(\Hcal\) & \texttimes & \checkmark & \(\UFR^c\) & \(0\)\\
  \bottomrule
\end{tabular}
\end{table}

\section{Key-rate shocks}%
\label{sec:shocks}

The results of \zcref{sec:func-extra, sec:func-extra-examples} hold for arbitrary shocks.
In practice, sensitivities are reported with respect to a family of shocks, each of which moves the curve in one range of maturities.
For such a family, we call the sensitivities with respect to the \(k\)-th shock the \emph{key-rate} duration and convexity, following \textcite{Ho1992}.
A family of shocks \(\phi_1, \dots, \phi_n \in \Hcal\) is a \emph{partition of unity} if \(\phi_k \ge 0\) for all \(k\) and \(\sum_{k} \phi_k(x) = 1\) for all \(x \ge 0\).
Since the first variation is linear and the second variation is bilinear in the shocks, the key-rate durations and convexities with respect to a partition of unity add up to the parallel counterpart: for every \(x \ge 0\),
\begin{equation}\label{eq:pou-additivity}
\sum_{k=1}^n D_{\phi_k}(x) = D_1(x),
\quad
\sum_{j,k=1}^n C_{\phi_j\phi_k}(x) = C_{11}(x),
\quad
\sum_{j,k=1}^n E_{\phi_j\phi_k}(x) = E_{11}(x) .
\end{equation}
We consider two shapes of shocks, \emph{boxes} and \emph{hats}.
A third shape, \emph{waves}, is treated in \zcref{sec:waves}.

\subsection{Forward shocks and spot shocks}%
\label{sec:fwd-spot-shocks}

A shock \(\phi\) moves the market curve by \(\epsilon\phi\) and, since \(y\) is linear, the spot curve moves by \(\epsilon\, y[\phi]\).
Conversely, we call a function \(\psi \in \Hcal\) a \emph{spot shock} if \(\psi = y[\phi]\) for some \(\phi \in \Hcal\).
This is the case if and only if \(x \mapsto x\,\psi(x)\) is continuous and has a right derivative in \(\Hcal\), whence
\begin{equation}\label{eq:def-inducer}
\phi(x) = \left( x\, \psi(x) \right)' = \psi(x) + x\, \psi'(x),
\end{equation}
where the prime denotes the right derivative.
A spot shock \(\psi\) is thus the shock~\eqref{eq:def-inducer} on the market curve, and all the results of \zcref{sec:func-extra} apply verbatim.
For a given shape, such as a box or a hat, we speak of a \emph{forward shock} if \(\phi\) has this shape, and of a spot shock if \(\psi = y[\phi]\) has this shape.
If shocks \(\phi_1, \dots, \phi_n\) form a partition of unity, then so do \(y[\phi_1], \dots, y[\phi_n]\).
The converse fails: if spot shocks \(\psi_1, \dots, \psi_n\) form a partition of unity, the corresponding shocks~\eqref{eq:def-inducer} of the market curve sum to one but can be non-negative, as witnessed by the hats shocks (\zcref{sec:hats}).

\subsection{Boxes}%
\label{sec:boxes}

\begin{figure}[ht]
\centering
\begin{subfigure}[t]{.3\textwidth}
\begin{tikzpicture}[>=stealth, scale=.9]
\def\xkm{0.0}
\def\xk{1.5}
\def\xmax{3.5}
\begin{scope}
\draw[->] (0,0) -- (\xmax+0.15,0);
\draw[->] (0,0) -- (0,1.5);
\draw[densely dotted] (0,1) node[left, node font=\scriptsize] {\(1\)} -- (\xmax,1);
\draw[thick] (\xkm,1) -- (\xk,1);
\draw[thick] (\xk,0) -- (\xmax,0);
\draw (\xkm,0) node[below] {\(x_0\)};
\draw[thick, fill=white] (\xk, 1) circle (2pt);
\draw[thick, fill=black] (\xkm,1) circle (2pt);
\draw[thick, fill=black] (\xk, 0) circle (2pt) node[below] {\(x_1\)};
\node at (0.75,1.25) {\(b_1\)};
\end{scope}
\begin{scope}[yshift=-2.0cm]
\draw[->] (0,0) -- (\xmax+0.15,0);
\draw[->] (0,0) -- (0,1.5);
\draw (\xkm,0) node[below] {\(x_0\)};
\draw[thick, domain=0.001:\xmax, smooth, samples=200] plot (\x, { \x<\xkm ? 0.0 : (min(\x,\xk) - \xkm)/\x } );
\draw[densely dotted] (\xk, {(\xk-\xkm)/\xk}) -- (\xk, 0) node[below] {\(x_1\)};
\draw[densely dotted] (0,1) node[left, node font=\scriptsize] {\(1\)} -- (\xmax,1);
\end{scope}
\end{tikzpicture}
\caption{First box.}%
\label{fig:box-first}
\end{subfigure}
~%
\begin{subfigure}[t]{.3\textwidth}
\begin{tikzpicture}[>=stealth, scale=.9]
\def\xkm{1.0}
\def\xk{2.0}
\def\xmax{3.5}
\begin{scope}
\draw[->] (0,0) -- (\xmax+0.15,0);
\draw[->] (0,0) -- (0,1.5);
\draw[densely dotted] (0,1) node[left, node font=\scriptsize] {\(1\)} -- (\xmax,1);
\draw[thick] (0,0) -- (\xkm,0);
\draw[thick] (\xkm,1) -- (\xk,1);
\draw[thick] (\xk,0) -- (\xmax,0);
\draw[thick, fill=white] (\xkm,0) circle (2pt) node[below] {\(x_{k-1}\)};
\draw[thick, fill=white] (\xk, 1) circle (2pt);
\draw[thick, fill=black] (\xkm,1) circle (2pt);
\draw[thick, fill=black] (\xk, 0) circle (2pt) node[below] {\(x_k\)};
\node at (1.5,1.25) {\(b_k\)};
\end{scope}
\begin{scope}[yshift=-2.0cm]
\draw[->] (0,0) -- (\xmax+0.15,0);
\draw[->] (0,0) -- (0,1.5);
\draw (\xkm,0) node[below] {\(x_{k-1}\)};
\draw[thick, domain=0.001:\xmax, smooth, samples=200] plot (\x, { \x<\xkm ? 0.0 : (min(\x,\xk) - \xkm)/\x } );
\draw[densely dotted] (\xk, {(\xk-\xkm)/\xk}) -- (\xk, 0) node[below] {\(x_k\)};
\draw[densely dotted] (0,1) node[left, node font=\scriptsize] {\(1\)} -- (\xmax,1);
\end{scope}
\end{tikzpicture}
\caption{Middle boxes.}%
\label{fig:box-k}
\end{subfigure}
~%
\begin{subfigure}[t]{.3\textwidth}
\begin{tikzpicture}[>=stealth, scale=.9]
\def\xkm{1.0}
\def\xk{99.0}
\def\xmax{3.5}
\begin{scope}
\draw[->] (0,0) -- (\xmax+0.15,0);
\draw[->] (0,0) -- (0,1.5);
\draw[densely dotted] (0,1) node[left, node font=\scriptsize] {\(1\)} -- (\xmax,1);
\draw[thick] (0,0) -- (\xkm,0);
\draw[thick] (\xkm,1) -- (\xmax,1);
\draw[thick, fill=white] (\xkm,0) circle (2pt) node[below] {\(x_K\)};
\draw[thick, fill=black] (\xkm,1) circle (2pt);
\node at (1.75,1.25) {\(b_{K+1}\)};
\end{scope}
\begin{scope}[yshift=-2.0cm]
\draw[->] (0,0) -- (\xmax+0.15,0);
\draw[->] (0,0) -- (0,1.5);
\draw (\xkm,0) node[below] {\(x_K\)};
\draw[densely dotted] (0,1) node[left, node font=\scriptsize] {\(1\)} -- (\xmax,1);
\draw[thick, domain=0.001:\xmax, smooth, samples=200] plot (\x, { \x<\xkm ? 0.0 : (min(\x,\xk) - \xkm)/\x } );
\end{scope}
\end{tikzpicture}
\caption{Last box.}%
\label{fig:box-last}
\end{subfigure}
\caption{The boxes \(b_k\) (top) and the shifts \(y[b_k]\) of the spot curve under the forward boxes (bottom).}%
\label{fig:boxes}
\end{figure}
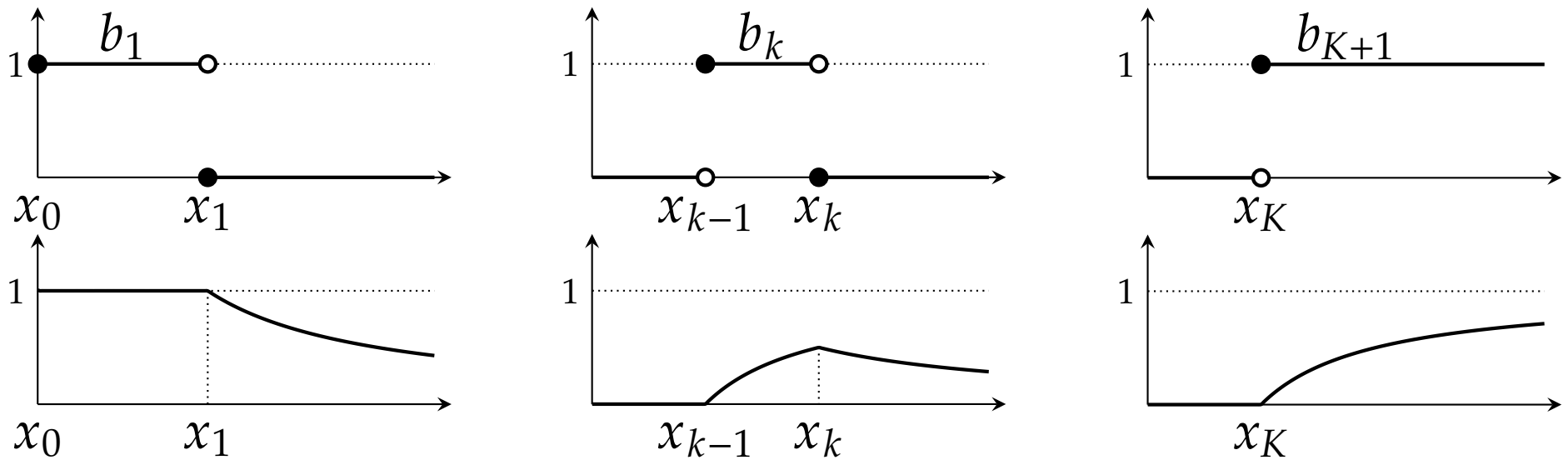

We fix \emph{key maturities} \(0 = x_0 < x_1 < \cdots < x_K\) and set \(x_{K+1} \defeq \infty\).
The intervals \([x_{k-1}, x_k)\) are called \emph{maturity buckets} and the \emph{boxes} are their indicator functions,
\begin{equation}\label{eq:def-box-k}
b_k(x) \defeq \mathbf{1}_{[x_{k-1},\, x_k)}(x), \qquad k = 1, \dots, K+1 .
\end{equation}
These lie in \(\Hcal\) and form a partition of unity.
The forward box \(b_k\) is a parallel shift of the market curve on the \(k\)-th bucket.
It moves the spot curve by
\begin{equation}\label{eq:y-box-k}
y[b_k](x) = \frac{\left( x \wedge x_k - x_{k-1} \right)^+}{x} , \qquad x > 0,
\end{equation}
see \zcref{fig:boxes}.
The spot curve does not move below the bucket, while its shift increases across the bucket and decays in proportion to \(1/x\) beyond.

A spot box is a parallel shift of the spot curve on the \(k\)-th bucket.
The box \(b_k\) is not a spot shock in the above sense, because \(x \mapsto x\,b_k(x)\) jumps at the edges of the bucket.
Formally, the corresponding shock of the market curve is the box itself plus point masses of size \(x_{k-1}\) at \(x_{k-1}\) and \(-x_k\) at \(x_k\), which are not elements of \(\Hcal\).
Sensitivities with respect to spot boxes can still be computed for a market curve that is given on a maturity grid, where the point masses become large shifts of opposite sign of the curve in the grid intervals at the two edges.
The results then depend on the grid and on the bucket to which a maturity at an edge, such as \(x_E\), is assigned.
We return to this in \zcref{sec:num-spot-boxes}.

\subsection{Hats}%
\label{sec:hats}

\begin{figure}[ht]
\centering
\begin{subfigure}[t]{.3\textwidth}
\begin{tikzpicture}[>=stealth, scale=.9]
\def\xk{1.5}
\def\xkp{2.5}
\def\xmax{3.5}
\begin{scope}
\draw[->] (0,0) -- (\xmax+0.15,0);
\draw[->] (0,0) -- (0,1.5);
\draw[densely dotted] (0,1) node[left, node font=\scriptsize] {\(1\)} -- (\xmax,1);
\draw[thick] (0,0) node[below] {\(x_0\)} (0,1) -- (\xk,1) -- (\xkp,0) node[below] {\(x_2\)} node[above right] {\(h_1\)} -- (\xmax,0);
\draw[densely dotted] (\xk, 0) node[below] {\(x_1\)} -- (\xk, 1);
\end{scope}
\begin{scope}[yshift=-2cm]
\draw[->] (0,0) -- (\xmax+0.15,0);
\draw[->] (0,0) -- (0,1.5);
\draw[densely dotted] (0,1) node[left, node font=\scriptsize] {\(1\)} -- (\xmax,1);
\draw[thick] (0,0) node[below] {\(x_0\)} (0,1) -- (\xk,1);
\draw[thick, domain=\xk:\xkp, smooth, samples=100] plot (\x, {1/(2*\x*(\xkp-\xk))*(2*\x*\xkp-\x^2-\xk^2)});
\draw[thick, domain=\xkp:\xmax, smooth, samples=100] plot (\x, {1/(2*\x)*(\xk+\xkp)});
\draw[densely dotted] (\xk, 0) node[below] {\(x_1\)} -- (\xk,1);
\draw[densely dotted] (\xkp, 0) node[below] {\(x_2\)} -- (\xkp, {1/(2*\xkp)*(\xk+\xkp)});
\end{scope}
\end{tikzpicture}
\caption{First hat.}%
\label{fig:hat-first}
\end{subfigure}
~%
\begin{subfigure}[t]{.3\textwidth}
\begin{tikzpicture}[>=stealth, scale=.9]
\def\xkm{0.75}
\def\xk{1.75}
\def\xkp{2.5}
\def\xmax{3.5}
\begin{scope}
\draw[->] (0,0) -- (\xmax+0.15,0);
\draw[->] (0,0) -- (0,1.5);
\draw[densely dotted] (0,1) node[left, node font=\scriptsize] {\(1\)} -- (\xmax,1);
\draw[thick] (0,0) -- (\xkm,0) node[below] {\(x_{k-1}\)} -- (\xk,1) node[above] {\(h_k\)} -- (\xkp,0) node[below] {\(x_{k+1}\)} -- (\xmax,0);
\draw[densely dotted] (\xk, 0) node[below] {\(x_k\)} -- (\xk, 1);
\end{scope}
\begin{scope}[yshift=-2cm]
\draw[->] (0,0) -- (\xmax+0.15,0);
\draw[->] (0,0) -- (0,1.5);
\draw[densely dotted] (0,1) node[left, node font=\scriptsize] {\(1\)} -- (\xmax,1);
\draw[thick] (0,0) -- (\xkm,0) node[below] {\(x_{k-1}\)};
\draw[thick, domain=\xkm:\xk, smooth, samples=100] plot (\x, {(\x-\xkm)^2/(2*\x*(\xk-\xkm))});
\draw[thick, domain=\xk:\xkp, smooth, samples=100] plot (\x, {(\xkp-\xkm)/(2*\x) - (\xkp-\x)^2/(2*\x*(\xkp-\xk))});
\draw[thick, domain=\xkp:\xmax, smooth, samples=100] plot (\x, {(\xkp-\xkm)/(2*\x)});
\draw[densely dotted] (\xk, 0) node[below] {\(x_k\)} -- (\xk, {(\xk-\xkm)^2/(2*\xk*(\xk-\xkm))});
\draw[densely dotted] (\xkp, 0) node[below] {\(x_{k+1}\)} -- (\xkp, {(\xkp-\xkm)/(2*\xkp)});
\end{scope}
\end{tikzpicture}
\caption{Middle hats.}%
\label{fig:hat-k}
\end{subfigure}
~%
\begin{subfigure}[t]{.3\textwidth}
\begin{tikzpicture}[>=stealth, scale=.9]
\def\xkm{0.75}
\def\xk{1.75}
\def\xkp{3.5}
\def\xmax{3.5}
\begin{scope}
\draw[->] (0,0) -- (\xmax+0.15,0);
\draw[->] (0,0) -- (0,1.5);
\draw[densely dotted] (0,1) node[left, node font=\scriptsize] {\(1\)} -- (\xmax,1);
\draw[thick] (0,0) -- (\xkm,0) node[below] {\(x_{K-1}\)} -- (\xk,1) node[above] {\(h_K\)} -- (\xkp,1);
\draw[densely dotted] (\xk, 0) node[below] {\(x_K\)} -- (\xk, 1);
\end{scope}
\begin{scope}[yshift=-2cm]
\draw[->] (0,0) -- (\xmax+0.15,0);
\draw[->] (0,0) -- (0,1.5);
\draw[densely dotted] (0,1) node[left, node font=\scriptsize] {\(1\)} -- (\xmax,1);
\draw[thick] (0,0) -- (\xkm,0) node[below] {\(x_{K-1}\)};
\draw[thick, domain=\xkm:\xk, smooth, samples=100]
plot (\x, {(\x-\xkm)^2/(2*\x*(\xk-\xkm))});
\draw[thick, domain=\xk:\xmax, smooth, samples=100]
plot (\x, {1 - (\xk+\xkm)/(2*\x)});
\draw[densely dotted] (\xk, 0) node[below] {\(x_K\)} -- (\xk, {(\xk-\xkm)^2/(2*\xk*(\xk-\xkm))});
\end{scope}
\end{tikzpicture}
\caption{Last hat.}%
\label{fig:hat-last}
\end{subfigure}
\caption{The hats \(h_k\) (top) and the shifts \(y[h_k]\) of the spot curve under the forward hats (bottom).}%
\label{fig:hats}
\end{figure}
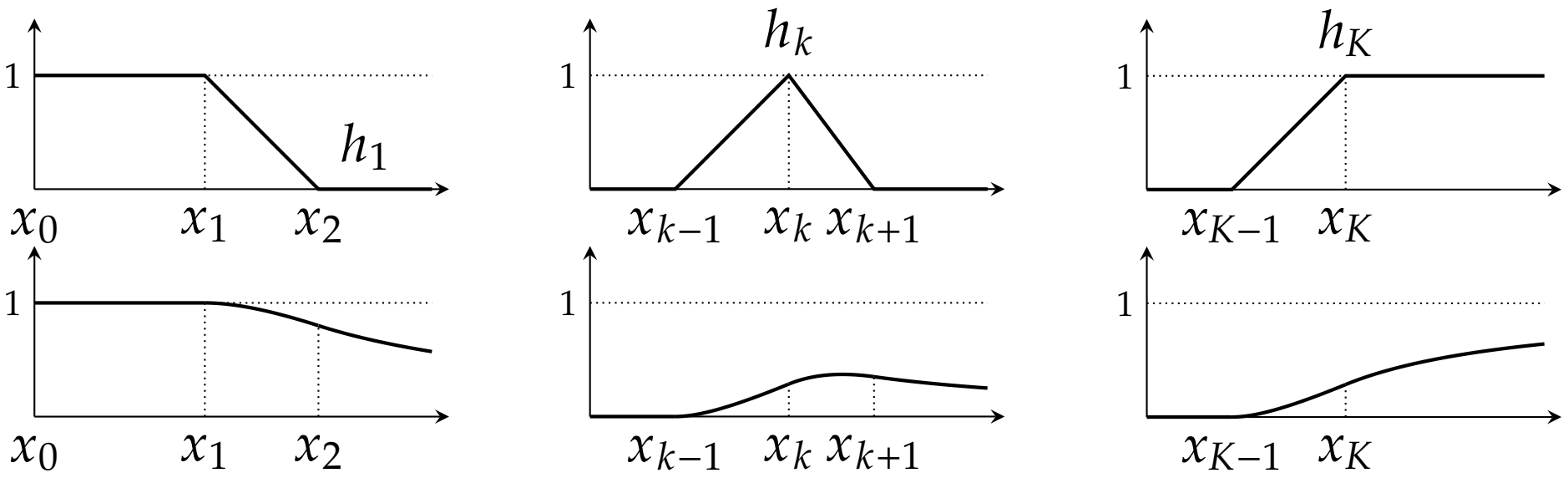

The \emph{hats} are the piecewise linear functions
\begin{equation}\label{eq:hat-k}
\begin{aligned}
h_1(x) &\defeq \mathbf{1}_{[0, x_1)}(x) + \frac{x_2-x}{x_2-x_1}\, \mathbf{1}_{[x_1, x_2)}(x),\\
h_k(x) &\defeq \frac{x-x_{k-1}}{x_k-x_{k-1}}\, \mathbf{1}_{[x_{k-1}, x_k)}(x) + \frac{x_{k+1}-x}{x_{k+1}-x_k}\, \mathbf{1}_{[x_k, x_{k+1})}(x), \qquad k = 2, \dots, K-1,\\
h_K(x) &\defeq \frac{x-x_{K-1}}{x_K-x_{K-1}}\, \mathbf{1}_{[x_{K-1}, x_K)}(x) + \mathbf{1}_{[x_K, \infty)}(x) .
\end{aligned}
\end{equation}
They are continuous, with \(h_k(x_k) = 1\) and \(h_k(x_j) = 0\) for \(j, k = 1, \dots, K\) with \(j \neq k\),
and they form a partition of unity, because at most two adjacent hats are non-zero at any \(x\), and these sum to one.
The forward hat \(h_k\) moves the spot curve by
\begin{equation}\label{eq:y-hat-first}
y[h_1](x) =
\begin{dcases}
  1, & x \in [0, x_1),\\
  \frac{1}{2x} \frac{2x_2x - x^2 - x_1^2}{x_2-x_1}, & x \in [x_1, x_2),\\
  \frac{x_1 + x_2}{2x}, & x \in [x_2, \infty),
\end{dcases}
\end{equation}
for \(k = 1\), and
\begin{equation}\label{eq:y-hat-k}
y[h_k](x) =
\begin{dcases}
  0, & x \in [0, x_{k-1}),\\
  \frac{1}{2x} \frac{{(x-x_{k-1})}^2}{x_k-x_{k-1}}, & x \in [x_{k-1}, x_k),\\
  \frac{1}{2x} \left( {x_{k+1}-x_{k-1}} - \frac{{(x_{k+1}-x)}^2}{x_{k+1}-x_k} \right), & x \in [x_k, x_{k+1}),\\
  \frac{x_{k+1}-x_{k-1}}{2x}, & x \in [x_{k+1}, \infty),
\end{dcases}
\end{equation}
for \(k=2,\dots,K-1\), and
\begin{equation}\label{eq:y-hat-last}
y[h_K](x) =
\begin{dcases}
  0, & x \in [0, x_{K-1}),\\
  \frac{1}{2x} \frac{{(x - x_{K-1})}^2}{x_K-x_{K-1}}, & x \in [x_{K-1}, x_K),\\
  1 - \frac{x_K + x_{K-1}}{2x}, & x \in [x_K, \infty),
\end{dcases}
\end{equation}
for \(k = K\), see \zcref{fig:hats}.

\begin{figure}[ht]
\centering
\begin{subfigure}[t]{.3\textwidth}
\begin{tikzpicture}[>=stealth, scale=.9, yscale=.55]
\draw[densely dotted] (0,1) node[left, node font=\scriptsize] {\(1\)} -- (3.5,1);
\draw[densely dotted] (0,-1) node[left, node font=\scriptsize] {\(-1\)} -- (3.5,-1);
\draw[->] (0,0) -- (3.65,0);
\draw[->] (0,-3.7) -- (0,3.9);
\def\xa{1.0}
\def\xb{2.0}
\draw[thick] (0,1) -- (\xa,1) (\xa,{(\xb-2*\xa)/(\xb-\xa)}) -- (\xb,{-\xb/(\xb-\xa)}) (\xb,0) -- (3.5,0);
\draw[thick, fill=white] (\xa,1) circle[x radius=2pt, y radius=3.64pt] (\xb,{-\xb/(\xb-\xa)}) circle[x radius=2pt, y radius=3.64pt];
\draw[thick, fill=black] (0,1) circle[x radius=2pt, y radius=3.64pt] (\xa,{(\xb-2*\xa)/(\xb-\xa)}) circle[x radius=2pt, y radius=3.64pt] (\xb,0) circle[x radius=2pt, y radius=3.64pt];
\draw (\xa,0) node[below left] {\(x_1\)} (\xb,0) node[above] {\(x_2\)};
\end{tikzpicture}
\caption{First hat.}%
\label{fig:hat-inducer-first}
\end{subfigure}
~%
\begin{subfigure}[t]{.3\textwidth}
\begin{tikzpicture}[>=stealth, scale=.9, yscale=.55]
\draw[densely dotted] (0,1) node[left, node font=\scriptsize] {\(1\)} -- (3.5,1);
\draw[densely dotted] (0,-1) node[left, node font=\scriptsize] {\(-1\)} -- (3.5,-1);
\draw[->] (0,0) -- (3.65,0);
\draw[->] (0,-3.7) -- (0,3.9);
\def\xa{0.75}
\def\xb{1.75}
\def\xc{2.5}
\draw[thick] (0,0) -- (\xa,0) (\xa,{\xa/(\xb-\xa)}) -- (\xb,{(2*\xb-\xa)/(\xb-\xa)}) (\xb,{(\xc-2*\xb)/(\xc-\xb)}) -- (\xc,{-\xc/(\xc-\xb)}) (\xc,0) -- (3.5,0);
\draw[thick, fill=white] (\xa,0) circle[x radius=2pt, y radius=3.64pt] (\xb,{(2*\xb-\xa)/(\xb-\xa)}) circle[x radius=2pt, y radius=3.64pt] (\xc,{-\xc/(\xc-\xb)}) circle[x radius=2pt, y radius=3.64pt];
\draw[thick, fill=black] (\xa,{\xa/(\xb-\xa)}) circle[x radius=2pt, y radius=3.64pt] (\xb,{(\xc-2*\xb)/(\xc-\xb)}) circle[x radius=2pt, y radius=3.64pt] (\xc,0) circle[x radius=2pt, y radius=3.64pt];
\draw (\xa,0) node[below] {\(x_{k-1}\)} (\xb,0) node[above left] {\(x_k\)} (\xc,0) node[above] {\(x_{k+1}\)};
\draw[thin, color=gray] (\xb,-0.09) -- (\xb,0.09);
\end{tikzpicture}
\caption{Middle hats.}%
\label{fig:hat-inducer-k}
\end{subfigure}
~%
\begin{subfigure}[t]{.3\textwidth}
\begin{tikzpicture}[>=stealth, scale=.9, yscale=.55]
\draw[densely dotted] (0,1) node[left, node font=\scriptsize] {\(1\)} -- (3.5,1);
\draw[densely dotted] (0,-1) node[left, node font=\scriptsize] {\(-1\)} -- (3.5,-1);
\draw[->] (0,0) -- (3.65,0);
\draw[->] (0,-3.7) -- (0,3.9);
\def\xa{1.25}
\def\xb{2.25}
\draw[thick] (0,0) -- (\xa,0) (\xa,{\xa/(\xb-\xa)}) -- (\xb,{(2*\xb-\xa)/(\xb-\xa)}) (\xb,1) -- (3.5,1);
\draw[thick, fill=white] (\xa,0) circle[x radius=2pt, y radius=3.64pt] (\xb,{(2*\xb-\xa)/(\xb-\xa)}) circle[x radius=2pt, y radius=3.64pt];
\draw[thick, fill=black] (\xa,{\xa/(\xb-\xa)}) circle[x radius=2pt, y radius=3.64pt] (\xb,1) circle[x radius=2pt, y radius=3.64pt];
\draw (\xa,0) node[below left] {\(x_{K-1}\)} (\xb,0) node[below right] {\(x_K\)};
\draw[thin, color=gray] (\xb,-0.09) -- (\xb,0.09);
\end{tikzpicture}
\caption{Last hat.}%
\label{fig:hat-inducer-last}
\end{subfigure}
\caption{The spot hats \(h_k\) as shocks \(( x\, h_k(x) )'\) of the market curve.}%
\label{fig:hat-inducer}
\end{figure}
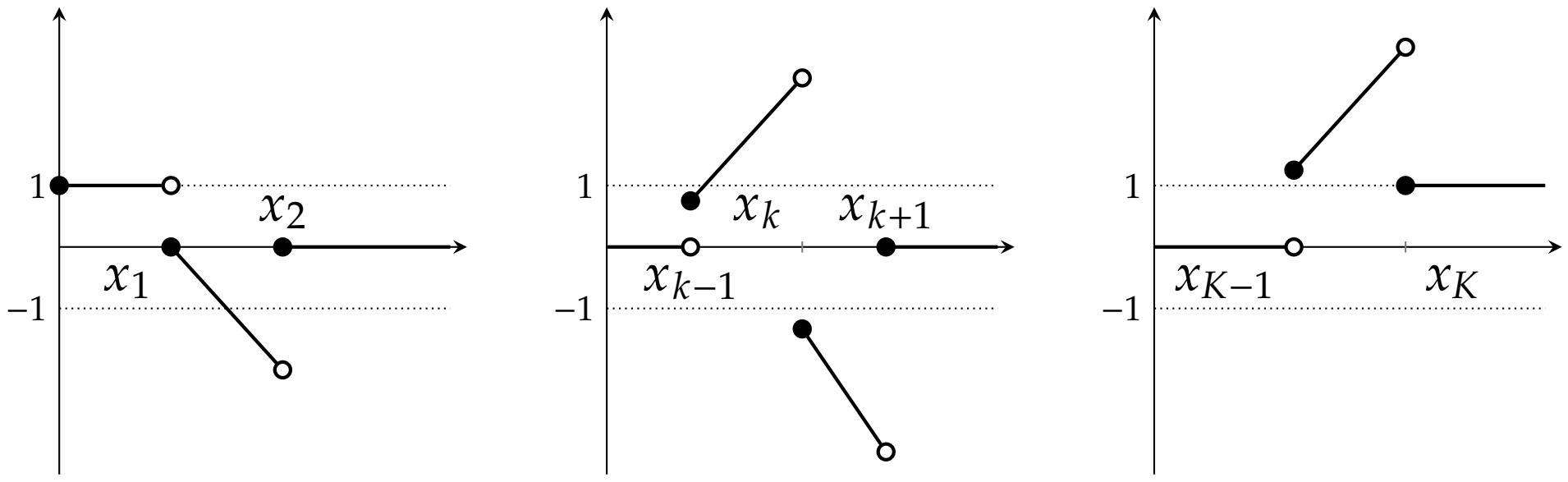

In practice, hats are mainly used as spot shocks \autocite{Ho1992}.
Every hat \(h_k\) is a spot shock and, by~\eqref{eq:def-inducer}, the spot hat \(h_k\) is the following shock of the market curve:
\begin{equation}\label{eq:inducer-hat-first}
\left( x\, h_1(x) \right)' =
\begin{dcases}
  1, & x \in [0, x_1),\\
  \frac{x_2-2x}{x_2-x_1}, & x \in [x_1, x_2),\\
  0, & x \in [x_2, \infty),
\end{dcases}
\end{equation}
for \(k = 1\), and
\begin{equation}\label{eq:inducer-hat-k}
\left( x\, h_k(x) \right)' =
\begin{dcases}
  \frac{2x-x_{k-1}}{x_k-x_{k-1}}, & x \in [x_{k-1}, x_k),\\
  \frac{x_{k+1}-2x}{x_{k+1}-x_k}, & x \in [x_k, x_{k+1}),\\
  0, & \text{otherwise,}
\end{dcases}
\end{equation}
for \(k=2,\dots,K-1\), and
\begin{equation}\label{eq:inducer-hat-last}
\left( x\, h_K(x) \right)' =
\begin{dcases}
  0, & x \in [0, x_{K-1}),\\
  \frac{2x-x_{K-1}}{x_K-x_{K-1}}, & x \in [x_{K-1}, x_K),\\
  1, & x \in [x_K, \infty),
\end{dcases}
\end{equation}
for \(k = K\), see \zcref{fig:hat-inducer}.
These shocks sum to one over \(k\), but they can be negative.
A spot hat at \(x_k\) raises the market curve below \(x_k\) and lowers it above: it changes the market curve on average by \(x_k/(x_k - x_{k-1})\) on \([x_{k-1}, x_k)\) and by \(-x_k/(x_{k+1} - x_k)\) on \([x_k, x_{k+1})\), scaled per unit of the shock size.
This matters beyond \(x_E\), where the extrapolation methods respond to the market curve just below \(x_E\): for instance, this is the reason for the large durations of opposite sign with respect to the spot hats at the last two key maturities in \zcref{sec:numerics}.

\section{Numerical analysis}%
\label{sec:numerics}

In this section we apply the framework of \zcref{sec:func-extra, sec:func-extra-examples, sec:shocks} to the euro discount curve.
We compare the five extrapolation methods in \zcref{sec:func-extra-examples} under four families of key-rate shocks: forward boxes, spot boxes, forward hats, and spot hats.
To this end, we fix a maturity \(T \ge x_E\), and write \(V \defeq \bar{g}(T)\) for the extrapolated discount factor, which is the present value of a unit liability cash flow due at \(T\).\footnote{We suppress dependence on the market curve \(f\) in our notation for this section.}
Sensitivities of \(V\) are the durations, convexities and excess convexities in \zcref{prop:extra-discount-sens} which we compute by finite differences.
The closed-form expressions of \zcref{sec:func-extra-examples} are used to explain and validate these results.

Our main example sets \(T = 60\)~years, a maturity representative of long-dated life and pension liabilities.
Parallel sensitivities are also reported for maturities from \(20\) to \(100\)~years.
If the liability is treated as a signed position of the insurer, all present values, DV01, and P\&L figures change sign, whereas the durations, convexities, and excess convexities are unaffected since they are normalised by \(V\).

The following section reports results for parallel shifts, forward boxes, and spot hats.
\zcref{sec:num-appendix} collects additional results and tables for spot boxes and forward hats as well as showing the accuracy of the finite differences, and further results for waves (\zcref{sec:waves}).

\subsection{Data and curve construction}%
\label{sec:num-data}


All input data are taken from the Excel workbook \emph{RFR extrapolation and VA calculation} (version~1.0 of 19~May~2026) which EIOPA publish on its webpage for risk-free interest rate term structures together with the RFR technical documentation \autocite{EIOPA2026}.\footnote{For the EIOPA RFR webpage, see: \url{https://www.eiopa.europa.eu/tools-and-data/risk-free-interest-rate-term-structures_en}.}
This workbook implements bootstrapping and extrapolation methods for the basic risk-free interest rate term structure described by EIOPA's documentation \autocite[Section~8]{EIOPA2026}.

The workbook contains euro par swap rates with annual coupons, and the extrapolation parameters: a credit risk adjustment of \(10\)~bp, the deep, liquid and transparent (DLT) maturities \(1\) to \(13\), \(15\), \(20\), \(25\), \(30\), \(40\), and \(50\) years,\footnote{\textcite[Table~2]{EIOPA2026} also lists \(14\)~years, which changes the bootstrapped spot rates by at most \(0.06\)~bp.}
a first smoothing point of \(20\) years, an annually compounded \(\UFR\) of \(3.3\%\), and a convergence parameter \(\alpha = 0.11\).
We use the \(\LLFR\) weights \(0.29\), \(0.07\), \(0.57\), \(0.04\), and \(0.03\) for the DLT maturities \(20\), \(25\), \(30\), \(40\), and \(50\) years determined by the 2026 DLT assessment \autocite[Table~2]{EIOPA2026}, instead of the workbook's \(0.33\), \(0.12\), \(0.48\), \(0.04\), and \(0.03\).

From the swap rates, net of the credit risk adjustment, the workbook bootstraps continuously compounded spot rates \(z_n\) for integer maturities \(n = 1, \dots, 50\) years, assuming constant forward rates between consecutive DLT maturities.
These spot rates are the starting point of our analysis.

The workbook does not state a reference date for its input data, and we take the version date, 19~May~2026, as the valuation date \(t_0\).
Time to maturity \(x\) is the ACT/365 year fraction from \(t_0\).
For an integer \(n\), we write \(n\)Y for the time to maturity of the date \(n\) years after \(t_0\).
It slightly exceeds \(n\) because of leap days, for instance \(20\mathrm{Y} = 20.01\) and \(60\mathrm{Y} = 60.04\).
We set \(g(n\mathrm{Y}) = \e^{-n z_n}\), so that the spot rate \(y(n\mathrm{Y})\) differs from \(z_n\) by at most \(0.14\%\) of its value.
We then interpolate on a monthly maturity grid with piecewise-constant instantaneous forward rates between the annual maturities, that is, log-linearly in the discount factors.
The resulting monthly values, which we call the \emph{inputs}, represent the market curve.

The extrapolation point is \(x_E = 20\)Y, called the first smoothing point in the workbook.
The flat-rate methods and Smith--Wilson use \(240\) monthly inputs up to \(x_E\).
The EIOPA LLFR method (\zcref{sec:eiopa-alt-meth}) uses additional monthly inputs up to \(50\)Y, since its \(\LLFR\) depends on forward rates beyond \(x_E\).
We label buckets by their key maturities: the \(15\)--\(20\)Y bucket is the interval \([15\mathrm{Y}, 20\mathrm{Y})\), and the \(20\)Y+ bucket is \([20\mathrm{Y}, \infty)\).
For calculations by hand, we round each time to maturity to a whole year and state our results as approximate.
In all tables, an entry \(0\) is identically zero, by construction, whereas an entry such as \(0.0\) or \(0.000\) is a non-zero value that rounds to zero.

\zcref{tab:num-methods} lists the five methods and their parameters.
The flat-swap method uses the par swap rate~\eqref{eq:def-par-swap-rate} with annual payments, converted to a continuously compounded rate via~\eqref{eq:FRX-flat-swap}.
This swap is fixed ten years after the valuation date, starting two business days later and ending ten years after it starts, on 21~May~2046.
For this method only, the monthly inputs and the maturities at which we report results are dated from the spot date, two business days after the valuation date.
They therefore lie two days later than for the other methods, so that \(T_m = x_E = 20.02\) and all payment dates of the swap lie in the input range.
The buckets and key maturities are the same as for the other methods.

Following EIOPA \autocite[paragraph~8.5.6]{EIOPA2026}, the \(\LLFR\) applies the weight \(0.29\) to the forward rate \(f_{15\mathrm{Y},20\mathrm{Y}}\) between the last DLT maturity before \(x_E\) and \(x_E\).
The extrapolated discount factor \(\bar g(60\mathrm{Y})\) varies from \(0.1311\) to \(0.1503\) across methods.
For a liability of EUR~\(100\) million due in \(60\) years, the present value thus ranges from EUR~\(13.11\) million to EUR~\(15.03\) million, even though all five methods fit the same market data.

\begin{figure}[htbp]
\centering
\includegraphics[width=\textwidth]{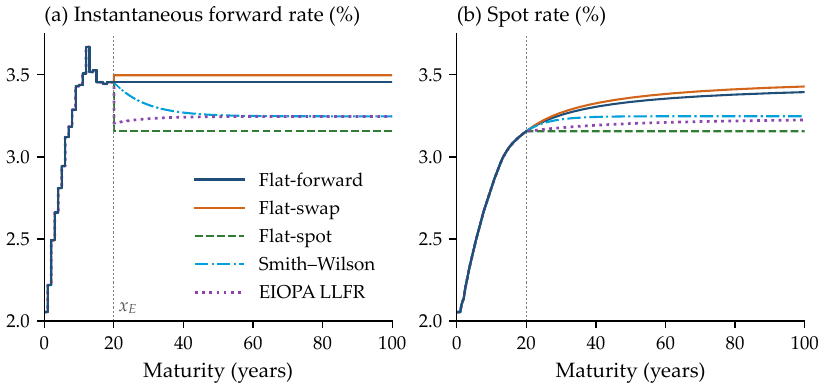}
\caption{Extrapolated curves: (a) instantaneous forward rates and (b) continuously compounded spot rates. The dotted line marks \(x_E\).}%
\label{fig:num-curves}
\end{figure}

\zcref{fig:num-curves} shows the extrapolated curves.
The five extrapolated discount and spot curves coincide on \([0, x_E]\), and the forward curves on \([0, x_E)\), apart from a shift of two days in the inputs of the flat-swap method.
Beyond \(x_E\), the flat-forward, flat-swap, and flat-spot methods hold the forward rate constant at \(3.45\%\), \(3.50\%\) and \(3.16\%\), respectively, which reflect the shape of the market curve.
The flat-swap level is higher than the last input forward rate because it averages the forward rates between \(10\) and \(20\)Y, which are higher on average.
The flat-spot level is lower because \(y(x_E)\) averages the lower forward rates below \(x_E\).

By contrast, Smith--Wilson essentially begins at the last input forward rate of \(3.45\%\), while EIOPA LLFR starts at the \(\LLFR\) of \(3.21\%\).
Both methods converge to \(\UFR^c = 3.247\%\).
The \(\LLFR\) lies below the last input forward rate because forward rates beyond \(x_E\) that enter the \(\LLFR\) are lower: \(f_{20\mathrm{Y},25\mathrm{Y}}\), \(f_{20\mathrm{Y},30\mathrm{Y}}\), \(f_{20\mathrm{Y},40\mathrm{Y}}\), and \(f_{20\mathrm{Y},50\mathrm{Y}}\) are \(3.20\%\), \(3.12\%\), \(2.98\%\), and \(2.77\%\).

\begin{table}[htbp]
\centering%
\footnotesize%
\caption{Extrapolation methods and the extrapolated discount factor \(\bar g(60\mathrm{Y})\) of the market curve.}%
\label{tab:num-methods}
\setlength{\tabcolsep}{4pt}
\begin{tabular}{lp{0.62\textwidth}r}
\toprule
Method & Specification & \(\bar g(60\mathrm{Y})\)\\
\midrule
Flat-forward & \raggedright \(\ell = f_{x_E - 1\mathrm{M},\,x_E}\), the forward rate of the last monthly input interval (equal to \(f_{19\mathrm{Y},20\mathrm{Y}}\) on the market curve), \(\kappa\equiv 0\) & 0.1334\\
Flat-swap & \raggedright \(\ell = \log(1 + R)\), the continuously compounded equivalent of the par rate \(R\) of the euro \(10\mathrm{Y}\times 10\mathrm{Y}\) forward-starting swap (annual fixed leg with 30/360 day count against 6M EURIBOR, modified following, EUR holiday calendar, fixing lag of two business days), projected and discounted on the same curve. Up to day-count and business-day conventions, \(R \approx [g(10\mathrm{Y}) - g(20\mathrm{Y})]/\sum_{i=11}^{20} g(i\mathrm{Y})\), with dates measured from the spot date, and \(\kappa\equiv 0\) & 0.1311\\
Flat-spot & \raggedright \(\ell = y(x_E)\), as in~\eqref{eq:FRX-flat-spot}, \(\kappa\equiv 0\) & 0.1503\\
Smith--Wilson & \raggedright \(\UFR = 3.3\%\) (annual compounding), \(\alpha = 0.11\), as for EIOPA LLFR, fitted to all monthly discount factors up to \(x_E\) & 0.1423\\
EIOPA LLFR & \raggedright \(\UFR = 3.3\%\) (annual compounding), \(\alpha = 0.11\), \(x_E = 20\)Y, \(\LLFR\) weights 0.29, 0.07, 0.57, 0.04 and 0.03 on \(f_{15\mathrm{Y},20\mathrm{Y}}\), \(f_{20\mathrm{Y},25\mathrm{Y}}\), \(f_{20\mathrm{Y},30\mathrm{Y}}\), \(f_{20\mathrm{Y},40\mathrm{Y}}\) and \(f_{20\mathrm{Y},50\mathrm{Y}}\) & 0.1455\\
\bottomrule
\end{tabular}
\end{table}

\subsection{Shocks and finite differences}%
\label{sec:num-shocks}

Shocks are applied to the inputs and every shocked curve is rebuilt from the shocked inputs and extrapolated anew, so that a shock enters the curve beyond \(x_E\) only through \(e[f]\), in accordance with \zcref{def:func-extra}.
A forward shock \(\phi\) is applied by adding \(y[\phi]\) to the input spot rates, using the closed-form formulae of \zcref{sec:boxes, sec:hats}, while a spot shock is added directly to the input spot rates.

\paragraph*{Fine grid.}
For the first-order key-rate sensitivities we use the key maturities \(1, 2, 3, 5, 7, 10, 15\), and \(20\)Y, extended by \(30, 40\), and \(50\)Y for EIOPA LLFR, the only method with inputs beyond \(20\)Y.
The last hat is the \(20\)Y hat, or the \(50\)Y hat for EIOPA LLFR.
For the boxes, the last key maturity is \(15\)Y, or \(40\)Y for EIOPA LLFR, so that the last bucket is \(15\)Y+, or \(40\)Y+.

\paragraph*{Coarse grid.}
Second-order sensitivities require four revaluations for every pair of key-rate shocks, and on the fine grid the symmetric matrix of second derivatives has up to \(66\) distinct entries.
We therefore use a coarse grid of four buckets, namely \(0\)--\(10\)Y, \(10\)--\(15\)Y, \(15\)--\(20\)Y and \(20\)Y+, with boxes on these buckets and hats with key maturities at \(10\), \(15\), \(20\), and \(30\)Y.
For the methods with inputs up to \(20\)Y, the \(15\)--\(20\)Y bucket is the last fine bucket \(15\)Y+, which contains the \(20\)Y input, and the \(20\)Y+ bucket contains no input.
The last hat is the \(20\)Y hat for these methods and the \(30\)Y hat for EIOPA LLFR.
Each coarse shock is the sum of the corresponding fine shocks, so the coarse shocks again form partitions of unity.
We number the coarse buckets, and likewise the coarse key maturities, by \(k = 1, \dots, 4\).
The last coarse bucket is active only for EIOPA LLFR.
The choice of buckets is guided by the first-order results of \zcref{sec:num-dv01}: the structure that distinguishes the extrapolation methods lies between \(10\)Y and \(20\)Y and beyond \(x_E\).

\paragraph*{Finite differences.}
We write \(V(+\epsilon_j\phi_j + \epsilon_k\phi_k)\) for the present value after shocks of magnitude \(\epsilon_j\), \(\epsilon_k\) in directions \(\phi_j\), \(\phi_k\) of some chosen family.
For a step \(h = 10\)~bp, we compute the first-order sensitivity to the shock \(\phi_k\) by the central differences:
\begin{equation}\label{eq:num-dv01}
\Delta_k \defeq \frac{V(+h\phi_k) - V(-h\phi_k)}{2h},
\qquad
\mathrm{DV01}_k \defeq 10^{-4}\, \Delta_k.
\end{equation}
The \emph{key-rate DV01} is the change in value for a shock of \(1\)~bp, to first order.
It is negative when an upward shock lowers the present value.
For the second-order sensitivities, we use the central differences
\begin{align}
  \Gamma_{kk} &\defeq \frac{V(+h\phi_k) - 2V + V(-h\phi_k)}{h^2},\label{eq:num-gamma-diag}\\
  \Gamma_{jk} &\defeq \frac{1}{4h^2} \bigl[ V(+h\phi_j + h\phi_k) + V(-h\phi_j - h\phi_k) \notag\\
              &\qquad\qquad {} - V(+h\phi_j - h\phi_k) - V(-h\phi_j + h\phi_k) \bigr],\label{eq:num-gamma-cross}
\end{align}
for \(j \neq k\).
The cross difference~\eqref{eq:num-gamma-cross} requires the four curves in which the shocks \(j\) and \(k\) are applied jointly, in the same and in opposite directions.

We write \(D_k\), \(C_{jk}\), and \(E_{jk}\) for the key-rate duration \(D_{\phi_k}(T)\), the key-rate convexity \(C_{\phi_j\phi_k}(T)\), and the excess convexity \(E_{\phi_j\phi_k}(T)\) of \zcref{prop:extra-discount-sens}, and \(D\), \(C\) and \(E\) for their parallel counterparts.
We report estimates \(D_k \approx -\Delta_k/V\) and \(C_{jk} \approx \Gamma_{jk}/V\), so that \(\mathrm{DV01}_k = -10^{-4}\, V D_k\), and likewise for a parallel shift.
We estimate \(E_{jk}\) and \(E\) by applying the differences~\eqref{eq:num-gamma-diag} and~\eqref{eq:num-gamma-cross} to \(\log V\) instead of \(V\), which is identically zero when \(\log V\) is linear in shocks.
Computing these as \(C_{jk} - D_j D_k\) instead would leave a finite-difference bias, which is of order \(D_k^4 h^2\) along the diagonal.
The relative errors of the central differences are approximately \((D_k h)^2/6\) for \(\Delta_k\), \((D_k h)^2/12\) for \(\Gamma_{kk}\), and \((D_j^2 + D_k^2)\,h^2/6\) for \(\Gamma_{jk}\).\footnote{\zcref{sec:num-fd} derives these expressions, compares them with the observed errors, checks whether the key-rate sensitivities add up to the parallel ones, and explains the choice of \(h = 10\)~bp.}

\subsection{First-order sensitivities}%
\label{sec:num-dv01}

\subsubsection*{Parallel shifts}

\zcref{tab:num-parallel-dur} reports the parallel duration for maturities from \(20\) to \(100\)Y.
The parallel shift is the same for all four families of shocks.
The duration grows with the maturity under flat-rate methods and levels off under Smith--Wilson and EIOPA LLFR, as stated in \zcref{cor:long-maturity}.
Under flat-forward and flat-spot, \(D = T\) (\zcref{sec:func-FRX}), and the small differences in \zcref{tab:num-parallel-dur} are finite-difference errors.
Under flat-swap, the long rate \(\ell = \log(1 + R)\) is close to a weighted average of the continuously compounded forward rates between \(10\) and \(20\)Y.
It therefore moves almost one-for-one with a parallel shift, and \(D\) is also close to \(T\) (\(60.13\) at \(60\)Y).
Under Smith--Wilson and EIOPA LLFR, the extrapolated forward curve converges to \(\UFR^c\), which does not move with the shock, and the duration is bounded in the maturity.
For EIOPA LLFR, \(D = x_E + (1 - \exp({-\alpha(T - x_E)}))/\alpha\) by~\eqref{eq:eiopa-duration}, with the limit \(x_E + 1/\alpha = 29.1\).
Smith--Wilson behaves similarly.
From \(60\)Y to \(100\)Y, the duration barely rises from \(29.14\) to \(29.26\) under Smith--Wilson and from \(29.00\) to \(29.11\) under EIOPA LLFR.
At \(60\)Y, this is about half of the maturity, so that the parallel DV01 of the \(60\)Y cash flow is about half of that under flat-forward.

\begin{table}[htbp]
\centering
\footnotesize%
\caption{Parallel durations \(D\) of unit liability cash flows due at \(T\).}%
\label{tab:num-parallel-dur}
\setlength{\tabcolsep}{4pt}
\begin{tabular}{lrrrrrr}
\toprule
Maturity & \(T\) & Flat-fwd & Flat-swap & Flat-spot & Smith--Wilson & EIOPA LLFR\\
\midrule
20Y & 20.01 & \(20.02\) & \(20.02\) & \(20.02\) & \(20.02\) & \(20.02\)\\
30Y & 30.02 & \(30.03\) & \(30.04\) & \(30.03\) & \(26.15\) & \(26.08\)\\
40Y & 40.03 & \(40.04\) & \(40.07\) & \(40.04\) & \(28.22\) & \(28.10\)\\
60Y & 60.04 & \(60.08\) & \(60.13\) & \(60.08\) & \(29.14\) & \(29.00\)\\
100Y & 100.07 & \(100.23\) & \(100.34\) & \(100.23\) & \(29.26\) & \(29.11\)\\
\bottomrule
\end{tabular}
\end{table}

\subsubsection*{Forward boxes}

\begin{figure}[htbp]
\centering
\includegraphics[width=\textwidth]{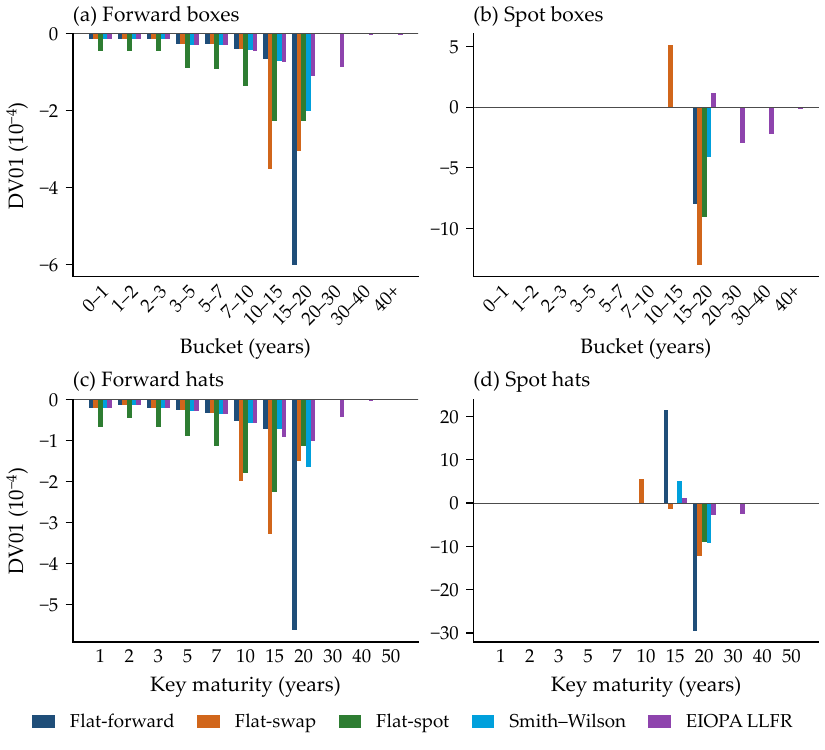}
\caption{Key-rate DV01 of the \(60\)Y cash flow, in units of \(10^{-4}\) per \(1\)~bp, under (a) forward boxes, (b) spot boxes, (c) forward hats and (d) spot hats.}%
\label{fig:num-dv01}
\end{figure}

\zcref{tab:num-dv01-main} reports the key-rate DV01 of the \(60\)Y cash flow under forward boxes and spot hats.
Those under spot boxes and forward hats are reported and discussed in \zcref{sec:num-spot-boxes}.
All four profiles are plotted, on different vertical scales, in \zcref{fig:num-dv01}.
We abbreviate Smith--Wilson as SW.

Under forward boxes, every bucket below \(x_E\) has a non-zero DV01 for all five methods, including the \(0\)--\(1\)Y bucket.
Under forward shocks, every bucket below \(x_E\) thus contributes to the sensitivity of a cash flow beyond \(x_E\).
The reason is the first term, \(\Phi(x_E)\), of the duration~\eqref{eq:extra-duration}, which is common to all methods: by~\eqref{eq:extra-discount-factored}, every extrapolated discount factor is anchored at \(g(x_E)\).
A forward box on \([a,b)\) with \(b \le x_E\) multiplies \(g(x_E)\) by \(\e^{-(b-a)\epsilon}\), and this change is passed on to \(\bar g(T)\) whether or not the extrapolated forward rates respond to the shock.

For a bucket that contains none of the inputs on which \(e[f]\) depends, this is the only effect, and the DV01 is proportional to the width of the bucket, namely \(-10^{-4}\,\bar g(60\mathrm{Y})\) per year of width.\footnote{The small differences between, for example, the \(0\)--\(1\)Y and \(1\)--\(2\)Y buckets are due to leap days.}
Under flat-forward, Smith--Wilson and EIOPA LLFR, this is the case for all buckets below \(15\)Y, and under flat-swap for those below \(10\)Y, the start of its swap window (\zcref{rem:flat-family}).
For Smith--Wilson, it holds to the precision shown.
Under flat-spot, every bucket has three times this sensitivity per year of width.
This method keeps the spot rate constant beyond \(x_E\), so that \(\bar g(60\mathrm{Y}) = \exp(-60\mathrm{Y}\,y(x_E)) = \exp(-3\int_0^{x_E} f(s)\,ds)\), and each input forward rate enters the \(60\)Y discount factor three times.

The methods differ most on the buckets that contain the inputs on which \(e[f]\) depends.
Under flat-forward, \(\ell\) is the forward rate of the last input month, so the \(15\)--\(20\)Y box shifts both \(\int_0^{x_E} f(s)\,ds\) by \(5\epsilon\) and \(\ell\) by \(\epsilon\).
By~\eqref{eq:FRX-sens}, its key-rate duration is therefore approximately \(5 + 40 = 45\), and its DV01 of \(-6.009\) accounts for \(75\%\) of the total of \(-8.011\) (in units of \(10^{-4}\)).
For a cash flow due at \(T\), the key-rate duration becomes \(5 + (T - x_E)\), so that this concentration grows with the maturity.
Under flat-swap, \(\ell\) is computed from the \(10\mathrm{Y}\times 10\mathrm{Y}\) swap rate, so the exposure is spread over the \(10\)--\(15\)Y and \(15\)--\(20\)Y buckets.
Their sum, \(-6.567\), is close to that of flat-forward, \(-6.676\).

Under Smith--Wilson and EIOPA LLFR, the long end of the curve is tied to the prescribed \(\UFR\), and the total DV01, \(-4.146\) and \(-4.219\), is about half of that of the flat-rate methods, as for the parallel shift.
EIOPA LLFR is the only method with non-zero DV01 beyond \(20\)Y (\(20\)--\(30\)Y: \(-0.875\)), because \(0.71\) of its \(\LLFR\) weights lie on the forward rates \(f_{20\mathrm{Y},25\mathrm{Y}}\), \(f_{20\mathrm{Y},30\mathrm{Y}}\), \(f_{20\mathrm{Y},40\mathrm{Y}}\) and \(f_{20\mathrm{Y},50\mathrm{Y}}\) beyond \(x_E\).
By~\eqref{eq:Gat-eiopa-kappa}, a unit rise in the \(\LLFR\) lowers \(\log \bar g(60\mathrm{Y})\) by \(\int_{x_E}^{60\mathrm{Y}} \e^{-\alpha(x - x_E)}\,dx = 8.98\).
On the coarse grid, the key-rate durations are therefore approximately \(5 + 0.29 \cdot 8.98 = 7.60\) for the \(15\)--\(20\)Y bucket and \(0.71 \cdot 8.98 = 6.38\) for the \(20\)Y+ bucket, in close agreement with the values \(7.61\) and \(6.38\) in \zcref{tab:num-conv-fwd-box}.

\subsubsection*{Spot hats}

By~\eqref{eq:def-inducer}, the spot hat \(h_k\) is the shock \(h_k + x\,h_k'\) of the market curve, which near \(x_E\) is dominated by the slope term (\zcref{fig:hat-inducer}).
The \(20\)Y hat raises the forward rates between \(15\)Y and \(20\)Y by \(3\) to \(5\) times the shock size, and the \(15\)Y hat lowers them by \(2\) to \(4\) times.
Methods whose extrapolation depends on forward rates near \(x_E\) therefore have large DV01 of opposite sign on these two hats.
Under flat-forward, where \(\ell\) is the last input forward rate, they are the largest DV01 of all four families of shocks.
Flat-spot, by contrast, depends only on \(y(x_E)\), which the \(20\)Y hat moves by \(\epsilon\), so that its spot-hat DV01 equals its spot-box DV01, \(-9.029\) (\zcref{tab:num-dv01-app}).

The flat-forward values can be checked by hand.
Under flat-forward, \(\log \bar g(60\mathrm{Y}) \approx -20\,y(20\mathrm{Y}) - 40\,\ell\), so that \(D_k \approx 20\,\Delta y(20\mathrm{Y}) + 40\,\Delta\ell\), with \(\Delta\) the change per unit shock.
The spot hat \(h_k\) moves \(y(20\mathrm{Y})\) by \(h_k(20\mathrm{Y})\) and \(\ell\) by about \(h_k(20\mathrm{Y}) + 20\,h_k'\), with \(h_k'\) the slope of the hat between \(15\)Y and \(20\)Y.
The \(20\)Y hat has \(h_k(20\mathrm{Y}) = 1\) and slope \(1/5\), so that \(\Delta\ell = 1 + 20/5 = 5\) and \(D_k \approx 20 \times 1 + 40 \times 5 = 220\).
The \(15\)Y hat has \(h_k(20\mathrm{Y}) = 0\) and slope \(-1/5\), so that \(\Delta\ell = 20 \times (-1/5) = -4\) and \(D_k \approx 40 \times (-4) = -160\).
These approximations agree with the key-rate durations of \(221.28\) and \(-160.15\) in \zcref{tab:num-conv-spot-hat}, which correspond to DV01 of \(-29.518\) and \(21.364\).

Because the flat-forward DV01 are large and of opposite sign, their sum is sensitive to how they are computed.
The key-rate durations add up to the parallel duration, but the central-difference DV01 add up to the parallel DV01 only up to their finite-difference error.
This error grows with \((D_k h)^2\) and is therefore largest for spot hats under flat-forward (\zcref{sec:num-fd}).
The same mechanism makes large spot-hat shocks extreme: under flat-forward, a \(-100\)~bp \(20\)Y spot hat lowers the long rate by about \(5\) percentage points, to \(-1.5\%\), and raises \(\bar g(60\mathrm{Y})\) from \(0.133\) to \(1.20\).

\begin{table}[htbp]
\centering
\footnotesize
\caption{Key-rate DV01 of the \(60\)Y cash flow under forward boxes (left) and spot hats (right), in units of \(10^{-4}\) per \(1\)~bp.
  Hats are labelled by their key maturity.}%
\label{tab:num-dv01-main}
\setlength{\tabcolsep}{3.2pt}
\begin{adjustbox}{max width=\textwidth}
\begin{tabular}{lrrrrr@{\hspace{10pt}}lrrrrr}
\toprule
\multicolumn{6}{c}{Forward box} & \multicolumn{6}{c}{Spot hat}\\
\cmidrule(lr){1-6}\cmidrule(lr){7-12}
Bucket & Flat-fwd & Flat-swap & Flat-spot & SW & EIOPA LLFR & Hat & Flat-fwd & Flat-swap & Flat-spot & SW & EIOPA LLFR\\
\midrule
0--1Y & \(-0.133\) & \(-0.131\) & \(-0.451\) & \(-0.142\) & \(-0.146\) & 1Y & \(0\) & \(0\) & \(0\) & \(0.000\) & \(0\)\\
1--2Y & \(-0.134\) & \(-0.131\) & \(-0.452\) & \(-0.143\) & \(-0.146\) & 2Y & \(0\) & \(0\) & \(0\) & \(0.000\) & \(0\)\\
2--3Y & \(-0.133\) & \(-0.131\) & \(-0.451\) & \(-0.142\) & \(-0.146\) & 3Y & \(0\) & \(0\) & \(0\) & \(0.000\) & \(0\)\\
3--5Y & \(-0.267\) & \(-0.262\) & \(-0.902\) & \(-0.285\) & \(-0.291\) & 5Y & \(0\) & \(0\) & \(0\) & \(0.000\) & \(0\)\\
5--7Y & \(-0.267\) & \(-0.263\) & \(-0.903\) & \(-0.285\) & \(-0.291\) & 7Y & \(0\) & \(0\) & \(0\) & \(0.000\) & \(0\)\\
7--10Y & \(-0.401\) & \(-0.394\) & \(-1.354\) & \(-0.427\) & \(-0.437\) & 10Y & \(0\) & \(5.632\) & \(0\) & \(0.000\) & \(0\)\\
10--15Y & \(-0.667\) & \(-3.509\) & \(-2.256\) & \(-0.712\) & \(-0.728\) & 15Y & \(21.364\) & \(-1.354\) & \(0\) & \(5.182\) & \(1.137\)\\
15--20Y & \(-6.009\) & \(-3.058\) & \(-2.256\) & \(-2.010\) & \(-1.107\) & 20Y & \(-29.518\) & \(-12.179\) & \(-9.029\) & \(-9.329\) & \(-2.723\)\\
20--30Y & \(0\) & \(0\) & \(0\) & \(0\) & \(-0.875\) & 30Y & \(0\) & \(0\) & \(0\) & \(0\) & \(-2.463\)\\
30--40Y & \(0\) & \(0\) & \(0\) & \(0\) & \(-0.039\) & 40Y & \(0\) & \(0\) & \(0\) & \(0\) & \(-0.105\)\\
40Y+ & \(0\) & \(0\) & \(0\) & \(0\) & \(-0.013\) & 50Y & \(0\) & \(0\) & \(0\) & \(0\) & \(-0.065\)\\
\midrule
Sum & \(-8.011\) & \(-7.879\) & \(-9.024\) & \(-4.146\) & \(-4.219\) & Sum & \(-8.155\) & \(-7.900\) & \(-9.029\) & \(-4.147\) & \(-4.219\)\\
\bottomrule
\end{tabular}
\end{adjustbox}
\end{table}

\subsection{Second-order sensitivities}%
\label{sec:num-convexity}

\subsubsection*{Parallel shifts}

\zcref{tab:num-parallel} reports parallel convexity and excess convexity for the same maturities.
Parallel convexity is driven by parallel duration: by~\eqref{eq:conv-decomp}, \(C = D^2 + E\), and excess convexity \(E\) is negligible, except for Smith--Wilson.
Under flat-forward and flat-spot, \(D = T\) and \(E = 0\), so that \(C = T^2\).
At \(60\)Y we obtain \(C = 3606.0\) against \(T^2 = 3604.9\), a ratio of \(1.0003\), which equals the finite-difference factor \(1 + (Th)^2/12\) at \(T = 60\)Y.
Since the parallel durations of Smith--Wilson and EIOPA LLFR are about half of the maturity (\zcref{tab:num-parallel-dur}), their parallel convexities of the \(60\)Y cash flow, \(765.5\) and \(840.7\), are \(4.3\) to \(4.7\) times smaller than under flat-forward.
EIOPA LLFR is affine, so that \(E = 0\) and \(C = D^2\) up to finite-difference error.
For Smith--Wilson, the negative excess convexity discussed below contributes to the reduction.

Smith--Wilson is the only method with a material parallel excess convexity, because it is affine in the discount factors but not in the forward curve (\zcref{sec:smith-wilson}): \(E = -83.7\) at \(60\)Y.
Being negative, it offsets part of the term \(D^2\), so that \(C = 765.5\) against \(D^2 \approx 849.4\), up to finite-difference error.
Under flat-swap, \(\ell[f] = \log(1 + R)\) is also non-linear in \(f\), because the annuity weights of the swap rate depend on \(f\).
In the parallel direction, however, this non-linearity is negligible: \(E\) is at most \(0.2\) up to \(100\)Y, so that \(C \approx D^2\) (\(3613.0\) at \(60\)Y), as for the affine methods.
Under key-rate shocks it is material, as discussed below.

\begin{table}[htbp]
\centering
\footnotesize
\caption{Parallel and excess convexities of unit liability cash flows due at \(T\).}%
\label{tab:num-parallel}
\setlength{\tabcolsep}{4pt}
\begin{tabular}{lrrrrrr}
\toprule
Maturity & \(T^2\) & Flat-fwd & Flat-swap & Flat-spot & SW & EIOPA LLFR\\
\midrule
\multicolumn{7}{l}{\emph{Parallel convexity} \(C\)}\\
20Y & 400.5 & \(400.6\) & \(400.8\) & \(400.6\) & \(400.6\) & \(400.6\)\\
30Y & 901.3 & \(901.4\) & \(902.5\) & \(901.4\) & \(645.6\) & \(680.3\)\\
40Y & 1602.2 & \(1602.4\) & \(1605.0\) & \(1602.4\) & \(728.5\) & \(789.6\)\\
60Y & 3604.9 & \(3606.0\) & \(3613.0\) & \(3606.0\) & \(765.5\) & \(840.7\)\\
100Y & 10013.2 & \(10021.5\) & \(10043.6\) & \(10021.5\) & \(770.0\) & \(847.1\)\\
\midrule
\multicolumn{7}{l}{\emph{Parallel excess convexity} \(E\)}\\
20Y &  & \(0\) & \(0\) & \(0\) & \(0\) & \(0\)\\
30Y &  & \(0\) & \(0.0\) & \(0\) & \(-37.9\) & \(0\)\\
40Y &  & \(0\) & \(0.1\) & \(0\) & \(-67.7\) & \(0\)\\
60Y &  & \(0\) & \(0.1\) & \(0\) & \(-83.7\) & \(0\)\\
100Y &  & \(0\) & \(0.2\) & \(0\) & \(-85.8\) & \(0\)\\
\bottomrule
\end{tabular}
\end{table}

\subsubsection*{Key-rate convexities}

\zcref{tab:num-conv-fwd-box} reports the coarse-grid key-rate durations, key-rate convexities and excess convexities of the \(60\)Y cash flow under forward boxes.
The other families of shocks are reported in \zcref{tab:num-conv-fwd-hat,tab:num-conv-spot-box,tab:num-conv-spot-hat} in the appendix.
For flat-forward, flat-spot and EIOPA LLFR, the excess convexity vanishes (it is at most \(9\times 10^{-8}\) in absolute value across all families of shocks), so that \(C_{jk} = D_j D_k\) for all \(j\) and \(k\) up to finite-difference error.
For these methods, the second-order key-rate risk of a single cash flow is fully determined by its key-rate durations, and the convexity of a portfolio of liability cash flows is determined by the key-rate durations of the discount factors at its payment dates.

The cross convexities, however, are large and cannot be ignored.
Under flat-forward, for instance, the cross convexity \(C_{31} = 450.8\) between the \(15\)--\(20\)Y and \(0\)--\(10\)Y buckets is more than four times the diagonal entry \(C_{11} = 100.2\) of the \(0\)--\(10\)Y bucket, and the diagonal entries alone sum to \(2153.2\), which is only \(60\%\) of the parallel convexity \(3606.0\).

For flat-swap and Smith--Wilson, excess convexity is concentrated in buckets on which \(e[f]\) depends.
Under forward boxes, flat-swap has \(E_{22} = -51.0\), \(E_{33} = 48.4\), and \(E_{23} = 1.4\) on the \(10\)--\(15\)Y and \(15\)--\(20\)Y buckets, which lie inside the window of its swap rate, whereas Smith--Wilson places essentially its entire excess convexity, \(-83.7\), on the \(15\)--\(20\)Y bucket.
The flat-swap entries are of opposite sign and nearly cancel in the parallel direction.
A shock to part of the swap window moves some of the forward rates that \(R\) averages and also changes their annuity weights relative to the others.
Under a parallel shift, all forward rates in the window move equally, so that the change in the weights does not affect \(R\) to second order.

Spot shocks generally produce larger key-rate and excess convexities than forward shocks, because the shock \(\psi + x\,\psi'\) of the market curve that corresponds to a spot shock \(\psi\) is amplified by the maturity \(x\) wherever \(\psi\) changes.
For example, flat-swap has an excess convexity of \(171.5\) on the \(15\)--\(20\)Y spot box, against \(48.4\) on the forward box.
Spot hats produce larger excess convexities than spot boxes.
The \(15\)--\(20\)Y spot box changes the forward rates mainly at its left edge for the methods with inputs up to \(20\)Y, whereas the \(20\)Y spot hat changes them by \(3\) to \(5\)  times the shock up to \(x_E\), where \(e[f]\) depends most on the curve.

\begin{table}[htbp]
\centering
\footnotesize
\caption{Key-rate durations, key-rate convexities, and excess convexities of the \(60\)Y cash flow under forward boxes on the coarse grid.}%
\label{tab:num-conv-fwd-box}
\setlength{\tabcolsep}{3.5pt}
\begin{adjustbox}{max width=\textwidth}
\begin{tabular}{llr@{\hspace{8pt}}rrrr@{\hspace{8pt}}rrrr}
\toprule
 & & & \multicolumn{4}{c}{\(C_{jk} = \Gamma_{jk}/V\)} & \multicolumn{4}{c}{\(E_{jk}\)}\\
\cmidrule(lr){4-7}\cmidrule(lr){8-11}
Method & Bucket \(j\) & \(D_j\) & 0--10Y & 10--15Y & 15--20Y & 20Y+ & 0--10Y & 10--15Y & 15--20Y & 20Y+\\
\midrule
Flat-forward & 0--10Y & \(10.01\) & \(100.2\) & \(50.1\) & \(450.8\) & \(0\) & \(0\) & \(0\) & \(0\) & \(0\)\\
 & 10--15Y & \(5.00\) & \(50.1\) & \(25.0\) & \(225.4\) & \(0\) & \(0\) & \(0\) & \(0\) & \(0\)\\
 & 15--20Y & \(45.05\) & \(450.8\) & \(225.4\) & \(2028.1\) & \(0\) & \(0\) & \(0\) & \(0\) & \(0\)\\
 & 20Y+ & \(0\) & \(0\) & \(0\) & \(0\) & \(0\) & \(0\) & \(0\) & \(0\) & \(0\)\\
\midrule
Flat-swap & 0--10Y & \(10.01\) & \(100.2\) & \(267.9\) & \(233.5\) & \(0\) & \(0\) & \(0\) & \(0\) & \(0\)\\
 & 10--15Y & \(26.77\) & \(267.9\) & \(665.4\) & \(625.8\) & \(0\) & \(0\) & \(-51.0\) & \(1.4\) & \(0\)\\
 & 15--20Y & \(23.33\) & \(233.5\) & \(625.8\) & \(592.5\) & \(0\) & \(0\) & \(1.4\) & \(48.4\) & \(0\)\\
 & 20Y+ & \(0\) & \(0\) & \(0\) & \(0\) & \(0\) & \(0\) & \(0\) & \(0\) & \(0\)\\
\midrule
Flat-spot & 0--10Y & \(30.03\) & \(901.5\) & \(450.7\) & \(450.7\) & \(0\) & \(0\) & \(0\) & \(0\) & \(0\)\\
 & 10--15Y & \(15.01\) & \(450.7\) & \(225.3\) & \(225.3\) & \(0\) & \(0\) & \(0\) & \(0\) & \(0\)\\
 & 15--20Y & \(15.01\) & \(450.7\) & \(225.3\) & \(225.3\) & \(0\) & \(0\) & \(0\) & \(0\) & \(0\)\\
 & 20Y+ & \(0\) & \(0\) & \(0\) & \(0\) & \(0\) & \(0\) & \(0\) & \(0\) & \(0\)\\
\midrule
Smith--Wilson & 0--10Y & \(10.01\) & \(100.2\) & \(50.1\) & \(141.4\) & \(0\) & \(0.0\) & \(0.0\) & \(0.0\) & \(0\)\\
 & 10--15Y & \(5.00\) & \(50.1\) & \(25.0\) & \(70.7\) & \(0\) & \(0.0\) & \(0.0\) & \(0.0\) & \(0\)\\
 & 15--20Y & \(14.13\) & \(141.4\) & \(70.7\) & \(115.9\) & \(0\) & \(0.0\) & \(0.0\) & \(-83.7\) & \(0\)\\
 & 20Y+ & \(0\) & \(0\) & \(0\) & \(0\) & \(0\) & \(0\) & \(0\) & \(0\) & \(0\)\\
\midrule
EIOPA LLFR & 0--10Y & \(10.01\) & \(100.2\) & \(50.1\) & \(76.1\) & \(63.8\) & \(0\) & \(0\) & \(0\) & \(0\)\\
 & 10--15Y & \(5.00\) & \(50.1\) & \(25.0\) & \(38.1\) & \(31.9\) & \(0\) & \(0\) & \(0\) & \(0\)\\
 & 15--20Y & \(7.61\) & \(76.1\) & \(38.1\) & \(57.9\) & \(48.5\) & \(0\) & \(0\) & \(0\) & \(0\)\\
 & 20Y+ & \(6.38\) & \(63.8\) & \(31.9\) & \(48.5\) & \(40.6\) & \(0\) & \(0\) & \(0\) & \(0\)\\
\bottomrule
\end{tabular}
\end{adjustbox}
\end{table}

\subsection{P\&L explain and hedging}%
\label{sec:num-pl}\label{sec:num-hedging}

P\&L explain decomposes the change in present value under a specified scenario into the contributions of each sensitivity and an unexplained remainder.
\zcref{tab:num-pl} does this for shocks \(\epsilon = \pm 100\)~bp of the \(15\)--\(20\)Y forward box, using the coarse-grid \(\Delta_k\) and \(\Gamma_{kk}\).
The first-order explain is \(\Delta_k \epsilon\), the second-order explain is \(\tfrac{1}{2} \Gamma_{kk} \epsilon^2\), and the unexplained part is the difference between the full revaluation and their sum, which collects terms of third and higher order.
For a shock of this size, the first-order explain alone is not sufficient, but adding the second-order explain leaves only a small unexplained part.

For flat-forward and \(+100\)~bp, the first-order explain \(-0.0601\) overstates the fall in present value.
Adding the second-order explain \(0.0135\) brings the total close to the full revaluation \(-0.0484\), leaving \(-0.0018\) unexplained.
The unexplained part is largest for flat-forward, whose \(60\)Y cash flow has the largest duration on this bucket.
The second-order explain can be split as in~\eqref{eq:conv-decomp}: for flat-swap and \(+100\)~bp, it consists of \(\tfrac{1}{2} D_k^2 \epsilon^2 V = 0.00357\) from the product of the durations and \(\tfrac{1}{2} E_{kk} \epsilon^2 V = 0.00032\) from the excess convexity, which together give \(0.0039\).

\begin{table}[htbp]
\centering
\footnotesize
\caption{P\&L explain of the \(60\)Y cash flow under a \(\pm 100\)~bp shock of the \(15\)--\(20\)Y forward box. \emph{Full} is the full revaluation, and entries \(0.0000\) are smaller than the rounding.}%
\label{tab:num-pl}
\setlength{\tabcolsep}{3.5pt}
\begin{adjustbox}{max width=\textwidth}
\begin{tabular}{lrrrrr@{\hspace{10pt}}rrrrr}
\toprule
 & \multicolumn{5}{c}{\(+100\)~bp} & \multicolumn{5}{c}{\(-100\)~bp}\\
\cmidrule(lr){2-6}\cmidrule(lr){7-11}
Method & 1st order & 2nd order & Explained & Full & Unexplained & 1st order & 2nd order & Explained & Full & Unexplained\\
\midrule
Flat-forward & \(-0.0601\) & \(0.0135\) & \(-0.0466\) & \(-0.0484\) & \(-0.0018\) & \(0.0601\) & \(0.0135\) & \(0.0736\) & \(0.0759\) & \(0.0023\)\\
Flat-swap & \(-0.0306\) & \(0.0039\) & \(-0.0267\) & \(-0.0270\) & \(-0.0003\) & \(0.0306\) & \(0.0039\) & \(0.0345\) & \(0.0348\) & \(0.0004\)\\
Flat-spot & \(-0.0226\) & \(0.0017\) & \(-0.0209\) & \(-0.0209\) & \(-0.0001\) & \(0.0226\) & \(0.0017\) & \(0.0242\) & \(0.0243\) & \(0.0001\)\\
Smith--Wilson & \(-0.0201\) & \(0.0008\) & \(-0.0193\) & \(-0.0193\) & \(0.0000\) & \(0.0201\) & \(0.0008\) & \(0.0209\) & \(0.0209\) & \(0.0000\)\\
EIOPA LLFR & \(-0.0111\) & \(0.0004\) & \(-0.0106\) & \(-0.0107\) & \(0.0000\) & \(0.0111\) & \(0.0004\) & \(0.0115\) & \(0.0115\) & \(0.0000\)\\
\bottomrule
\end{tabular}
\end{adjustbox}
\end{table}

The differences in key-rate DV01 translate directly into different hedges.
As an example, we hedge the \(15\)--\(20\)Y forward-box DV01 of the \(60\)Y cash flow with a \(20\)Y zero-coupon bond.
Since all five methods fit the same inputs up to \(x_E\), under every method, this bond has the same value \(g(20\mathrm{Y}) = 0.5317\), the same key-rate duration \(5.00\), equal to the length of the box, and the same DV01 of \(-2.660\) (in units of \(10^{-4}\)).
The number of \(20\)Y bonds per unit of the \(60\)Y cash flow that offsets the \(15\)--\(20\)Y DV01 is \(2.26\) under flat-forward, \(1.15\) under flat-swap, \(0.85\) under flat-spot, \(0.76\) under Smith--Wilson, and \(0.42\) under EIOPA LLFR.
While present values lie between \(0.1311\) and \(0.1503\), hedge ratios differ by a factor of \(5.4\).
This hedge offsets the DV01 of the \(15\)--\(20\)Y bucket only, while DV01 for other buckets remains open.
It also offsets only part of the second-order term: for a \(\pm 100\)~bp shock of the \(15\)--\(20\)Y forward box, the \(20\)Y bonds offset \(11\%\) of the second-order explain of the \(60\)Y cash flow in \zcref{tab:num-pl} under flat-forward, and \(66\%\) under EIOPA LLFR.

\subsection{Summary}%
\label{sec:num-summary}

We summarise the main findings of this section.
\begin{enumerate}
\item The five methods fit the same market data and differ moderately in value: the \(60\)Y cash flow is valued between \(0.1311\) and \(0.1503\).
Key-rate DV01 differs far more.
Hedging the \(15\)--\(20\)Y forward-box DV01 with a \(20\)Y zero-coupon bond, for example, requires between \(0.42\) and \(2.26\) bonds per unit cash flow.

\item Under forward shocks, every bucket below \(x_E\) contributes to the sensitivity of a cash flow beyond \(x_E\), because every extrapolated discount factor is anchored at \(g(x_E)\).
This is the term \(\Phi(x_E)\) in \zcref{prop:extra-discount-sens}.
Under spot shocks, only the buckets that contain \(x_E\) or an input on which the extrapolation depends contribute, and under Smith--Wilson these are in principle all buckets.
They move the forward rates at the bucket edges by large amounts, however, and their sensitivities depend on the treatment of inputs at bucket boundaries, sometimes even in sign (\zcref{sec:num-spot-boxes}).

\item Under flat-rate methods, the long rate responds to the market and the parallel duration of a cash flow (nearly) equals its own maturity.
Under methods prescribing convergence to a \(\UFR\), the duration is bounded in the maturity (\zcref{cor:long-maturity}), by \(x_E + 1/\alpha = 29.1\)~years for EIOPA LLFR.
This roughly halves the first-order sensitivity of the \(60\)Y cash flow and, relative to flat-forward, reduces parallel convexity by a factor of \(4.3\) to \(4.7\).

\item Flat-rate methods differ in the window of the market curve from which the long rate is computed (\zcref{rem:flat-family}).
The part of the duration that grows with maturity falls on the buckets inside this window: the last bucket before \(x_E\) under flat-forward, where it accounts for \(75\%\) of the DV01 of the \(60\)Y cash flow, the buckets from \(10\) to \(20\)Y under flat-swap, and all buckets, in proportion to their width, under flat-spot.

\item For affine methods (flat-forward, flat-spot and EIOPA LLFR), the excess convexity vanishes, and the key-rate convexities of each liability cash flow satisfy \(C_{jk} = D_j D_k\).

\item Smith--Wilson, which is affine in the discount factors to which it is fit, but not in the forward curve, generates excess convexity (\(-83.7\) for a parallel shift at \(60\)Y), concentrated on the last bucket before \(x_E\).
Flat-swap exhibits almost none for a parallel shift, but under key-rate shocks it has excess convexities of opposite sign on the buckets within its swap window.
\end{enumerate}

\section{Conclusion}%
\label{sec:conclusion}

We have described an extrapolation method as a map that sends the market curve to its continuation beyond the extrapolation point, and derived first- and second-order sensitivities of extrapolated discount factors.
The duration of a cash flow beyond the extrapolation point is the sum of a term that is common to all methods, because every extrapolated discount factor is anchored at the discount factor for \(x_E\), and the accumulated response of the extrapolated forward rates, which varies by method.
Convexity is the product of two durations plus an excess convexity term, which vanishes for methods that are affine in the forward curve.
At long maturities, what matters is whether the long rate of the method responds to the market: if it does, duration grows in proportion to the maturity, while if convergence to a fixed long rate is prescribed, then the duration is bounded.

On euro swap data, five extrapolation methods fit the same market data, differ moderately in the value of a distant cash flow, and differ widely in their sensitivities and implied hedges (\zcref{sec:num-summary}).
These differences follow from two choices.
The first is whether the long rate is prescribed.
As discussed, prescribing convergence to an ultimate forward rate makes extrapolated values less sensitive to the market and bounds the parallel duration of distant cash flows, whereas a market-based long rate assigns a parallel duration (nearly) equal to the maturity of that cash flow.
The second choice is that of the market rates from which the extrapolated curve is computed.
The EIOPA LLFR method is not \(x_E\)-local: most of the weighting in the last liquid forward rate is placed on market rates for maturities beyond the extrapolation point, which the same method does not use for discounting.
Flat-rate methods use the market curve up to \(x_E\) only, differing in how forward rates below \(x_E\) are weighted.
A short window, as in flat-forward with the last monthly forward rate, concentrates most of the sensitivity of a distant cash flow on the last bucket before \(x_E\) and makes the long rate depend on that single forward rate.
A window that covers the whole curve, as in flat-spot, lets short-term rates determine the long rate.
An intermediate window, as in flat-swap, spreads the sensitivity over the window and ties the long rate to a traded instrument, which introduces a small excess convexity due to non-linearity.

The analysis in this paper was static, as at a fixed valuation date.
We studied extrapolation methods as valuation rules for maturities at which there are no market data to constrain the path of the discount curve.
We derived sensitivities based on such rules, on which regulatory reporting, capital requirements, and hedging is based.
Whether the extrapolated curves of successive dates are consistent with an arbitrage-free model is a different question, which we do not address (see \zcref{rem:static-view}).
Extrapolation with an estimated dynamic model, as in \textcite{ChristensenLopezMussche2022}, is another possibility that lies outside of the scope of this paper.
However, one natural extension would be to extend our empirical analysis beyond a single cross section, comparing the stability of extrapolated values over time, as well as the stability and performance of the hedges that various methods imply.

\printbibliography

\appendix

\section{Proofs}%
\label{sec:proofs}

\begin{lemma}\label{lem:extra-Gat-barf-f}
Let \(e\) be an extrapolation method that satisfies \zcref{ass:regularity}, and let \(f \in \Dcal\).
Then the following hold.
\begin{enumerate}[(i)]
\item The variations \(\delta e[f \mid \phi_1](s)\) and \(\delta^2 e[f \mid \phi_1, \phi_2](s)\) exist for all \(\phi_1, \phi_2 \in \Hcal\) and \(s \ge 0\).
They are Borel measurable and locally bounded in \(s\).
The first variation is linear in \(\phi_1\), and the second variation is bilinear and symmetric in \((\phi_1,\phi_2)\).
\item For all \(\phi_1, \phi_2 \in \Hcal\) and \(S \ge 0\), the function
\begin{equation}
I(\epsilon,\eta) \defeq \int_0^S e[f + \epsilon \phi_1 + \eta \phi_2](s)\,ds
\end{equation}
is twice continuously differentiable in a neighbourhood of the origin in \(\R^2\), and
\begin{equation}\label{eq:diff-under-integral}
\begin{aligned}
\partial_\epsilon I(0,0) &= \int_0^S \delta e[f \mid \phi_1](s)\,ds,\\
\partial_\eta \partial_\epsilon I(0,0) &= \int_0^S \delta^2 e[f \mid \phi_1,\phi_2](s)\,ds .
\end{aligned}
\end{equation}
\item If \(e\) is affine, then \(\delta^2 e[f \mid \phi_1, \phi_2] = 0\) for all \(\phi_1, \phi_2 \in \Hcal\).
\end{enumerate}
\end{lemma}

\begin{proof}
(i)
Fix \(s \ge 0\), let \(\phi_1, \phi_2, \phi_3 \in \Hcal\), and let \(F\) denote the function~\eqref{eq:def-section} for \(n = 3\), which is twice continuously differentiable on a neighbourhood \(U\) of the origin in \(\R^3\).
For \(a, b \in \R\), the chain rule gives
\begin{align}
  \delta e[f \mid a \phi_1 + b \phi_2](s)
  &= \frac{d}{dt} F(ta, tb, 0) \Big|_{t=0} = a\, \partial_1 F(0) + b\, \partial_2 F(0)\\
  &= a\, \delta e[f \mid \phi_1](s) + b\, \delta e[f \mid \phi_2](s),
\end{align}
so that the first variation exists and is linear.
The same argument at the base point \(f + \eta \phi_3 \in \Dcal\) gives \(\delta e[f + \eta \phi_3 \mid a \phi_1 + b \phi_2](s) = a\, \partial_1 F(0,0,\eta) + b\, \partial_2 F(0,0,\eta)\) for small \(\abs{\eta}\).
Differentiating in \(\eta\) at \(\eta = 0\) yields
\begin{equation}
\delta^2 e[f \mid a \phi_1 + b \phi_2, \phi_3](s) = a\, \partial_3 \partial_1 F(0) + b\, \partial_3 \partial_2 F(0),
\end{equation}
so that the second variation exists, is linear in its first argument, and satisfies \(\delta^2 e[f \mid \phi_1, \phi_3](s) = \partial_3 \partial_1 F(0)\).
It is symmetric because mixed partial derivatives of \(F\) commute, hence it is bilinear.
The variations are pointwise limits of difference quotients of càdlàg functions of \(s\), hence Borel measurable, and they are locally bounded by \zcref{ass:regularity}.

(ii)
Let \(F(\epsilon,\eta,s) \defeq e[f + \epsilon\phi_1 + \eta\phi_2](s)\), and let \(U\) be the neighbourhood of \zcref{ass:regularity} for the given \(S\), which we may assume to be convex.
By the mean value theorem, the difference quotients of \(F\) and of its first-order partial derivatives with respect to \((\epsilon,\eta)\) are bounded on \(U \times [0,S]\) by the bounds on the partial derivatives of one order higher.
The dominated convergence theorem therefore allows us to differentiate twice under the integral, and it shows that the resulting second-order partial derivatives of \(I\) are continuous.
Evaluation at the origin gives~\eqref{eq:diff-under-integral}, in view of~(i).

(iii)
Let \(F\) and \(U\) be as in~(i).
If \(e\) is affine, then for every \((a,b,c) \in U\) the function \(t \mapsto F(ta,tb,tc)\) is affine near \(t=0\), because \(f + t\,(a \phi_1 + b \phi_2 + c \phi_3)\) is an affine combination of two elements of \(\Dcal\).
Hence the Hessian of \(F\) at the origin, a symmetric matrix whose quadratic form vanishes, is zero.
\end{proof}

\begin{proof}[Proof of \zcref{prop:extra-discount-sens}]
Fix \(x \ge 0\).
For \((\epsilon,\eta)\) inside a neighbourhood of the origin in \(\R^2\), such that \(f + \epsilon\phi_1 + \eta\phi_2 \in \Dcal\), let
\begin{equation}
G(\epsilon,\eta) \defeq -\log \bar{g}[f + \epsilon\phi_1 + \eta\phi_2](x) = \int_0^x \bar{f}[f + \epsilon\phi_1 + \eta\phi_2](s)\,ds .
\end{equation}
By~\eqref{eq:extra-fwd-bar},
\begin{multline}
G(\epsilon,\eta) = \int_0^{x \wedge x_E} f(s)\,ds + \epsilon\, \Phi_1(x \wedge x_E) + \eta\, \Phi_2(x \wedge x_E) \\
+ \int_0^{(x-x_E)^+} e[f + \epsilon\phi_1 + \eta\phi_2](s)\,ds .
\end{multline}
By \zcref{lem:extra-Gat-barf-f}, \(G\) is twice continuously differentiable near the origin, \(\partial_\epsilon G(0,0)\) equals the right-hand side of~\eqref{eq:extra-duration} for \(\phi = \phi_1\), similarly for \(\partial_\eta G(0,0)\) and \(\phi = \phi_2\), and \(\partial_\eta\partial_\epsilon G(0,0) = -E_{\phi_1\phi_2}(x)\) with \(E_{\phi_1\phi_2}(x)\) given by the right-hand side of~\eqref{eq:log-discount-Gat-f}.
Since \(\bar{g}[f + \epsilon\phi_1 + \eta\phi_2](x) = \exp(-G(\epsilon,\eta))\), we obtain
\begin{equation}
\partial_\epsilon \e^{-G} = - \e^{-G}\, \partial_\epsilon G,
\qquad
\partial_\eta \partial_\epsilon \e^{-G} = \e^{-G} \left( \partial_\epsilon G \, \partial_\eta G - \partial_\eta \partial_\epsilon G \right),
\end{equation}
and evaluation at the origin entails the claims.
The first equality in~\eqref{eq:log-discount-Gat-f} holds because \(\log \bar{g} = -G\), and the last statement follows from \zcref{lem:extra-Gat-barf-f}.
\end{proof}

\begin{proof}[Proof of \zcref{lem:flat-swap-domain}]
If \(\tau_m \ge 1\), the left-hand side of~\eqref{eq:flat-swap-domain} is non-positive while the right-hand side is positive, so \(\Dcal = \Hcal\).
If \(\tau_m < 1\), let \(f \in \Hcal\) and \(f_c \defeq f - c\, \mathbf{1}_{[T_{m-1}, T_m)} \in \Hcal\) for \(c > 0\).
Then \(g[f_c](T_k) = g[f](T_k)\) for \(k < m\) and \(g[f_c](T_m) = g[f](T_m) \exp\left( c\,(T_m - T_{m-1}) \right)\), so that~\eqref{eq:flat-swap-domain} fails for \(f_c\) if \(c\) is large enough, and \(\Dcal \ne \Hcal\).
For \(f, \phi_1, \dots, \phi_n \in \Hcal\) and \(x \ge 0\), the function \(\epsilon \mapsto g[f + \sum_i \epsilon_i \phi_i](x) = g[f](x) \exp( -\sum_i \epsilon_i \Phi_i(x) )\) is smooth on \(\R^n\), where \(\Phi_i(x) = \int_0^x \phi_i(s)\,ds\).
Therefore \(\epsilon \mapsto 1 + R[f + \sum_i \epsilon_i\phi_i]\) is smooth, the set where it is positive is open, and on this set its logarithm is smooth, which proves the first two statements.
\end{proof}

\section{The Smith--Wilson method}%
\label{sec:sw-appendix}

Let \(\UFR^c \in \R\), \(\alpha > 0\) and \(0 < u_1 < \cdots < u_N = x_E\), and write \(p_i[f] \defeq g[f](u_i)\) for the market discount factors.
The discount curve of \textcite{SmithWilson2000} is
\begin{equation}\label{eq:sw-zcb}
g^{\mathrm{SW}}[f](x) \defeq \e^{-\UFR^c\, x} + \sum_{j=1}^N \zeta_j[f]\, W(x, u_j), \qquad x \ge 0,
\end{equation}
with the kernel
\begin{equation}\label{eq:wilson-kernel}
W(x, u) \defeq \e^{-\UFR^c(x + u)} \left( \alpha\, (x \wedge u) - \e^{-\alpha\, (x \vee u)} \sinh\left( \alpha\, (x \wedge u) \right) \right),
\end{equation}
where \(\zeta[f] \in \R^N\) is the unique solution of the linear system \(g^{\mathrm{SW}}[f](u_i) = p_i[f]\), \(i = 1, \dots, N\).
In matrix notation, with \(\W \defeq (W(u_i,u_j))_{i,j}\), which is symmetric and positive definite, \(q \defeq (\e^{-\UFR^c\, u_i})_i\) and \(w(x) \defeq (W(x,u_j))_j\),
\begin{equation}\label{eq:sw-affine}
\zeta[f] = \W^{-1} \left( p[f] - q \right),
\qquad
g^{\mathrm{SW}}[f](x) = \e^{-\UFR^c\, x} + c(x)^\top \left( p[f] - q \right),
\end{equation}
where \(c(x) \defeq \W^{-1} w(x)\).
This is of the form~\eqref{eq:affine-df}.
For \(x \ge x_E\) all maturities satisfy \(u_j \le x\), and~\eqref{eq:sw-zcb} becomes~\eqref{eq:sw-tail} with
\begin{equation}\label{eq:sw-A-B}
A[f] \defeq 1 + \alpha \sum_{j=1}^N \zeta_j[f] \, u_j\, \e^{-\UFR^c\, u_j},
\quad
B[f] \defeq \sum_{j=1}^N \zeta_j[f] \, \e^{-\UFR^c\, u_j} \sinh(\alpha u_j) .
\end{equation}
The forward curve of~\eqref{eq:sw-tail} beyond \(x_E\) is \autocite{Joergensen2018}
\begin{equation}\label{eq:sw-ell-kappa}
e[f](s) \defeq \UFR^c - \frac{ \alpha B[f] \, \e^{-\alpha(x_E + s)}}{ A[f] - B[f] \, \e^{-\alpha(x_E + s)}},
\qquad s\ge 0.
\end{equation}

\begin{proposition}\label{prop:sw-domain}
Let \(f \in \Hcal\).
Then the following hold.
\begin{enumerate}[(i)]
\item The function~\eqref{eq:sw-tail} is strictly positive on \([x_E,\infty)\) if and only if \(A[f] \ge 0\).
\item The set \(\Dcal \defeq \{ f \in \Hcal \mid A[f] > 0 \}\) is finitely open, and~\eqref{eq:sw-ell-kappa} defines an extrapolation method on \(\Dcal\) that satisfies \zcref{ass:regularity}.
It is \(x_E\)-local, it has the long rate \(\ell[f] = \UFR^c\) at every \(f \in \Dcal\), and its extrapolated discount curve is~\eqref{eq:sw-tail}.
\item For \(f \in \Dcal\) and \(\phi \in \Hcal\), the duration \(D_\phi\) in~\eqref{eq:sw-sens} is bounded, and
\begin{equation}\label{eq:sw-D-limit}
\lim_{x \to \infty} D_\phi(x) = \frac{1}{A[f]} \sum_{i=1}^N a_i\, p_i[f]\, \Phi(u_i),
\quad
a \defeq \alpha\, \W^{-1} \left( u_j\, \e^{-\UFR^c\, u_j} \right)_{j} .
\end{equation}
\end{enumerate}
\end{proposition}

\begin{proof}
(i)
The function \(d(x) \defeq A[f] - B[f]\, \e^{-\alpha x}\) is monotone on \([x_E,\infty)\) with \(d(x_E) = \e^{\UFR^c\, x_E} g[f](x_E) > 0\) and \(d(x) \to A[f]\) as \(x \to \infty\).
If \(B[f] \ge 0\), then \(d\) is non-decreasing, hence positive, and \(A[f] > 0\).
If \(B[f] < 0\), then \(d\) is strictly decreasing, and it is positive on \([x_E,\infty)\) if and only if \(A[f] \ge 0\).

(ii)
By~\eqref{eq:sw-affine} and~\eqref{eq:sw-A-B}, \(A[f]\) and \(B[f]\) are affine functions of \(p[f]\), and \(\epsilon \mapsto p[f + \sum_i \epsilon_i\phi_i]\) is smooth, as in the proof of \zcref{lem:flat-swap-domain}.
Hence \(\Dcal\) is finitely open.
For \(f \in \Dcal\), the proof of~(i) shows that the denominator in~\eqref{eq:sw-ell-kappa} is bounded from below by \(\min\{ d(x_E), A[f] \} > 0\), uniformly in \(s \ge 0\), and this bound depends continuously on \(f\) along finite-dimensional perturbations.
Therefore \(e[f]\) is a continuous function of \(s\), and \zcref{ass:regularity} holds.
The method is \(x_E\)-local because \(u_N = x_E\), and \(e[f](s) \to \UFR^c\) exponentially fast as \(s \to \infty\).
Since \(g^{\mathrm{SW}}[f](x_E) = g[f](x_E)\), the extrapolated discount curve~\eqref{eq:extra-discount-factored} coincides with~\eqref{eq:sw-tail}.

(iii)
Comparing~\eqref{eq:sw-affine} and~\eqref{eq:sw-tail} shows that, as \(x \to \infty\),
\begin{equation}
\e^{\UFR^c\, x} c(x) \to a, \qquad \e^{\UFR^c\, x} \bar{g}[f](x) \to A[f] = 1 + a^\top (p[f] - q),
\end{equation}
which gives~\eqref{eq:sw-D-limit} by~\eqref{eq:sw-sens}.
\end{proof}

The domain is in general a strict subset of \(\Hcal\).
For a single maturity, \(N = 1\) and \(u_1 = x_E\), a direct calculation gives
\begin{equation}\label{eq:sw-domain-N1}
A[f] > 0
\quad\Longleftrightarrow\quad
y[f](x_E) < \UFR^c + \frac{1}{x_E} \log \frac{\alpha x_E\, \e^{\alpha x_E}}{\sinh(\alpha x_E)} ,
\end{equation}
so that the method fails if the market spot rate for \(x_E\) exceeds \(\UFR^c\) by too much.
For \(x_E = 20\) and \(\alpha = 0.11\) the threshold is \(7.5\) percentage points.
For several maturities, \(A[f]\) is an affine function of the market discount factors with coefficients \(a_i\) of both signs, and it becomes negative, for instance, if the market curve rises steeply just before \(x_E\).
On the boundary \(A[f] = 0\) the extrapolated forward curve is the constant \(\UFR^c + \alpha\), but arbitrarily small shocks lead out of the domain.

\section{Waves}%
\label{sec:waves}

\begin{figure}[ht]
\centering
\begin{tikzpicture}[>=stealth, scale=.9]
\def\xkm{0.75}
\def\xk{1.75}
\def\xmax{3.5}
\def\zkmr{{\xkm/(\xk-\xkm)}}
\def\zkl{{(2*\xk-\xkm)/(\xk-\xkm)}}
\begin{scope}
\draw[thin, color=gray] (-0.05,0) grid (0.05,3.5);
\draw[densely dotted] (0,1) node[left, node font=\scriptsize] {\(1\)} -- (\xmax,1);
\draw[->] (0,0) -- (\xmax+0.15,0);
\draw[->] (0,0) -- (0,3.5);
\draw[thick] (0,0) -- (\xkm,0) (\xkm,\zkmr) -- (\xk,\zkl) node[right] {\(\phi\)}
(\xk,1) -- (\xmax,1);
\draw[thick, fill=white]
(\xkm, 0) circle (2pt) node[below] {\(x_{k-1}\)}
(\xk,\zkl) circle (2pt);
\draw[thick, fill=black]
(\xkm,\zkmr) circle (2pt)
(\xk,1) circle (2pt);
\draw (\xk,0) node[below] {\(x_k\)};
\draw[thin, color=gray] (\xk,-0.05) -- (\xk,0.05);
\end{scope}
\end{tikzpicture}
\caption{The spot wave \(v_k\), \(k \ge 2\), as the shock \(( x\, v_k(x) )'\) of the market curve.}%
\label{fig:wave-inducer}
\end{figure}
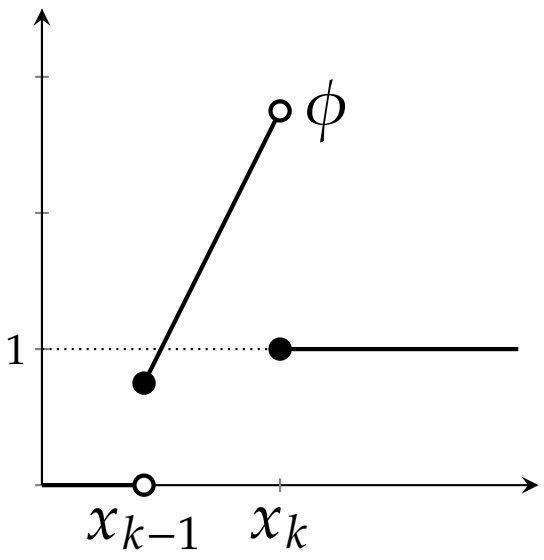

With the same key maturities as in \zcref{sec:boxes}, the \emph{waves} \autocite{Hagan2015} are the functions \(v_1 \equiv 1\) and, for \(k=2,\dots,K\),
\begin{equation}\label{eq:wave-k}
v_k(x) \defeq \frac{x-x_{k-1}}{x_k-x_{k-1}}\, \mathbf{1}_{[x_{k-1}, x_k)}(x) + \mathbf{1}_{[x_k, \infty)}(x) .
\end{equation}
Thus, \(v_1\) is the parallel shift and, for \(k \ge 2\), the wave \(v_k\) is zero up to \(x_{k-1}\), rises linearly to one at \(x_k\), and stays at one thereafter.
Waves do not form a partition of unity.
With \(v_{K+1} \defeq 0\), the difference of adjacent waves, \(v_k - v_{k+1}\), is the hat \(h_k\) of \zcref{sec:hats}.
The forward wave \(v_k\) moves the spot curve by \(y[v_1] \equiv 1\) and, for \(k=2,\dots,K\), by
\begin{equation}\label{eq:y-wave-k}
y[v_k](x) =
\begin{dcases}
  0, & x \in [0, x_{k-1}),\\
  \frac{1}{2x} \frac{{(x - x_{k-1})}^2}{x_k-x_{k-1}}, & x \in [x_{k-1}, x_k),\\
  1 - \frac{x_k + x_{k-1}}{2x}, & x \in [x_k, \infty),
\end{dcases}
\end{equation}
see \zcref{fig:waves}.
Every wave is a spot shock, and by~\eqref{eq:def-inducer} the spot wave \(v_k\) is the shock \(( x\, v_1(x) )' \equiv 1\) of the market curve for \(k = 1\) and, for \(k=2,\dots,K\),
\begin{equation}\label{eq:inducer-wave-k}
\bigl( x\, v_k(x) \bigr)' =
\begin{dcases}
  0, & x \in [0, x_{k-1}),\\
  \frac{2x-x_{k-1}}{x_k-x_{k-1}}, & x \in [x_{k-1}, x_k),\\
  1, & x \in [x_k, \infty),
\end{dcases}
\end{equation}
see \zcref{fig:wave-inducer}.

\begin{figure}[ht]
\centering
\begin{subfigure}[t]{.3\textwidth}
\begin{tikzpicture}[>=stealth, scale=.9]
\def\xmax{3.5}
\begin{scope}
\draw[->] (0,0) -- (\xmax+0.15,0);
\draw[->] (0,0) -- (0,1.5);
\draw (0,0) node[below] {\(x_0\)};
\draw[thick] (0,1) node[left, node font=\scriptsize] {\(1\)} -- (\xmax,1) node[above left] {\(v_1\)};
\end{scope}
\begin{scope}[yshift=-2cm]
\draw[->] (0,0) -- (\xmax+0.15,0);
\draw[->] (0,0) -- (0,1.5);
\draw (0,0) node[below] {\(x_0\)};
\draw[thick] (0,1) node[left, node font=\scriptsize] {\(1\)} -- (\xmax,1);
\end{scope}
\end{tikzpicture}
\caption{First wave.}%
\label{fig:wave-first}
\end{subfigure}
~%
\begin{subfigure}[t]{.3\textwidth}
\begin{tikzpicture}[>=stealth, scale=.9]
\def\xkm{0.75}
\def\xk{1.75}
\def\xmax{3.5}
\begin{scope}
\draw[->] (0,0) -- (\xmax+0.15,0);
\draw[->] (0,0) -- (0,1.5);
\draw[densely dotted] (0,1) node[left, node font=\scriptsize] {\(1\)} -- (\xmax,1);
\draw[thick] (0,0) -- (\xkm,0) node[below] {\(x_{k-1}\)} -- (\xk,1) node[above] {\(v_k\)} -- (\xmax,1);
\draw[densely dotted] (\xk, 0) node[below] {\(x_k\)} -- (\xk, 1);
\end{scope}
\begin{scope}[yshift=-2cm]
\draw[->] (0,0) -- (\xmax+0.15,0);
\draw[->] (0,0) -- (0,1.5);
\draw[densely dotted] (0,1) node[left, node font=\scriptsize] {\(1\)} -- (\xmax,1);
\draw[thick] (0,0) -- (\xkm,0) node[below] {\(x_{k-1}\)};
\draw[thick, domain=\xkm:\xk, smooth, samples=100]
plot (\x, {(\x-\xkm)^2/(2*\x*(\xk-\xkm))});
\draw[thick, domain=\xk:\xmax, smooth, samples=100]
plot (\x, {1 - (\xk+\xkm)/(2*\x)});
\draw[densely dotted] (\xk, 0) node[below] {\(x_k\)} -- (\xk, {(\xk-\xkm)^2/(2*\xk*(\xk-\xkm))});
\end{scope}
\end{tikzpicture}
\caption{Subsequent waves.}%
\label{fig:wave-k}
\end{subfigure}
\caption{The waves \(v_k\) (top) and the shifts \(y[v_k]\) of the spot curve under the forward waves (bottom).}%
\label{fig:waves}
\end{figure}
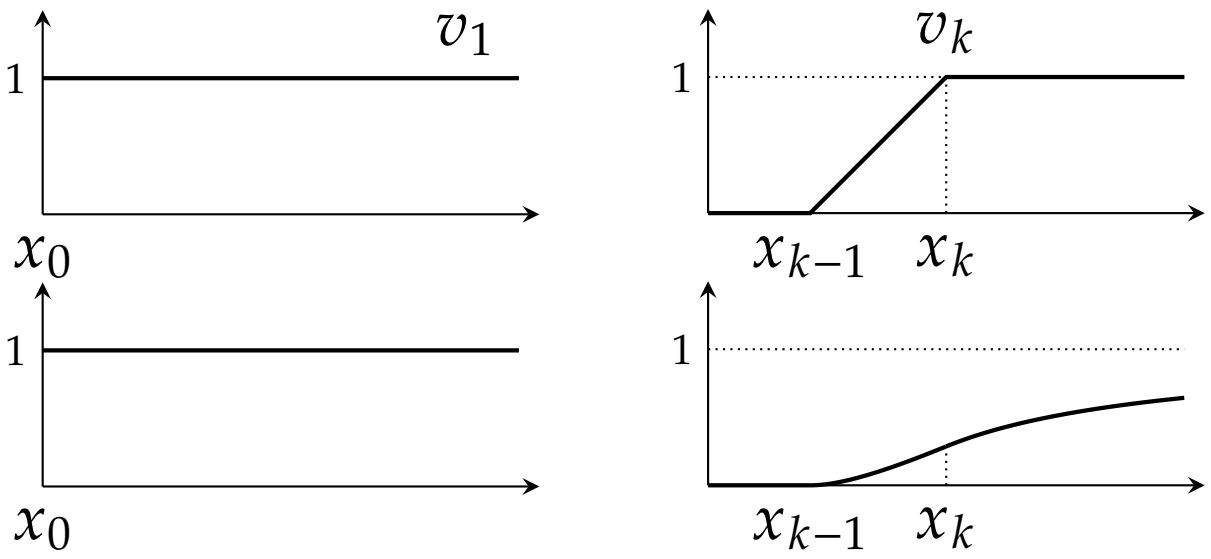

Unlike a box or a hat, the wave \(v_k\) shifts the whole curve beyond \(x_{k-1}\), and \(v_1 \ge v_2 \ge \cdots \ge v_K\).
The sensitivity with respect to a single wave is therefore cumulative, and sensitivities by key maturity are obtained by differencing.
Let \(D_k\) denote the first-order sensitivity of a present value with respect to the forward wave or the spot wave \(v_k\), and set \(D_{K+1} \defeq 0\).
Since the first variation is linear in the shock, the sensitivity with respect to the corresponding hat \(h_k\) is
\begin{equation}\label{eq:wave-bucket}
D_k - D_{k+1}, \qquad k=1,\dots,K .
\end{equation}
For instance, with key maturities at \(10\), \(15\) and \(20\)~years, the sensitivity with respect to the \(15\)-year hat is the sensitivity with respect to the wave that rises from \(10\) to \(15\)~years minus the sensitivity with respect to the wave that rises from \(15\) to \(20\)~years.
The sum telescopes, \(\sum_{k=1}^K (D_k - D_{k+1}) = D_1\), so that the differenced wave sensitivities add up exactly to the parallel sensitivity.

The same differencing extends to second order.
Let \(W_{jk}\) denote the second-order sensitivity of the present value with respect to the waves \(v_j\) and \(v_k\), and set \(W_{j,K+1} = W_{K+1,k} \defeq 0\).
Since the second variation is bilinear in the shocks, the second-order sensitivity with respect to the hats \(h_j\) and \(h_k\) is the double difference
\begin{equation}\label{eq:wave-bucket-2}
H_{jk} = W_{jk} - W_{j,k+1} - W_{j+1,k} + W_{j+1,k+1}, \qquad j,k=1,\dots,K,
\end{equation}
and in particular \(H_{kk} = W_{kk} - 2W_{k,k+1} + W_{k+1,k+1}\).
Again the sum telescopes, \(\sum_{j,k=1}^K H_{jk} = W_{11}\), the second-order parallel sensitivity.
When the sensitivities are computed by finite differences, the identities~\eqref{eq:wave-bucket} and~\eqref{eq:wave-bucket-2} hold only up to the finite-difference error, whereas the telescoping sums remain exact.

\section{Numerical analysis: additional results}%
\label{sec:num-appendix}

\subsection{Accuracy of the finite differences}%
\label{sec:num-fd}

This subsection addresses three questions: how accurate each finite-difference estimate is, whether the key-rate estimates add up to the parallel ones, and why we use the shock size \(h = 10\)~bp.

\paragraph*{Truncation error.}
Suppose that \(V(+\epsilon_j\phi_j + \epsilon_k\phi_k) = V\e^{-D_j\epsilon_j - D_k\epsilon_k}\), so that the exact derivatives are \(-V D_k\), \(V D_k^2\) and \(V D_j D_k\).
The central differences~\eqref{eq:num-dv01}--\eqref{eq:num-gamma-cross} then evaluate to
\begin{gather*}
\Delta_k = -V\,\frac{\sinh(D_k h)}{h},
\qquad
\Gamma_{kk} = V\,\frac{2\cosh(D_k h) - 2}{h^2},
\\
\Gamma_{jk} = V\,\frac{\sinh(D_j h)\,\sinh(D_k h)}{h^2}.
\end{gather*}
Expanding \(\sinh\) and \(\cosh\) to second order in \(h\) gives
\begin{gather*}
\Delta_k \approx -V D_k \Bigl(1 + \frac{(D_k h)^2}{6}\Bigr),
\qquad
\Gamma_{kk} \approx V D_k^2 \Bigl(1 + \frac{(D_k h)^2}{12}\Bigr),
\\
\Gamma_{jk} \approx V D_j D_k \Bigl(1 + \frac{(D_j^2 + D_k^2)\,h^2}{6}\Bigr),
\end{gather*}
and hence the relative errors stated in \zcref{sec:num-shocks}.
They grow with the shock size \(h\) and with the magnitude of the key-rate durations.
For the methods with non-zero excess convexity, the assumption holds only approximately, and the expressions are estimates.

\zcref{tab:num-fd-parallel} evaluates them for the parallel shift at \(h = 10\)~bp and \(h = 1\)~bp.
The errors scale with \(h^2\), so that they are \(100\) times smaller at \(1\)~bp.
Under flat-forward and flat-spot, the exact values \(D = T\) and \(C = T^2\) are known, and the computed errors agree with the estimates: under flat-forward at \(h = 10\)~bp, the DV01 is \(-8.0141\) against the exact \(-T\,V = -8.0093\), and the convexity is \(3606.02\) against \(T^2 = 3604.93\).
Since the errors grow with \(D_k^2\), they are largest for the shocks with the largest key-rate durations.
For the \(20\)Y spot hat under flat-forward, with \(D_k = 221.28\), the DV01 is \(-29.518\) at \(h = 10\)~bp and \(-29.285\) at \(h = 1\)~bp, a difference of \(0.233\), against an estimated truncation error of \(0.239\).

\paragraph*{Additivity.}
The key-rate shocks of each family add up to the parallel shift on the inputs.
Since \(V\) is a smooth function of the input rates, its first derivative is linear and its second derivative bilinear in the shock direction, so that the exact sensitivities satisfy
\begin{equation}
\sum_k D_k = D,
\qquad
\sum_{j,k} C_{jk} = C.
\end{equation}
The finite-difference estimates satisfy these identities only approximately, because their truncation errors differ between the key-rate shocks and the parallel shift.
\zcref{tab:num-fd-additivity} compares the sums of the key-rate sensitivities with the parallel ones at \(h = 10\)~bp on the coarse grid.
Under forward shocks, they agree closely.
Under spot shocks, the key-rate sensitivities are large and of opposite sign, and their truncation errors no longer cancel.
The largest differences arise for flat-forward under spot hats, where the key-rate convexities sum to \(2989.51\) against the parallel convexity \(3606.02\), which is \(17\%\) less.
This is a truncation error: the \(15\)Y and \(20\)Y hats have key-rate durations of about \(-160\) and \(220\), their cross convexity carries a relative error of about \((D_j^2 + D_k^2)h^2/6 = 1.2\%\), and this error does not cancel against those of the diagonal entries.
At \(h = 1\)~bp, the flat-forward spot-hat DV01 sum to \(-8.011\), against the exact parallel DV01 of \(-8.009\).
In practice, key-rate sensitivities are sometimes normalised so that they add up to the parallel one, but we report them as computed.
Key-rate sensitivities obtained by differencing waves (\zcref{sec:num-waves}) add up to the parallel ones exactly, because their sum telescopes to the sensitivity to the parallel shift.
The last two columns of \zcref{tab:num-fd-additivity} therefore equal the parallel column.

\paragraph*{Choice of the shock size.}
The truncation errors suggest choosing the shock size \(h\) as small as possible.
We use \(h = 10\)~bp nevertheless, because the sensitivities are used to describe the response of present values to market moves, for example in the explain of daily P\&L, in stress calculations and in matching the sensitivities of assets and liabilities in asset--liability management, and the relevant moves are rarely as small as \(1\)~bp: daily moves of interest rates are typically several basis points and occasionally exceed \(10\)~bp, and stress calculations use much larger shifts, such as \(\pm100\)~bp.
For each of these uses, what matters is not how accurately \(\Delta_k\) and \(\Gamma_{kk}\) approximate the derivatives, but how well \(\Delta_k\epsilon + \tfrac12\Gamma_{kk}\epsilon^2\) reproduces the full revaluation \(V(\epsilon\phi_k) - V\) for the moves \(\epsilon\) that occur.

\begin{table}[htbp]
\centering
\footnotesize
\caption{Parallel duration, DV01 and convexity of the \(60\)Y cash flow computed with \(h = 10\)~bp, and the estimated truncation errors in absolute value at \(h = 10\)~bp and \(1\)~bp.}%
\label{tab:num-fd-parallel}
\setlength{\tabcolsep}{4pt}
\begin{tabular}{lr@{\hspace{10pt}}rrr@{\hspace{10pt}}rrr}
\toprule
 & & \multicolumn{3}{c}{DV01} & \multicolumn{3}{c}{Convexity \(C\)}\\
\cmidrule(lr){3-5}\cmidrule(lr){6-8}
 & & & \multicolumn{2}{c}{Error} & & \multicolumn{2}{c}{Error}\\
\cmidrule(lr){4-5}\cmidrule(lr){7-8}
Method & \(D\) & \(10\)~bp & \(10\)~bp & \(1\)~bp & \(10\)~bp & \(10\)~bp & \(1\)~bp\\
\midrule
Flat-forward & 60.08 & \(-8.0141\) & 0.0048 & 0.00005 & 3606.02 & 1.08 & 0.011\\
Flat-swap & 60.13 & \(-7.8835\) & 0.0048 & 0.00005 & 3612.99 & 1.09 & 0.011\\
Flat-spot & 60.08 & \(-9.0290\) & 0.0054 & 0.00005 & 3606.02 & 1.08 & 0.011\\
Smith--Wilson & 29.14 & \(-4.1461\) & 0.0006 & 0.00001 & 765.48 & 0.05 & 0.001\\
EIOPA LLFR & 29.00 & \(-4.2191\) & 0.0006 & 0.00001 & 840.67 & 0.06 & 0.001\\
\bottomrule
\end{tabular}
\end{table}

\begin{table}[htbp]
\centering
\footnotesize
\caption{Parallel DV01 and convexity of the \(60\)Y cash flow against the sums of the key-rate DV01 and key-rate convexities on the coarse grid, all computed with \(h = 10\)~bp.
  The key-rate shocks from waves are differences of adjacent waves.}%
\label{tab:num-fd-additivity}
\setlength{\tabcolsep}{4pt}
\begin{adjustbox}{max width=\textwidth}
\begin{tabular}{lr@{\hspace{10pt}}rrrr@{\hspace{10pt}}rr}
\toprule
 & & \multicolumn{6}{c}{Sum of key-rate shocks}\\
\cmidrule(lr){3-8}
Method & Parallel & Fwd box & Fwd hat & Spot box & Spot hat & Fwd wave & Spot wave\\
\midrule
\multicolumn{8}{l}{\emph{DV01}}\\
Flat-forward & \(-8.0141\) & \(-8.0113\) & \(-8.0110\) & \(-8.0141\) & \(-8.1547\) & \(-8.0141\) & \(-8.0141\)\\
Flat-swap & \(-7.8835\) & \(-7.8795\) & \(-7.8794\) & \(-7.8996\) & \(-7.9001\) & \(-7.8835\) & \(-7.8835\)\\
Flat-spot & \(-9.0290\) & \(-9.0244\) & \(-9.0250\) & \(-9.0290\) & \(-9.0290\) & \(-9.0290\) & \(-9.0290\)\\
Smith--Wilson & \(-4.1461\) & \(-4.1456\) & \(-4.1457\) & \(-4.1461\) & \(-4.1471\) & \(-4.1461\) & \(-4.1461\)\\
EIOPA LLFR & \(-4.2191\) & \(-4.2186\) & \(-4.2186\) & \(-4.2197\) & \(-4.2188\) & \(-4.2191\) & \(-4.2191\)\\
\midrule
\multicolumn{8}{l}{\emph{Convexity}}\\
Flat-forward & 3606.02 & 3605.75 & 3605.68 & 3606.02 & 2989.51 & 3606.02 & 3606.02\\
Flat-swap & 3612.99 & 3612.35 & 3612.32 & 3604.56 & 3603.08 & 3612.99 & 3612.99\\
Flat-spot & 3606.02 & 3605.38 & 3605.56 & 3606.02 & 3606.02 & 3606.02 & 3606.02\\
Smith--Wilson & 765.48 & 765.45 & 765.45 & 765.48 & 765.48 & 765.48 & 765.48\\
EIOPA LLFR & 840.67 & 840.63 & 840.63 & 840.63 & 840.67 & 840.67 & 840.67\\
\bottomrule
\end{tabular}
\end{adjustbox}
\end{table}

\subsection{Spot boxes and forward hats}%
\label{sec:num-spot-boxes}

\zcref{tab:num-dv01-app} reports the key-rate DV01 of the \(60\)Y cash flow under the two shock families that are omitted from \zcref{sec:num-dv01}.

\subsubsection*{Spot boxes}

As noted in \zcref{sec:boxes}, a spot box on \([a,b)\) corresponds to a shock of the market curve that consists of the box itself plus point masses of size \(a\) at \(a\) and \(-b\) at \(b\).
On the monthly grid, the point masses become shifts of the forward rates of the two months at the edges of the box by \(a/m\) and \(-(b-m)/m\) times the shock size, where \(m \approx 1/12\) is the length of the month in years.
For a spot box on the \(15\)--\(20\)Y bucket whose right edge lies inside the input range, both edge months have \(30\) days, \(m = 30/365\), and these factors are \(182.6\) and \(-242.5\).

Unlike forward boxes, spot boxes below \(10\)Y have exactly zero DV01 under the flat-rate methods and EIOPA LLFR: such a box changes the input spot rates only within the box, and therefore changes neither \(g(x_E)\) nor any input on which \(e[f]\) depends under these methods.
Under Smith--Wilson, every spot box has in principle a non-zero DV01, because every input affects the whole fitted curve.
In practice, however, its DV01 for each spot box up to \(15\)Y is at most \(1.4 \times 10^{-6}\) in absolute value, in the units of \zcref{tab:num-dv01-app}, and rounds to zero: the weights \(\pi_i\) in~\eqref{eq:sw-sens} alternate in sign and decay geometrically with the distance of the input from \(x_E\).
For all methods except EIOPA LLFR, the inputs end at \(20\)Y, so that the last bucket is \(15\)Y+, labelled \(15\)--\(20\)Y in \zcref{tab:num-dv01-app}, and contains the \(20\)Y input.
For flat-forward, flat-spot and Smith--Wilson, only this bucket matters.
Flat-swap has DV01 of opposite sign on the \(10\)--\(15\)Y bucket and on its last bucket, \(5.130\) and \(-13.029\), because its swap rate \(R\) depends on both \(g(10\mathrm{Y})\) and \(g(20\mathrm{Y})\).
The \(10\)--\(15\)Y bucket contains the \(10\)Y input, so its spot box lowers \(g(10\mathrm{Y})\) and, on balance, \(R\), which raises the present value of the \(60\)Y cash flow.
The last bucket contains the \(20\)Y input, so its spot box lowers \(g(20\mathrm{Y})\) and raises \(R\).

EIOPA LLFR is the only method with inputs beyond \(20\)Y.
For it, the \(15\)--\(20\)Y bucket contains the \(15\)Y input but not the \(20\)Y input, which belongs to the next bucket, \(20\)--\(30\)Y.
The \(15\)--\(20\)Y spot box therefore raises the \(15\)Y spot rate but not the \(20\)Y one, so that the forward rate \(f_{15\mathrm{Y},20\mathrm{Y}} \approx (20\,y(20\mathrm{Y}) - 15\,y(15\mathrm{Y}))/5\), which enters the \(\LLFR\), falls by about \(3\epsilon\), and the \(\LLFR\) falls by \(0.29 \cdot 3\,\epsilon \approx 0.87\,\epsilon\).
Since \(y(20\mathrm{Y})\) is unchanged, \(\log \bar g(60\mathrm{Y})\) rises by about \(8.98 \times 0.87\,\epsilon \approx 7.8\,\epsilon\), so that the key-rate duration is approximately \(-7.8\) and the DV01 is positive, \(1.137\).
\zcref{sec:num-llfr-spot} extends this calculation to all spot boxes that move the \(\LLFR\).
The \(20\)--\(30\)Y bucket, which contains the \(20\)Y input, has a DV01 of \(-2.952\).
The sign on the \(15\)--\(20\)Y bucket is thus a consequence of the bucket convention at \(x_E\), and comparisons across methods under spot boxes should use the sum of the \(15\)--\(20\)Y and \(20\)--\(30\)Y buckets.

\subsubsection*{Forward hats}

Forward hats give the same picture as forward boxes: every hat below \(x_E\) has a non-zero DV01, and the methods differ most on the hats near \(x_E\).
For example, under flat-forward the \(20\)Y forward hat has a DV01 of \(-5.631\) on the \(60\)Y cash flow: it adds \(2.5\epsilon\) to \(\int_0^{x_E} f(s)\,ds\) and about \(0.99\,\epsilon\) to the forward rate of the last input month, so that its key-rate duration is approximately \(2.5 + 0.99 \times 40 \approx 42\), which is consistent with this DV01.

\begin{table}[htbp]
\centering
\footnotesize
\caption{Key-rate DV01 of the \(60\)Y cash flow under spot boxes (left) and forward hats (right), in units of \(10^{-4}\) per \(1\)~bp. Hats are labelled by their key maturity.}%
\label{tab:num-dv01-app}
\setlength{\tabcolsep}{3.2pt}
\begin{adjustbox}{max width=\textwidth}
\begin{tabular}{lrrrrr@{\hspace{10pt}}lrrrrr}
\toprule
\multicolumn{6}{c}{Spot box} & \multicolumn{6}{c}{Forward hat}\\
\cmidrule(lr){1-6}\cmidrule(lr){7-12}
Bucket & Flat-fwd & Flat-swap & Flat-spot & SW & EIOPA LLFR & Hat & Flat-fwd & Flat-swap & Flat-spot & SW & EIOPA LLFR\\
\midrule
0--1Y & \(0\) & \(0\) & \(0\) & \(0.000\) & \(0\) & 1Y & \(-0.200\) & \(-0.197\) & \(-0.677\) & \(-0.214\) & \(-0.218\)\\
1--2Y & \(0\) & \(0\) & \(0\) & \(0.000\) & \(0\) & 2Y & \(-0.134\) & \(-0.131\) & \(-0.451\) & \(-0.142\) & \(-0.146\)\\
2--3Y & \(0\) & \(0\) & \(0\) & \(0.000\) & \(0\) & 3Y & \(-0.200\) & \(-0.197\) & \(-0.676\) & \(-0.213\) & \(-0.218\)\\
3--5Y & \(0\) & \(0\) & \(0\) & \(0.000\) & \(0\) & 5Y & \(-0.267\) & \(-0.262\) & \(-0.902\) & \(-0.285\) & \(-0.291\)\\
5--7Y & \(0\) & \(0\) & \(0\) & \(0.000\) & \(0\) & 7Y & \(-0.334\) & \(-0.328\) & \(-1.128\) & \(-0.356\) & \(-0.364\)\\
7--10Y & \(0\) & \(0\) & \(0\) & \(0.000\) & \(0\) & 10Y & \(-0.534\) & \(-1.990\) & \(-1.805\) & \(-0.569\) & \(-0.582\)\\
10--15Y & \(0\) & \(5.130\) & \(0\) & \(0.000\) & \(0\) & 15Y & \(-0.711\) & \(-3.277\) & \(-2.256\) & \(-0.718\) & \(-0.917\)\\
15--20Y & \(-8.014\) & \(-13.029\) & \(-9.029\) & \(-4.146\) & \(1.137\) & 20Y & \(-5.631\) & \(-1.497\) & \(-1.128\) & \(-1.648\) & \(-1.014\)\\
20--30Y & \(0\) & \(0\) & \(0\) & \(0\) & \(-2.952\) & 30Y & \(0\) & \(0\) & \(0\) & \(0\) & \(-0.434\)\\
30--40Y & \(0\) & \(0\) & \(0\) & \(0\) & \(-2.234\) & 40Y & \(0\) & \(0\) & \(0\) & \(0\) & \(-0.026\)\\
40Y+ & \(0\) & \(0\) & \(0\) & \(0\) & \(-0.170\) & 50Y & \(0\) & \(0\) & \(0\) & \(0\) & \(-0.007\)\\
\midrule
Sum & \(-8.014\) & \(-7.900\) & \(-9.029\) & \(-4.146\) & \(-4.219\) & Sum & \(-8.011\) & \(-7.879\) & \(-9.024\) & \(-4.146\) & \(-4.219\)\\
\bottomrule
\end{tabular}
\end{adjustbox}
\end{table}

\subsection{EIOPA LLFR under spot boxes}%
\label{sec:num-llfr-spot}

A spot box on \(I = [a, b)\) changes the spot rates of the inputs \(x_i\) with \(a \le x_i < b\) by \(\epsilon\), and the input at the right edge \(b\) is not shocked.
A term forward rate \(f_{x_{i-1},x_i}\) therefore changes by \(\epsilon\) if both of its endpoints lie in the box and not at all if neither does.
At the edges of the box, where only one endpoint is shocked, it changes by a multiple of \(\epsilon\), rising at the left edge and falling at the right edge.
For example, the \(15\)--\(20\)Y box raises \(y(15\mathrm{Y})\) but not \(y(20\mathrm{Y})\), and therefore lowers \(f_{15\mathrm{Y},20\mathrm{Y}} \approx (20\,y(20\mathrm{Y}) - 15\,y(15\mathrm{Y}))/5\) by about \(3\,\epsilon\).
The \(\LLFR\)~\eqref{eq:llfr-avg} changes by the weighted sum of these changes.
By~\eqref{eq:def-eiopa-fwd-term},
\begin{equation}
\log \bar g(T) = -x_E\,y(x_E) - (T - x_E)\,\UFR^c - (\LLFR - \UFR^c) \frac{1 - \e^{-\alpha (T - x_E)}}{\alpha},
\end{equation}
so that the key-rate duration of the cash flow due at \(T\) is
\begin{equation}
D = x_E\,\mathbf{1}_I(x_E) + \frac{1 - \e^{-\alpha (T - x_E)}}{\alpha}\,\frac{\partial \LLFR}{\partial \epsilon},
\end{equation}
where \(\mathbf{1}_I(x_E)\) is \(1\) if \(x_E \in I\) and \(0\) otherwise, and \((1 - \e^{-\alpha (T - x_E)})/\alpha = 8.98\) at \(T = 60\)Y.
This is~\eqref{eq:eiopa-duration} with \(\Phi(x) = x\,\mathbf{1}_I(x)\).
\zcref{tab:num-llfr-spot} evaluates these expressions for the spot boxes that contain \(\LLFR\) inputs, with maturities in ACT/365 year fractions.
The closed-form and computed key-rate durations agree to within the finite-difference error \((Dh)^2/6\).
The \(15\)--\(20\)Y box lowers the \(\LLFR\) by \(0.87\) times the shock size, because it raises \(y(15\mathrm{Y})\) but not \(y(20\mathrm{Y})\).
The \(20\)--\(30\)Y bucket contains the \(20\)Y input, and its box raises both \(y(x_E)\) and the \(\LLFR\).

\begin{table}[htbp]
\centering
\footnotesize
\caption{EIOPA LLFR under spot boxes: changes of the \(\LLFR\) input forward rates and of the \(\LLFR\), and key-rate durations of the \(60\)Y cash flow.}%
\label{tab:num-llfr-spot}
\setlength{\tabcolsep}{4pt}
\begin{adjustbox}{max width=\textwidth}
\begin{tabular}{lrrrrrr@{\hspace{10pt}}rr}
\toprule
 & \multicolumn{6}{c}{Change per unit shock} & \multicolumn{2}{c}{\(D\)}\\
\cmidrule(lr){2-7}\cmidrule(lr){8-9}
Spot box & \(f_{15\mathrm{Y},20\mathrm{Y}}\) & \(f_{20\mathrm{Y},25\mathrm{Y}}\) & \(f_{20\mathrm{Y},30\mathrm{Y}}\) & \(f_{20\mathrm{Y},40\mathrm{Y}}\) & \(f_{20\mathrm{Y},50\mathrm{Y}}\) & \(\LLFR\) & Closed form & Computed\\
Weight & 0.29 & 0.07 & 0.57 & 0.04 & 0.03 & & & \\
\midrule
15--20Y & \(-3.00\) & \(0\) & \(0\) & \(0\) & \(0\) & \(-0.87\) & \(-7.81\) & \(-7.81\)\\
20--30Y & \(4.00\) & \(1.00\) & \(-2.00\) & \(-1.00\) & \(-0.67\) & \(0.03\) & \(20.29\) & \(20.29\)\\
30--40Y & \(0\) & \(0\) & \(3.00\) & \(0\) & \(0\) & \(1.71\) & \(15.35\) & \(15.35\)\\
40Y+ & \(0\) & \(0\) & \(0\) & \(2.00\) & \(1.67\) & \(0.13\) & \(1.17\) & \(1.17\)\\
\bottomrule
\end{tabular}
\end{adjustbox}
\end{table}

\subsection{Key-rate sensitivities from waves}%
\label{sec:num-waves}

\zcref{sec:waves} shows that the sensitivity to the \(k\)-th hat can be obtained by differencing the sensitivities to adjacent waves.
We verify this numerically by repeating the analysis with forward and spot waves in place of the hats.
On the fine grid of \zcref{sec:num-shocks}, the waves are defined on the same key maturities as the hats: the 1Y wave is the parallel shift, the wave at \(x_k\) rises linearly from \(x_{k-1}\) to \(x_k\) and is flat beyond, and the last wave (20Y, or 50Y for EIOPA LLFR) coincides with the last hat.
On the coarse grid, the \(10\)Y wave is the parallel shift, and the \(15\)Y, \(20\)Y and, for EIOPA LLFR only, \(30\)Y waves rise across the \(10\)--\(15\)Y, \(15\)--\(20\)Y and \(20\)--\(30\)Y buckets, respectively.
A forward wave changes the input spot rates by~\eqref{eq:y-wave-k}, and a spot wave is added to them directly.
Each wave is revalued with the central differences~\eqref{eq:num-dv01}--\eqref{eq:num-gamma-cross} at \(h = 10\)~bp, which requires as many revaluations as the corresponding hats.
The excess convexities are obtained in the same way from the stencils applied to \(\log V\).
\zcref{tab:num-dv01-wave} reports the key-rate DV01 on the fine grid, \zcref{tab:num-dv01-wave-raw} the cumulative wave DV01 from which they are computed, and \zcref{tab:num-conv-fwd-wave,tab:num-conv-spot-wave} the coarse-grid key-rate durations, convexities and excess convexities.

\paragraph*{Comparison with hats.}
The key-rate wave sensitivities add up to the parallel ones to machine precision, at first and second order, for every method and both shock families: the Sum rows of \zcref{tab:num-dv01-wave} equal the parallel DV01 of \zcref{tab:num-fd-parallel}, and the key-rate convexities add up to the parallel convexities.
The key-rate hat sensitivities, by contrast, add up to the parallel ones only up to their finite-difference errors, which do not cancel between the hats.

Under forward waves, the key-rate DV01 agree with the forward-hat DV01 of \zcref{tab:num-dv01-app} to within \(0.002\) for every key maturity and method.
Under spot waves, they agree with the spot-hat DV01 of \zcref{tab:num-dv01-main} to within \(0.016\), except for the 15Y key maturity under flat-forward, \(21.504\) against \(21.364\).
These differences are finite-difference errors.
The two estimates carry different truncation errors because they are computed from different shocks.
With \(\Delta_k \approx -V D_k \bigl(1 + (D_k h)^2/6\bigr)\) from \zcref{sec:num-fd}, the hat estimate has the error \(-V D^3 h^2/6\), with \(D\) the key-rate duration of the hat, whereas the differenced wave estimate has the error \(-V (D_k^3 - D_{k+1}^3)\, h^2/6\), with \(D_k\) and \(D_{k+1}\) the durations of the two waves.

The key-rate convexities show larger differences.
Under spot waves, flat-forward and flat-spot have \(C_{11} = -6.5\) and \(C_{12} = 3.3\) at the 10Y key maturity, where the hats give exactly zero, and flat-swap has \(C_{22} = 6.3\) at the 15Y key maturity, against \(60.2\) under spot hats.
These are again due to finite-difference errors.
Under flat-spot, for example, each of the three coarse spot waves moves \(y(x_E)\) one-for-one, so that \(V(\epsilon_j\phi_j + \epsilon_k\phi_k) = V\e^{-D(\epsilon_j + \epsilon_k)}\) with \(D = 60.08\) for all \(j, k \le 3\).
By \zcref{sec:num-fd}, the diagonal stencil then overstates \(V D^2\) by the factor \(1 + (Dh)^2/12\) and the cross stencil by \(1 + (Dh)^2/3\), so that the double difference~\eqref{eq:wave-bucket-2} gives \(C_{11} \approx -D^4 h^2/2 = -6.5\) and \(C_{12} \approx D^4 h^2/4 = 3.3\) instead of zero.
A smaller shock size mitigates this effect.
At \(h = 1\)~bp, these entries are \(100\) times smaller, and \zcref{sec:num-fd} explains why we nevertheless use \(h = 10\)~bp.

\begin{table}[htbp]
\centering
\footnotesize
\caption{Key-rate DV01 of the \(60\)Y cash flow under forward waves (left) and spot waves (right), in units of \(10^{-4}\) per \(1\)~bp.
  Rows are labelled by the key maturity of the corresponding hat.}%
\label{tab:num-dv01-wave}
\setlength{\tabcolsep}{3.2pt}
\begin{adjustbox}{max width=\textwidth}
\begin{tabular}{lrrrrr@{\hspace{10pt}}lrrrrr}
\toprule
\multicolumn{6}{c}{Forward wave} & \multicolumn{6}{c}{Spot wave}\\
\cmidrule(lr){1-6}\cmidrule(lr){7-12}
Wave & Flat-fwd & Flat-swap & Flat-spot & SW & EIOPA LLFR & Wave & Flat-fwd & Flat-swap & Flat-spot & SW & EIOPA LLFR\\
\midrule
1Y & \(-0.201\) & \(-0.197\) & \(-0.678\) & \(-0.214\) & \(-0.219\) & 1Y & \(0\) & \(0\) & \(0\) & \(0.000\) & \(0\)\\
2Y & \(-0.134\) & \(-0.131\) & \(-0.452\) & \(-0.143\) & \(-0.146\) & 2Y & \(0\) & \(0\) & \(0\) & \(0.000\) & \(0\)\\
3Y & \(-0.200\) & \(-0.197\) & \(-0.677\) & \(-0.213\) & \(-0.218\) & 3Y & \(0\) & \(0\) & \(0\) & \(0.000\) & \(0\)\\
5Y & \(-0.267\) & \(-0.263\) & \(-0.903\) & \(-0.285\) & \(-0.291\) & 5Y & \(0\) & \(0\) & \(0\) & \(0.000\) & \(0\)\\
7Y & \(-0.334\) & \(-0.329\) & \(-1.129\) & \(-0.356\) & \(-0.364\) & 7Y & \(0\) & \(0\) & \(0\) & \(0.000\) & \(0\)\\
10Y & \(-0.535\) & \(-1.991\) & \(-1.805\) & \(-0.570\) & \(-0.583\) & 10Y & \(0\) & \(5.648\) & \(0\) & \(0.000\) & \(0\)\\
15Y & \(-0.712\) & \(-3.278\) & \(-2.256\) & \(-0.718\) & \(-0.917\) & 15Y & \(21.504\) & \(-1.353\) & \(0\) & \(5.183\) & \(1.138\)\\
20Y & \(-5.631\) & \(-1.497\) & \(-1.128\) & \(-1.648\) & \(-1.014\) & 20Y & \(-29.518\) & \(-12.179\) & \(-9.029\) & \(-9.329\) & \(-2.724\)\\
30Y & \(0\) & \(0\) & \(0\) & \(0\) & \(-0.434\) & 30Y & \(0\) & \(0\) & \(0\) & \(0\) & \(-2.463\)\\
40Y & \(0\) & \(0\) & \(0\) & \(0\) & \(-0.026\) & 40Y & \(0\) & \(0\) & \(0\) & \(0\) & \(-0.105\)\\
50Y & \(0\) & \(0\) & \(0\) & \(0\) & \(-0.007\) & 50Y & \(0\) & \(0\) & \(0\) & \(0\) & \(-0.065\)\\
\midrule
Sum & \(-8.014\) & \(-7.884\) & \(-9.029\) & \(-4.146\) & \(-4.219\) & Sum & \(-8.014\) & \(-7.884\) & \(-9.029\) & \(-4.146\) & \(-4.219\)\\
\bottomrule
\end{tabular}
\end{adjustbox}
\end{table}

\subsection{Additional tables}%
\label{sec:num-tables}

This subsection collects the remaining tables referred to in \zcref{sec:num-convexity,sec:num-waves}.

\begin{table}[htbp]
\centering
\footnotesize
\caption{Key-rate durations, key-rate convexities and excess convexities of the \(60\)Y cash flow under forward hats on the coarse grid.}%
\label{tab:num-conv-fwd-hat}
\setlength{\tabcolsep}{3.5pt}
\begin{adjustbox}{max width=\textwidth}
\begin{tabular}{llr@{\hspace{8pt}}rrrr@{\hspace{8pt}}rrrr}
\toprule
 & & & \multicolumn{4}{c}{\(C_{jk} = \Gamma_{jk}/V\)} & \multicolumn{4}{c}{\(E_{jk}\)}\\
\cmidrule(lr){4-7}\cmidrule(lr){8-11}
Method & Hat \(j\) & \(D_j\) & 10Y hat & 15Y hat & 20Y hat & 30Y hat & 10Y hat & 15Y hat & 20Y hat & 30Y hat\\
\midrule
Flat-forward & 10Y hat & \(12.51\) & \(156.5\) & \(66.7\) & \(528.1\) & \(0\) & \(0\) & \(0\) & \(0\) & \(0\)\\
 & 15Y hat & \(5.33\) & \(66.7\) & \(28.4\) & \(225.1\) & \(0\) & \(0\) & \(0\) & \(0\) & \(0\)\\
 & 20Y hat & \(42.21\) & \(528.1\) & \(225.1\) & \(1781.1\) & \(0\) & \(0\) & \(0\) & \(0\) & \(0\)\\
 & 30Y hat & \(0\) & \(0\) & \(0\) & \(0\) & \(0\) & \(0\) & \(0\) & \(0\) & \(0\)\\
\midrule
Flat-swap & 10Y hat & \(23.68\) & \(543.1\) & \(575.6\) & \(270.6\) & \(0\) & \(-17.8\) & \(-16.5\) & \(0.1\) & \(0\)\\
 & 15Y hat & \(25.00\) & \(575.6\) & \(627.9\) & \(301.7\) & \(0\) & \(-16.5\) & \(3.0\) & \(16.3\) & \(0\)\\
 & 20Y hat & \(11.42\) & \(270.6\) & \(301.7\) & \(145.6\) & \(0\) & \(0.1\) & \(16.3\) & \(15.2\) & \(0\)\\
 & 30Y hat & \(0\) & \(0\) & \(0\) & \(0\) & \(0\) & \(0\) & \(0\) & \(0\) & \(0\)\\
\midrule
Flat-spot & 10Y hat & \(37.54\) & \(1408.6\) & \(563.4\) & \(281.7\) & \(0\) & \(0\) & \(0\) & \(0\) & \(0\)\\
 & 15Y hat & \(15.01\) & \(563.4\) & \(225.3\) & \(112.6\) & \(0\) & \(0\) & \(0\) & \(0\) & \(0\)\\
 & 20Y hat & \(7.50\) & \(281.7\) & \(112.6\) & \(56.3\) & \(0\) & \(0\) & \(0\) & \(0\) & \(0\)\\
 & 30Y hat & \(0\) & \(0\) & \(0\) & \(0\) & \(0\) & \(0\) & \(0\) & \(0\) & \(0\)\\
\midrule
Smith--Wilson & 10Y hat & \(12.51\) & \(156.5\) & \(63.1\) & \(144.9\) & \(0\) & \(0.0\) & \(0.0\) & \(0.0\) & \(0\)\\
 & 15Y hat & \(5.05\) & \(63.1\) & \(25.5\) & \(58.1\) & \(0\) & \(0.0\) & \(0.0\) & \(-0.4\) & \(0\)\\
 & 20Y hat & \(11.58\) & \(144.9\) & \(58.1\) & \(51.3\) & \(0\) & \(0.0\) & \(-0.4\) & \(-82.9\) & \(0\)\\
 & 30Y hat & \(0\) & \(0\) & \(0\) & \(0\) & \(0\) & \(0\) & \(0\) & \(0\) & \(0\)\\
\midrule
EIOPA LLFR & 10Y hat & \(12.51\) & \(156.5\) & \(78.9\) & \(87.2\) & \(40.2\) & \(0\) & \(0\) & \(0\) & \(0\)\\
 & 15Y hat & \(6.30\) & \(78.9\) & \(39.8\) & \(43.9\) & \(20.2\) & \(0\) & \(0\) & \(0\) & \(0\)\\
 & 20Y hat & \(6.97\) & \(87.2\) & \(43.9\) & \(48.6\) & \(22.4\) & \(0\) & \(0\) & \(0\) & \(0\)\\
 & 30Y hat & \(3.21\) & \(40.2\) & \(20.2\) & \(22.4\) & \(10.3\) & \(0\) & \(0\) & \(0\) & \(0\)\\
\bottomrule
\end{tabular}
\end{adjustbox}
\end{table}

\begin{table}[htbp]
\centering
\footnotesize
\caption{Key-rate durations, key-rate convexities and excess convexities of the \(60\)Y cash flow under spot boxes on the coarse grid.}%
\label{tab:num-conv-spot-box}
\setlength{\tabcolsep}{3.5pt}
\begin{adjustbox}{max width=\textwidth}
\begin{tabular}{llr@{\hspace{8pt}}rrrr@{\hspace{8pt}}rrrr}
\toprule
 & & & \multicolumn{4}{c}{\(C_{jk} = \Gamma_{jk}/V\)} & \multicolumn{4}{c}{\(E_{jk}\)}\\
\cmidrule(lr){4-7}\cmidrule(lr){8-11}
Method & Bucket \(j\) & \(D_j\) & 0--10Y & 10--15Y & 15--20Y & 20Y+ & 0--10Y & 10--15Y & 15--20Y & 20Y+\\
\midrule
Flat-forward & 0--10Y & \(0\) & \(0\) & \(0\) & \(0\) & \(0\) & \(0\) & \(0\) & \(0\) & \(0\)\\
 & 10--15Y & \(0\) & \(0\) & \(0\) & \(0\) & \(0\) & \(0\) & \(0\) & \(0\) & \(0\)\\
 & 15--20Y & \(60.08\) & \(0\) & \(0\) & \(3606.0\) & \(0\) & \(0\) & \(0\) & \(0\) & \(0\)\\
 & 20Y+ & \(0\) & \(0\) & \(0\) & \(0\) & \(0\) & \(0\) & \(0\) & \(0\) & \(0\)\\
\midrule
Flat-swap & 0--10Y & \(0\) & \(0\) & \(0\) & \(0\) & \(0\) & \(0\) & \(0\) & \(0\) & \(0\)\\
 & 10--15Y & \(-39.13\) & \(0\) & \(1628.0\) & \(-4023.8\) & \(0\) & \(0\) & \(97.6\) & \(-134.5\) & \(0\)\\
 & 15--20Y & \(99.39\) & \(0\) & \(-4023.8\) & \(10024.1\) & \(0\) & \(0\) & \(-134.5\) & \(171.5\) & \(0\)\\
 & 20Y+ & \(0\) & \(0\) & \(0\) & \(0\) & \(0\) & \(0\) & \(0\) & \(0\) & \(0\)\\
\midrule
Flat-spot & 0--10Y & \(0\) & \(0\) & \(0\) & \(0\) & \(0\) & \(0\) & \(0\) & \(0\) & \(0\)\\
 & 10--15Y & \(0\) & \(0\) & \(0\) & \(0\) & \(0\) & \(0\) & \(0\) & \(0\) & \(0\)\\
 & 15--20Y & \(60.08\) & \(0\) & \(0\) & \(3606.0\) & \(0\) & \(0\) & \(0\) & \(0\) & \(0\)\\
 & 20Y+ & \(0\) & \(0\) & \(0\) & \(0\) & \(0\) & \(0\) & \(0\) & \(0\) & \(0\)\\
\midrule
Smith--Wilson & 0--10Y & \(0.00\) & \(0.0\) & \(0.0\) & \(0.0\) & \(0\) & \(0.0\) & \(0.0\) & \(0.0\) & \(0\)\\
 & 10--15Y & \(0.00\) & \(0.0\) & \(0.0\) & \(0.0\) & \(0\) & \(0.0\) & \(0.0\) & \(0.0\) & \(0\)\\
 & 15--20Y & \(29.14\) & \(0.0\) & \(0.0\) & \(765.5\) & \(0\) & \(0.0\) & \(0.0\) & \(-83.7\) & \(0\)\\
 & 20Y+ & \(0\) & \(0\) & \(0\) & \(0\) & \(0\) & \(0\) & \(0\) & \(0\) & \(0\)\\
\midrule
EIOPA LLFR & 0--10Y & \(0\) & \(0\) & \(0\) & \(0\) & \(0\) & \(0\) & \(0\) & \(0\) & \(0\)\\
 & 10--15Y & \(0\) & \(0\) & \(0\) & \(0\) & \(0\) & \(0\) & \(0\) & \(0\) & \(0\)\\
 & 15--20Y & \(-7.81\) & \(0\) & \(0\) & \(61.1\) & \(-287.7\) & \(0\) & \(0\) & \(0\) & \(0\)\\
 & 20Y+ & \(36.82\) & \(0\) & \(0\) & \(-287.7\) & \(1354.9\) & \(0\) & \(0\) & \(0\) & \(0\)\\
\bottomrule
\end{tabular}
\end{adjustbox}
\end{table}

\begin{table}[htbp]
\centering
\footnotesize
\caption{Key-rate durations, key-rate convexities and excess convexities of the \(60\)Y cash flow under spot hats on the coarse grid.}%
\label{tab:num-conv-spot-hat}
\setlength{\tabcolsep}{3.5pt}
\begin{adjustbox}{max width=\textwidth}
\begin{tabular}{llr@{\hspace{8pt}}rrrr@{\hspace{8pt}}rrrr}
\toprule
 & & & \multicolumn{4}{c}{\(C_{jk} = \Gamma_{jk}/V\)} & \multicolumn{4}{c}{\(E_{jk}\)}\\
\cmidrule(lr){4-7}\cmidrule(lr){8-11}
Method & Hat \(j\) & \(D_j\) & 10Y hat & 15Y hat & 20Y hat & 30Y hat & 10Y hat & 15Y hat & 20Y hat & 30Y hat\\
\midrule
Flat-forward & 10Y hat & \(0\) & \(0\) & \(0\) & \(0\) & \(0\) & \(0\) & \(0\) & \(0\) & \(0\)\\
 & 15Y hat & \(-160.15\) & \(0\) & \(25485.9\) & \(-35438.5\) & \(0\) & \(0\) & \(0\) & \(0\) & \(0\)\\
 & 20Y hat & \(221.28\) & \(0\) & \(-35438.5\) & \(48380.6\) & \(0\) & \(0\) & \(0\) & \(0\) & \(0\)\\
 & 30Y hat & \(0\) & \(0\) & \(0\) & \(0\) & \(0\) & \(0\) & \(0\) & \(0\) & \(0\)\\
\midrule
Flat-swap & 10Y hat & \(-42.96\) & \(1681.4\) & \(-139.7\) & \(-4050.9\) & \(0\) & \(-163.7\) & \(303.7\) & \(-59.3\) & \(0\)\\
 & 15Y hat & \(10.33\) & \(-139.7\) & \(60.2\) & \(406.5\) & \(0\) & \(303.7\) & \(-46.4\) & \(-549.8\) & \(0\)\\
 & 20Y hat & \(92.90\) & \(-4050.9\) & \(406.5\) & \(9429.5\) & \(0\) & \(-59.3\) & \(-549.8\) & \(821.2\) & \(0\)\\
 & 30Y hat & \(0\) & \(0\) & \(0\) & \(0\) & \(0\) & \(0\) & \(0\) & \(0\) & \(0\)\\
\midrule
Flat-spot & 10Y hat & \(0\) & \(0\) & \(0\) & \(0\) & \(0\) & \(0\) & \(0\) & \(0\) & \(0\)\\
 & 15Y hat & \(0\) & \(0\) & \(0\) & \(0\) & \(0\) & \(0\) & \(0\) & \(0\) & \(0\)\\
 & 20Y hat & \(60.08\) & \(0\) & \(0\) & \(3606.0\) & \(0\) & \(0\) & \(0\) & \(0\) & \(0\)\\
 & 30Y hat & \(0\) & \(0\) & \(0\) & \(0\) & \(0\) & \(0\) & \(0\) & \(0\) & \(0\)\\
\midrule
Smith--Wilson & 10Y hat & \(0.00\) & \(0.0\) & \(0.0\) & \(0.0\) & \(0\) & \(0.0\) & \(0.0\) & \(0.0\) & \(0\)\\
 & 15Y hat & \(-36.43\) & \(0.0\) & \(-6.9\) & \(-720.4\) & \(0\) & \(0.0\) & \(-1334.7\) & \(1673.7\) & \(0\)\\
 & 20Y hat & \(65.58\) & \(0.0\) & \(-720.4\) & \(2213.2\) & \(0\) & \(0.0\) & \(1673.7\) & \(-2088.1\) & \(0\)\\
 & 30Y hat & \(0\) & \(0\) & \(0\) & \(0\) & \(0\) & \(0\) & \(0\) & \(0\) & \(0\)\\
\midrule
EIOPA LLFR & 10Y hat & \(0\) & \(0\) & \(0\) & \(0\) & \(0\) & \(0\) & \(0\) & \(0\) & \(0\)\\
 & 15Y hat & \(-7.81\) & \(0\) & \(61.1\) & \(-146.2\) & \(-141.4\) & \(0\) & \(0\) & \(0\) & \(0\)\\
 & 20Y hat & \(18.72\) & \(0\) & \(-146.2\) & \(350.3\) & \(338.6\) & \(0\) & \(0\) & \(0\) & \(0\)\\
 & 30Y hat & \(18.09\) & \(0\) & \(-141.4\) & \(338.6\) & \(327.3\) & \(0\) & \(0\) & \(0\) & \(0\)\\
\bottomrule
\end{tabular}
\end{adjustbox}
\end{table}

\begin{table}[htbp]
\centering
\footnotesize
\caption{Cumulative DV01 of the \(60\)Y cash flow under the individual forward waves (left) and spot waves (right), in units of \(10^{-4}\) per \(1\)~bp.
  The 1Y wave is the parallel shift.
  Differencing adjacent rows gives \zcref{tab:num-dv01-wave}.}%
\label{tab:num-dv01-wave-raw}
\setlength{\tabcolsep}{3.2pt}
\begin{adjustbox}{max width=\textwidth}
\begin{tabular}{lrrrrr@{\hspace{10pt}}lrrrrr}
\toprule
\multicolumn{6}{c}{Forward wave} & \multicolumn{6}{c}{Spot wave}\\
\cmidrule(lr){1-6}\cmidrule(lr){7-12}
Wave & Flat-fwd & Flat-swap & Flat-spot & SW & EIOPA LLFR & Wave & Flat-fwd & Flat-swap & Flat-spot & SW & EIOPA LLFR\\
\midrule
1Y & \(-8.014\) & \(-7.884\) & \(-9.029\) & \(-4.146\) & \(-4.219\) & 1Y & \(-8.014\) & \(-7.884\) & \(-9.029\) & \(-4.146\) & \(-4.219\)\\
2Y & \(-7.813\) & \(-7.686\) & \(-8.351\) & \(-3.932\) & \(-4.001\) & 2Y & \(-8.014\) & \(-7.884\) & \(-9.029\) & \(-4.146\) & \(-4.219\)\\
3Y & \(-7.680\) & \(-7.555\) & \(-7.899\) & \(-3.790\) & \(-3.855\) & 3Y & \(-8.014\) & \(-7.884\) & \(-9.029\) & \(-4.146\) & \(-4.219\)\\
5Y & \(-7.479\) & \(-7.358\) & \(-7.222\) & \(-3.576\) & \(-3.637\) & 5Y & \(-8.014\) & \(-7.884\) & \(-9.029\) & \(-4.146\) & \(-4.219\)\\
7Y & \(-7.212\) & \(-7.095\) & \(-6.318\) & \(-3.292\) & \(-3.345\) & 7Y & \(-8.014\) & \(-7.884\) & \(-9.029\) & \(-4.146\) & \(-4.219\)\\
10Y & \(-6.878\) & \(-6.767\) & \(-5.189\) & \(-2.936\) & \(-2.981\) & 10Y & \(-8.014\) & \(-7.884\) & \(-9.029\) & \(-4.146\) & \(-4.219\)\\
15Y & \(-6.343\) & \(-4.775\) & \(-3.384\) & \(-2.366\) & \(-2.399\) & 15Y & \(-8.014\) & \(-13.532\) & \(-9.029\) & \(-4.146\) & \(-4.219\)\\
20Y & \(-5.631\) & \(-1.497\) & \(-1.128\) & \(-1.648\) & \(-1.481\) & 20Y & \(-29.518\) & \(-12.179\) & \(-9.029\) & \(-9.329\) & \(-5.357\)\\
30Y & \(0\) & \(0\) & \(0\) & \(0\) & \(-0.467\) & 30Y & \(0\) & \(0\) & \(0\) & \(0\) & \(-2.633\)\\
40Y & \(0\) & \(0\) & \(0\) & \(0\) & \(-0.033\) & 40Y & \(0\) & \(0\) & \(0\) & \(0\) & \(-0.170\)\\
50Y & \(0\) & \(0\) & \(0\) & \(0\) & \(-0.007\) & 50Y & \(0\) & \(0\) & \(0\) & \(0\) & \(-0.065\)\\
\bottomrule
\end{tabular}
\end{adjustbox}
\end{table}

\begin{table}[htbp]
\centering
\footnotesize
\caption{Key-rate durations, key-rate convexities and excess convexities of the \(60\)Y cash flow on the coarse grid, obtained by differencing adjacent forward waves.
  Rows and columns are labelled by the key maturity of the corresponding hat.}%
\label{tab:num-conv-fwd-wave}
\setlength{\tabcolsep}{3.5pt}
\begin{adjustbox}{max width=\textwidth}
\begin{tabular}{llr@{\hspace{8pt}}rrrr@{\hspace{8pt}}rrrr}
\toprule
 & & & \multicolumn{4}{c}{\(C_{jk} = \Gamma_{jk}/V\)} & \multicolumn{4}{c}{\(E_{jk}\)}\\
\cmidrule(lr){4-7}\cmidrule(lr){8-11}
Method & Wave \(j\) & \(D_j\) & 10Y & 15Y & 20Y & 30Y & 10Y & 15Y & 20Y & 30Y\\
\midrule
Flat-forward & 10Y & \(12.53\) & \(152.4\) & \(68.1\) & \(528.8\) & \(0\) & \(0\) & \(0\) & \(0\) & \(0\)\\
 & 15Y & \(5.34\) & \(68.1\) & \(26.4\) & \(226.1\) & \(0\) & \(0\) & \(0\) & \(0\) & \(0\)\\
 & 20Y & \(42.21\) & \(528.8\) & \(226.1\) & \(1781.1\) & \(0\) & \(0\) & \(0\) & \(0\) & \(0\)\\
 & 30Y & \(0\) & \(0\) & \(0\) & \(0\) & \(0\) & \(0\) & \(0\) & \(0\) & \(0\)\\
\midrule
Flat-swap & 10Y & \(23.71\) & \(540.5\) & \(576.9\) & \(270.9\) & \(0\) & \(-17.8\) & \(-16.5\) & \(0.1\) & \(0\)\\
 & 15Y & \(25.01\) & \(576.9\) & \(627.8\) & \(301.8\) & \(0\) & \(-16.5\) & \(3.0\) & \(16.3\) & \(0\)\\
 & 20Y & \(11.42\) & \(270.9\) & \(301.8\) & \(145.6\) & \(0\) & \(0.1\) & \(16.3\) & \(15.2\) & \(0\)\\
 & 30Y & \(0\) & \(0\) & \(0\) & \(0\) & \(0\) & \(0\) & \(0\) & \(0\) & \(0\)\\
\midrule
Flat-spot & 10Y & \(37.56\) & \(1407.7\) & \(563.9\) & \(281.9\) & \(0\) & \(0\) & \(0\) & \(0\) & \(0\)\\
 & 15Y & \(15.01\) & \(563.9\) & \(225.2\) & \(112.6\) & \(0\) & \(0\) & \(0\) & \(0\) & \(0\)\\
 & 20Y & \(7.50\) & \(281.9\) & \(112.6\) & \(56.3\) & \(0\) & \(0\) & \(0\) & \(0\) & \(0\)\\
 & 30Y & \(0\) & \(0\) & \(0\) & \(0\) & \(0\) & \(0\) & \(0\) & \(0\) & \(0\)\\
\midrule
Smith--Wilson & 10Y & \(12.51\) & \(156.4\) & \(63.1\) & \(144.9\) & \(0\) & \(0.0\) & \(0.0\) & \(0.0\) & \(0\)\\
 & 15Y & \(5.05\) & \(63.1\) & \(25.5\) & \(58.1\) & \(0\) & \(0.0\) & \(0.0\) & \(-0.4\) & \(0\)\\
 & 20Y & \(11.58\) & \(144.9\) & \(58.1\) & \(51.3\) & \(0\) & \(0.0\) & \(-0.4\) & \(-82.9\) & \(0\)\\
 & 30Y & \(0\) & \(0\) & \(0\) & \(0\) & \(0\) & \(0\) & \(0\) & \(0\) & \(0\)\\
\midrule
EIOPA LLFR & 10Y & \(12.51\) & \(156.4\) & \(78.9\) & \(87.2\) & \(40.2\) & \(0\) & \(0\) & \(0\) & \(0\)\\
 & 15Y & \(6.31\) & \(78.9\) & \(39.7\) & \(43.9\) & \(20.2\) & \(0\) & \(0\) & \(0\) & \(0\)\\
 & 20Y & \(6.97\) & \(87.2\) & \(43.9\) & \(48.6\) & \(22.4\) & \(0\) & \(0\) & \(0\) & \(0\)\\
 & 30Y & \(3.21\) & \(40.2\) & \(20.2\) & \(22.4\) & \(10.3\) & \(0\) & \(0\) & \(0\) & \(0\)\\
\bottomrule
\end{tabular}
\end{adjustbox}
\end{table}

\begin{table}[htbp]
\centering
\footnotesize
\caption{Key-rate durations, key-rate convexities and excess convexities of the \(60\)Y cash flow on the coarse grid, obtained by differencing adjacent spot waves.
  Rows and columns are labelled by the key maturity of the corresponding hat.
  The non-zero entries in the 10Y rows of all methods except flat-swap, and the flat-spot entries other than \(C_{33}\), are finite-difference errors.}%
\label{tab:num-conv-spot-wave}
\setlength{\tabcolsep}{3.5pt}
\begin{adjustbox}{max width=\textwidth}
\begin{tabular}{llr@{\hspace{8pt}}rrrr@{\hspace{8pt}}rrrr}
\toprule
 & & & \multicolumn{4}{c}{\(C_{jk} = \Gamma_{jk}/V\)} & \multicolumn{4}{c}{\(E_{jk}\)}\\
\cmidrule(lr){4-7}\cmidrule(lr){8-11}
Method & Wave \(j\) & \(D_j\) & 10Y & 15Y & 20Y & 30Y & 10Y & 15Y & 20Y & 30Y\\
\midrule
Flat-forward & 10Y & \(0\) & \(-6.5\) & \(3.3\) & \(0\) & \(0\) & \(0\) & \(0\) & \(0\) & \(0\)\\
 & 15Y & \(-161.21\) & \(3.3\) & \(25398.6\) & \(-35086.6\) & \(0\) & \(0\) & \(0\) & \(0\) & \(0\)\\
 & 20Y & \(221.28\) & \(0\) & \(-35086.6\) & \(48380.6\) & \(0\) & \(0\) & \(0\) & \(0\) & \(0\)\\
 & 30Y & \(0\) & \(0\) & \(0\) & \(0\) & \(0\) & \(0\) & \(0\) & \(0\) & \(0\)\\
\midrule
Flat-swap & 10Y & \(-43.08\) & \(1663.8\) & \(-113.8\) & \(-4062.9\) & \(0\) & \(-163.7\) & \(303.7\) & \(-59.3\) & \(0\)\\
 & 15Y & \(10.32\) & \(-113.8\) & \(6.3\) & \(433.3\) & \(0\) & \(303.7\) & \(-46.4\) & \(-549.8\) & \(0\)\\
 & 20Y & \(92.90\) & \(-4062.9\) & \(433.3\) & \(9429.5\) & \(0\) & \(-59.3\) & \(-549.8\) & \(821.2\) & \(0\)\\
 & 30Y & \(0\) & \(0\) & \(0\) & \(0\) & \(0\) & \(0\) & \(0\) & \(0\) & \(0\)\\
\midrule
Flat-spot & 10Y & \(0\) & \(-6.5\) & \(3.3\) & \(0\) & \(0\) & \(0\) & \(0\) & \(0\) & \(0\)\\
 & 15Y & \(0\) & \(3.3\) & \(-6.5\) & \(3.3\) & \(0\) & \(0\) & \(0\) & \(0\) & \(0\)\\
 & 20Y & \(60.08\) & \(0\) & \(3.3\) & \(3606.0\) & \(0\) & \(0\) & \(0\) & \(0\) & \(0\)\\
 & 30Y & \(0\) & \(0\) & \(0\) & \(0\) & \(0\) & \(0\) & \(0\) & \(0\) & \(0\)\\
\midrule
Smith--Wilson & 10Y & \(0.00\) & \(-0.2\) & \(0.1\) & \(0.0\) & \(0\) & \(0.0\) & \(0.0\) & \(0.0\) & \(0\)\\
 & 15Y & \(-36.43\) & \(0.1\) & \(-7.5\) & \(-720.1\) & \(0\) & \(0.0\) & \(-1334.1\) & \(1669.2\) & \(0\)\\
 & 20Y & \(65.58\) & \(0.0\) & \(-720.1\) & \(2213.2\) & \(0\) & \(0.0\) & \(1669.2\) & \(-2088.1\) & \(0\)\\
 & 30Y & \(0\) & \(0\) & \(0\) & \(0\) & \(0\) & \(0\) & \(0\) & \(0\) & \(0\)\\
\midrule
EIOPA LLFR & 10Y & \(0\) & \(-0.4\) & \(0.2\) & \(0\) & \(0\) & \(0\) & \(0\) & \(0\) & \(0\)\\
 & 15Y & \(-7.82\) & \(0.2\) & \(60.5\) & \(-145.9\) & \(-141.5\) & \(0\) & \(0\) & \(0\) & \(0\)\\
 & 20Y & \(18.72\) & \(0\) & \(-145.9\) & \(350.0\) & \(338.8\) & \(0\) & \(0\) & \(0\) & \(0\)\\
 & 30Y & \(18.09\) & \(0\) & \(-141.5\) & \(338.8\) & \(327.3\) & \(0\) & \(0\) & \(0\) & \(0\)\\
\bottomrule
\end{tabular}
\end{adjustbox}
\end{table}

\end{document}